\documentclass{aa}

\usepackage{graphicx}
\usepackage{txfonts}
\usepackage{hyperref}
\usepackage[export]{adjustbox} % for alignment options
\usepackage{subcaption}
\usepackage{graphicx}
\usepackage{listings} % For code 
\usepackage{xcolor} % for coloured text. To be removed.
\begin{document} 

    \title{Little evidence that stellar position-velocity clustering affects exoplanet properties or demographics}

    \titlerunning{The effect of stellar position-velocity clustering on exoplanet demographics}
   \author{S. E. Royle\inst{1,2}\fnmsep\thanks{Corresponding author: \email{scarlettroyle@hotmail.co.uk}}
          \and M. Motylinski\inst{3}
          \and E. Sedaghati\inst{1}
          \and Gijs D. Mulders\inst{4}
          \and R. P. Schiavon\inst{2}
          \and S. Kamann\inst{2}
          }

   \institute{European Southern Observatory (ESO), Alonso de C\'{o}rdova 3107, 763 0355 Santiago, Chile
         \and Astrophysics Research Institute, Liverpool John Moores University, IC2 Liverpool Science Park, 146 Brownlow Hill, L3 5RF, United Kingdom
         \and Department of Earth, Ocean, and Ecological Sciences, University of Liverpool, Jane Herdman Building, 4 Brownlow Street, Liverpool, L69 3GP, United Kingdom
        \and Instituto de Astrof\'isica, Pontificia Universidad Cat\'olica de Chile, Av. Vicu\~na Mackenna 4860, 7820436 Macul, Santiago, Chile\\
        %\and Millennium Institute for Astrophysics, Chile\\
             }

    %\date{Received September 30, 20XX}
   \date{Received 5 June 2026 / Accepted dd October 2026}

% \abstract{}{}{}{}{} 
% 5 {} token are mandatory
% 300 words (max)

  \abstract
   {Host star metallicity and mass are now known to correlate with exoplanet composition and mass, but recent studies have also linked stellar phase-space (position-velocity) clustering, Galactic kinematics, and stellar age with exoplanet properties. 
   These stellar properties are inextricably linked with one another, prompting us to investigate which is truly culpable.} 
   {We aim to expand the sample of exoplanet host stars for which we can measure phase-space clustering by drawing on various stellar catalogues, and to control for correlations between stellar and exoplanet parameters, thus isolating the impact of stellar phase-space clustering.}
   {We calculate the phase-space densities of $3176$ host stars using data from the NASA Exoplanet Archive, \textit{Gaia} DR3, APOGEE, the California Kepler Survey, and SIMBAD. We divide our host stars into three subsamples: those that lie in regions of (i) low (the field), (ii) ambiguous, and (iii) high (over-dense) stellar phase-space clustering.  After collating stellar astrophysical parameters from various catalogues, we re-draw our subsamples such that they have indistinguishable properties. Finally, we analyse the differences between the field and overdensity systems' planetary properties and populations.}
   {After controlling for stellar parameters, most importantly effective temperature, metallicity, and distance (but not age), we find no difference between the two groups' exoplanet properties and populations, including hot Jupiter occurrence.}
   {We demonstrate that controlling for host star properties eliminates most sample selection biases, and reduces or removes trends between stellar phase-space density and exoplanet properties observed by prior studies. 
   We highlight the importance of controlling for intrinsic stellar-planet property correlations when performing demographic studies, and provide the community with a framework to do so. 
   }

   % You can use a maximum of 6 keywords

   \maketitle

%Potential keywords
%Methods: statistical
%Astronomical data bases
%Catalogs
%Planetary systems
%Planets and satellites: dynamical evolution and stability
%Planets and satellites: fundamental parameters
%Planets and satellites: gaseous planets
%Planets and satellites: general
%Planets and satellites: terrestrial planets
%Planet-star interactions
%(Stars): planetary systems

%-------------------------------------------------------------------
%--------------------------------------------------------------------
\section{Introduction}\label{section:intro}

%Planet formation is often modelled as an isolated process, but recent work indicates that stellar environments can influence planetary system architectures \citep[e.g.][]{2020Winter, 2021Kruijssen, 2021Dai}. \citet[][hereafter, W20]{2020Winter} introduced a metric of local stellar 6D position–velocity clustering, “phase-space density”, and reported that systems in over-dense phase-space environments host shorter-period, lower-eccentricity planets and an excess of hot Jupiters (HJs) relative to systems in low phase-space density (field-like) regions.
Planet formation is often modelled as an isolated process, but recent work indicates that stellar neighbours can influence planetary system architectures \citep[e.g.][]{2020Winter, 2021Kruijssen, 2021Dai}. \citet[][hereafter, W20]{2020Winter} introduced a metric of local stellar 6D position–velocity clustering, “phase-space density”, and reported that systems in over-dense phase-space environments host shorter-period, lower-eccentricity planets and an excess of hot Jupiters (HJs) relative to systems in low phase-space density (field-like) regions.

Stellar clustering is imprinted at birth and disperses over time via dynamical heating \citep[e.g.][]{1993Gomez, 2001KlessenKroupa, 2012ParkerMeyer}. Thus, W20 interpreted phase-space density as a tracer of the birth environment: dense regions with frequent stellar encounters may truncate discs or perturb giant planets. Because HJs are widely thought to form via high-eccentricity migration after disc dispersal, on timescales of $\sim$\,0.01--1~Gyr, perturbations from stellar flybys or wide companions could plausibly trigger inward migration in clustered environments \citep{2018Cai, 2024SchoettlerOwen}. 

However, W20's sample was restricted to host stars older than 1\,Gyr, within which time the phase-space imprint of the birth cluster is expected to have dissipated \citep{2019aKamdar, 2019bKamdar}. 
\citet{2021Kruijssen} argue that most present-day overdensities were induced by Galactic resonances and recent (sub-Gyr) satellite galaxy passages, implying that phase-space clustering mainly traces large-scale stellar dynamical evolution. This interpretation aligns with several studies showing that planetary occurrence correlates with stellar age and kinematics: older, kinematically hotter, and $\alpha$-enhanced ([Fe/H] poorer) stars tend to host fewer close-in planets and fewer HJs, while younger, kinematically colder, and $\alpha$-poorer ([Fe/H richer) populations show enhanced giant-planet occurrence \citep[e.g.][]{2022BashiZucker, 2021bChen, 2022Mustill, 2023Yang, 2023MiyazakiMasuda, 2023Swastik}. These trends suggest that many planetary systems evolve over Gyr timescales through mechanisms such as secular perturbations, von Zeipel-Kozai-Lidov (ZKL) cycles induced by companions, and subsequent tidal orbital decay \citep{2020aWang, 2023Li, 2024Li}.

Efforts to disentangle phase-space density from host-star properties have produced mixed conclusions. W20 attempted to minimise age and mass differences through sample cuts but did not account for differences in host star metallicities or system distances. 
%distribuition distribution
% but relied on heterogeneous stellar parameters and
Their high phase-space density host stars tended to have higher metallicities and were at greater distances from Earth.  
As high-metallicity stars have greater giant planet occurrence rates \citep{2005FischerandValenti, 2007UdrySantos, 2010Johnson, 2011Sousa, 2015WangFischer}, and different system distances may reflect the dominance of different detection surveys (with varying magnitude limits) in each subsample, others have demonstrated that the excess of HJs in over-dense environments reflects sample biases \citep{2021Adibekyan, 2022Mustill, 2024BlaylockSquibbs, 2025Rampalli, 2025Kontiainen}. % Changed distance stuff [13/11/2026]
%Furthermore, different system distances may reflect the dominance of different detection surveys (with varying magnitude limits) in each subsample, with each survey carrying its own biases reflective of, for example, science objectives and instrument sensitivity. 
%For example, due to its science aim of detecting Earth-like habitable zone planets ($P \lesssim 100$~days), \textit{Kepler} primarily targeted bright main-sequence (MS) stars in both short and long cadence modes, meaning that it was able to detect systems out to distances beyond 1000~pc. 
% Kepler had a non-optimal focal response in the local group
%In contrast, TESS performs short-cadence observations of M-dwarfs, meaning that it is primarily sensitive to short-orbit planets. 
%Ground-based transit searches, such as SuperWASP (CITE) and HATNet (CITE), are near-exclusively able to detect HJs. 
%All radial velocity (RV) surveys are ground based, and the leading instruments, HARPS (La Silla, CITE) and HIRES (Keck, CITE), have detected planets in a range of planet masses (1--10000~M$_\oplus$) and orbital periods (1--10000~days), but are generally better suited to giant planet detections in systems within a few hundreds of parsecs to Earth. 

For example, \citet{2025Kontiainen} used homogeneous catalogues, isochrone ages, and explicit matching in age–metallicity–mass space, finding that phase-space density–HJ correlations weaken or disappear once these three host-star properties are controlled for. 
%%%% NEW [31/08/2026]
Furthermore, by simulating well-characterised trends between giant planet occurrence and stellar metallicity, and between metallicity and stellar Galactic birth radius (and thus phase-space density), \citet{2025Rampalli} were able to reproduce W20's observations.
%, stressing the importance disentangling stellar and planetary properties from future observational studies.} 
Thus, constraining the effect (or lack of one) of stellar phase-space density on planetary evolution requires further analysis of the observed exoplanet population while controlling for various differences in the intrinsic properties of the distinct low and high phase-space density stellar populations. 
%Whether stellar phase-space density contains independent information about planetary evolution, or primarily reflects differences in the intrinsic properties of distinct stellar populations, remains unresolved. % Removed [31/08/2026]

%Because stellar phase-space clustering evolves through dynamical heating over time, it serves as an empirical proxy for stellar age without relying on isochrone-derived ages, which are uncertain for main-sequence stars. 
%This makes it a potentially powerful tool for testing whether large-scale stellar dynamics or more localised mechanisms shape planetary architectures on Gyr timescales.
% Removed (for now) [01/09/2026]

W20 were also limited by small sample sizes; they were able to calculate phase-space densities for 37\% of confirmed planet hosts at the time, yielding 66 low and 319 high phase-space density host stars. 
%1525 / 4141 = 0.368
The main limitation was the number of stars for which \textit{Gaia} Data Release 2 \citep[GDR2;][]{2018Brown} radial velocities were available, necessary to calculate stellar phase-space density, and the fact that the authors decided to maintain consistency and thus not to combine different astrometric catalogues. 
%3222 / 1525 = 2.
\citet{2025Kontiainen} expanded the sample by leveraging astrometric data from \textit{Gaia} Data Release 3 \citep[GDR3;][]{2023Vallenari}, yielding a parent sample of 515 low and 872 high phase-space density hosts, but, by combining data from various sources, we can further improve this.

%In this work, we compile a catalogue of exoplanet host star coordinates, distances, proper motions, and radial velocities (aka "systematic" or "line-of-sight" velocities) from various sources to double the number of host stars for which we can calculate phase-space density.
In this work, we compile a catalogue of exoplanet host star coordinates, distances, proper motions, and radial velocities (aka ``systematic" or ``line-of-sight" velocities) from various sources to further increase (by 53\%) the number of host stars for which we can calculate phase-space density. 
% I had 3D info for 3222 stars, but some excluded due to low no. neighbours
% I had PSDs for 401 low + 1722 high = 2123 stars
% Kontiainen had 515 + 872 = 1387 low and high PSD stars
% (2123 - 1387) / 1387 = 0.5306416726748377
% 2123 / 1387 = 1.5306416726748377
% Old [31/08/2026]
%We also collect stellar astrophysical parameters (APs; surface gravities, masses, effective temperatures, luminosities, bulk metallicities, and distances) from various catalogues, assess which must be controlled for when comparing exoplanet demographics, and reassess the relationship between stellar phase-space clustering and exoplanet properties.
We also collect stellar astrophysical parameters (APs; surface gravities, masses, effective temperatures, luminosities, bulk metallicities, and distances) from various catalogues, assess their relative impact on the demographics of our exoplanet sample, and implement a novel method to match their low and high phase-space density distributions.
Finally, we reassess the relationship between stellar phase-space clustering and exoplanet properties. 
Our goal is to determine whether stellar phase-space density traces the dynamical histories of exoplanet systems beyond what is already encoded in host-star intrinsic properties. 

This paper is organised as follows. Section~\ref{section:exoplanet_data} describes the exoplanet sample. Section~\ref{section:stellar_data} outlines the compilation of stellar data. Section~\ref{section:methods} details phase-space density calculation, classification, and host-star subsample matching. In Sect.~\ref{section:results}, we compare exoplanet properties and populations in regions of low and high phase-space clustering. Section~\ref{section:discussion} discusses the implications for the influence of stellar dynamics on planetary evolution, and our concluding remarks are presented in Sect. \ref{section:conclusions}.

%--------------------------------------------------------------------
%--------------------------------------------------------------------
\section{Data}\label{section:data}

Our analysis combines exoplanet and stellar data from several high-precision surveys and catalogues. This section outlines the primary sources and the high-level sample selection. A detailed account of our cross-matching, filtering, and catalogue prioritisation process is provided in Appendix~\ref{app:data_details}.

%--------------------------------------------------------------------
\subsection{Exoplanet data}\label{section:exoplanet_data}

%%% Exoplanet data - NASA Exoplanet Archive
We constructed our exoplanet sample from the NASA Exoplanet Archive Planetary Composite Parameters Table \citep[NEA;][]{2025Christiansen}, which collates data from the literature for confirmed exoplanets and their host stars. 
We downloaded the full table on 23 January 2025, containing 5819 confirmed planets in 4351 systems. To maintain a focus on planets with well characterised host stars, we removed systems discovered via microlensing, pulsar timing, and pulsation timing variations, resulting in a sample of 5574 planets in 4115 systems.

To avoid biasing our results with model-dependent quantities, we excluded planetary masses ($m_p$) and radii ($r_p$) calculated from the mass-radius relation by \citet{2017Chen}\footnote{\href{https://exoplanetarchive.ipac.caltech.edu/docs/pscp_calc.html}{https://exoplanetarchive.ipac.caltech.edu/docs/pscp\_calc.html}}. 
% url={https://exoplanetarchive.ipac.caltech.edu/docs/pscp_calc.html},
We applied quality cuts on $m_p$, $r_p$, semi-major axis ($a_p$), and period ($P$), removing values where the fractional uncertainty exceeded 0.5 or where uncertainties were missing or unphysical (e.g., extending below zero). 
Finally, we cross-matched the NEA with the California Kepler Survey \citep[CKS; ][]{2017Petigura} using Kepler Object of Interest (KOI) identifiers, to later incorporate their high-quality stellar parameters.

%--------------------------------------------------------------------
\subsection{Stellar data}\label{section:stellar_data}

To classify host star phase-space densities following methodology by W20, we required high-quality 6D position and velocity data for both exoplanet hosts and their stellar neighbours within 40\,pc. 
W20 were initially motivated to select a 40\,pc radius as it is below the typical separation of independent star-forming clusters \citep[$d > 100$\,pc;][]{2019Kruijssen, 2020Chevance}, so it is unlikely that more than one star forming cluster is present, if any, reducing phase-space density contamination by multiple young stellar populations. 
Of greater relevance to this study, the 40\,pc radius is small enough to reduce the presence of phase-space density gradients due to large-scale Milky Way kinematic structures, such as gradients across spiral arms which become apparent across $\sim$100\,pc scales. 

Additionally, to characterise the properties of our exoplanet hosts, and to prevent them from affecting our results, we needed a set of core APs: effective temperature ($T_{\mathrm{eff}}$), surface gravity ($\log g$), bulk metallicity ([M/H]), luminosity ($L_\star$), and mass ($M_\star$). 
To maximise our sample size while maintaining data quality, we combined data from several sources, prioritising inter-catalogue, followed by homogeneity, and precision. 
%following a prioritisation scheme based on inter-catalogue consistency, homogeneity, and precision. 

%-----------------------------------------------------------------
\subsubsection{Coordinates and velocities}\label{section:stellar_astrometry}

Our primary source for coordinates and proper motions was GDR3. %\textit{Gaia} Data Release 3 \citep[GDR3;][]{2023Vallenari}. 
We cross-matched the NEA host stars with their GDR3 source IDs, and retrieved right ascensions ($\alpha$), declinations ($\delta$), proper motions ($\mu_\alpha\star$, $\mu_\delta$), and radial velocities ($v_r$) for the majority (99.8\%) of our sample. To ensure that we selected reliable measurements, we required parallax signal-to-noise $\varpi/\sigma_{\varpi} > 4.5$, as low values indicate noisy data and unreliable astrometric solutions. 
%potentially unreliable, removed potentially [01/09/2026]

Within this restriction, GDR3 coordinates and proper motions were available for nearly all ($97.5\%$) hosts, and $v_r$ for most ($74\%$). Where GDR3 data were unavailable or of insufficient quality, we supplemented with measurements from CKS DR1 \citep{2017Petigura}, APOGEE DR17 \citep{2017Majewski, 2022Abdurrouf}, the NEA, and SIMBAD \citep{2000Wenger}, whose $v_r$ estimates typically agreed within $\sim$10 km\,s$^{-1}$. 

% To make use of CKS DR1 astrometry $\alpha$, $\delta$, and $v_r$ from \citet{2017Petigura} we merge with the PSCompPars table.

%CKS DR1 focused on host stars with masses typically in the range in the range $0.8 - 1.4 \, M_{\odot}$, which the second CKS data release \citep[DR2;][]{2022Petigura} extended by focusing on stars in the range $0.5 - 1.4 \, M_{\odot}$. 

%CKS DR1 from 2017Petigura:
% 1305 stars classified as Kepler objects of interest, hosting a total of 2075 transiting planets.
% The spectroscopic parameters were determined with two different codes, one based on template matching and the other on direct spectral synthesis using radiative transfer. We demonstrate a precision of 60K in Teff , 0.10dex in log g, 0.04dex in [Fe H], and 1.0 km s-1 in V sin i. 

Our prioritisation strategy, which favoured GDR3 for consistency with stellar neighbour coordinates and velocities, is detailed in Appendix~\ref{app:data_details}. 
We verified the excellent agreement between radial velocities from different catalogues, as shown in Table~\ref{table:cat_comparison_stats} and Fig.~\ref{fig:rv_ca_diffs} in the Appendix.

%--------------------------------------------------------------------
\subsubsection{Distances}\label{section:distances}

Accurate distances were critical for our analysis. 
Deriving distances by inverting the observed parallax forces the user to ignore negative parallaxes and can produce biased distances with high variance \citep{1996SmithEichhorn, 2018Luri}. 
Thus, rather than inverting parallaxes, we preferred distances determined by combining astrometry with photometric information, such as those derived by the GDR3 {\tt GSP-Phot} pipeline and by \citet{2021Bailer-Jones}. 
%(\texttt{distance\_gspphot})
To ensure that we only selected reliable GDR3 distance estimates, we initially limited them to sources within 2000\,pc with $\varpi/\sigma_{\varpi} > 10$ \citep{2023Creevey, 2023Fouesneau}. 

%We compared the homogeneous GDR3 and \citet{2021Bailer-Jones} distance estimates with heterogeneous values from the NEA and SIMBAD, to verify whether we could supplement our catalogue with values from the latter two. 
%Examples are available in Fig.~\ref{fig:distance_diffs}. 
%We found good agreement between the catalogues for distances below 800\,pc, but between 800\,pc and 1000\,pc, GDR3 began to underestimate distance. 
%Beyond 1000\,pc, the differences between GDR3 and the other catalogues far exceeded the 40\,pc radius used to select host star neighbours, impeding our ability to accurately identify neighbours and classify host star phase-space densities. 
%Thus, we decided to limit our host stars to those within 1000\,pc. 

For distances below 800~pc, the catalogues typically agreed within 20~pc 
(standard deviation of the differences between two catalogues, $\sigma_{\delta d}$). 
Between 800~pc and 1000~pc, scatter rose to $\sim$30--150~pc, depending on the catalogues being compared, 
%(the poorest agreement being between GDR3 and \citet{2021Bailer-Jones}), 
as GDR3 began to underestimate distance. 
Beyond 1000~pc, the $\sigma_{\delta d}$ between GDR3 and the other catalogues was up to 326~pc, far exceeding the 40\,pc radius used to select host star neighbours, which impeded our ability to accurately identify neighbours and classify host star phase-space densities.
Thus, we decided to limit our host stars to those within 1000\,pc. 
We also filtered for \citet{2021Bailer-Jones} and SIMBAD distances with large uncertainties, which improved agreement to 8--26~pc (Table~\ref{table:cat_comparison_stats}). 

We primarily used distances from GDR3 for sources within 1000\,pc, as GDR3 provides a homogeneous set for both host stars and their neighbours. 
For stars within 800\,pc, and where GDR3 distances were unavailable or flagged, we incorporated distances from \citet{2021Bailer-Jones}, the NEA, and SIMBAD, in preferential order. 
Combining data sets provided us with 6D position-velocity information for $3222$ exoplanet host stars, for whom we would calculate phase-space densities (Sect.~\ref{section:psd_calculation}).

%--------------------------------------------------------------------
\subsubsection{Astrophysical parameters (APs)}\label{section:stellar_aps}

We compiled stellar APs ($\log g$, $M_\star$, $T_\mathrm{eff}$, $L_\star$, [M/H]) from the NEA, GDR3 ({\tt GSP-Phot} \citep{2023Andrae}, {\tt GSP-Spec} \citep{2023Recio-Blanco}, and {\tt FLAME} \citep{2023Fouesneau} pipelines), APOGEE DR17, and CKS DR2 \citep{2022Petigura}. 
%CKS DR1 focused on host stars with masses typically in the range in the range $0.8 - 1.4 \, M_{\odot}$, which the second CKS data release \citep[DR2;][]{2022Petigura} extended by focusing on stars in the range $0.5 - 1.4 \, M_{\odot}$. 
%CKS DR1 from 2017Petigura:
% 1305 stars classified as Kepler objects of interest, hosting a total of 2075 transiting planets.
% The spectroscopic parameters were determined with two different codes, one based on template matching and the other on direct spectral synthesis using radiative transfer. We demonstrate a precision of 60K in Teff , 0.10dex in log g, 0.04dex in [Fe H], and 1.0 km s-1 in V sin i. 
Before combining them, we applied quality filters and calibrations recommended by the source literature to ensure reliability. 
We then performed a thorough cross-comparison of the parameters to assess consistency (Figs.~\ref{fig:teff_diffs}, \ref{fig:logg_diffs}, \ref{fig:mh_diffs}, \ref{fig:mass_diffs}, and Table~\ref{table:cat_comparison_stats} in the Appendix). 
For example, we found that {\tt GSP-Phot} metallicities were systematically overestimated and applied the empirical polynomial calibration from \citet{2023Andrae}\footnote{\href{https://www.cosmos.esa.int/web/gaia/dr3-gspphot-metallicity-calibration}{https://www.cosmos.esa.int/web/gaia/dr3-gspphot-metallicity-calibration}}. 
We also aimed to control for stellar distance, so we used the distances collated in Sect.~\ref{section:distances}. 
%Stellar distances were also one of the APs that we aimed to control, so we used the distances collated in Sect.~\ref{section:distances}. 
Thus, the complete set of APs that we gathered were $\log{g}$, $M_\star$, $T_\mathrm{eff}$, $L_\star$, [M/H], and $d$. 

The agreement between catalogues was generally good, and we were able to retrieve all six key APs for 2737 exoplanet host stars. % Number updated [11/11/2026]
Our prioritisation scheme, which favoured the most precise and homogeneous catalogues (e.g., APOGEE and CKS where available), is detailed in Appendix~\ref{app:data_details}. 
We were able to collate 6D phase-space data for a greater number of stars (3222), and thus calculated the stellar phase-space densities of more hosts than the number with all six APs available, to provide the community with an as complete set as possible. 
%Our final parent sample consisted of $2396$ host stars with both phase-space density classifications and all six APs 
% [11/11/2026] I had 2668 stars with all 6 APs and log_target_psd available
% [11/11/2026] 2668 stars with phase-space class and all 6 APs (I had already removed hosts who did not ahve bimodal distributions in their neighbourhoods). 

%--------------------------------------------------------------------
%--------------------------------------------------------------------
\section{Methods}\label{section:methods}

%--------------------------------------------------------------------
\subsection{Phase-space density calculation}\label{section:psd_calculation}

Our method for stellar phase-space density calculation and classification was based on that by W20 and \citet{2021Motylinski}. 
%We have adapted their code by switching to CPU parallelisation so that it can be run on any machine\footnote{\url{https://github.com/Scarletaeta/stellar_psd_exoplanets}}. 
For each of the $3222$ host stars with 6D phase-space data available, the process was as follows: 
\begin{enumerate}
    \item We selected all stars within 40\,pc of the host star that had 6D GDR3 phase-space data and $\varpi/\sigma_{\varpi} > 10$ (as these stars typically have well-constrained parameters \citep{2023Creevey, 2023Fouesneau}). 
    We placed the host star and its neighbours within 40\,pc in a group, which we refer to as ``Set 1", and each member as a ``target star."
    This is the region within which we looked for phase-space under- and over-dense groups, used to classify the host star's phase-space density.
    \item We removed hosts with fewer than 400 Set 1 neighbours due to difficulties delineating under- and over-dense groups (W20), leaving 3176 hosts. 
    After this cut, the median number of Set 1 neighbours was 3185. 
    Unlike W20 and \citet{2025Kontiainen}, and thanks to \texttt{Numba} parallelisation \citep{2015Lam}, we did not set an upper limit on the number of neighbours. 
    \item We repeated Steps 1-2 for each target star in Set 1 to collate their neighbours within 40\,pc. We call this group ``Set 2". 
    \item To calculate a density, one first needs to calculate distances. 
    In line with prior literature, we invoked the Mahalanobis distance \citep[$d_M \left( \bar{x}, \bar{y} \right)$;][]{1936Mahalanobis} to express multi-dimensional and mixed unit distances;
    \begin{equation}
        d_M \left( \bar{x}, \bar{y} \right) = \sqrt{ \left( \bar{x} - \bar{y} \right)^{T} S^{-1} \left( \bar{x} - \bar{y} \right)  }
    \label{eqn:mahalanobis}
    \end{equation}
    \noindent where $S$ is the covariance matrix of all stars in Sets 1 and 2, and $\bar{x}$ and $\bar{y}$ are the 6D coordinate vectors for the target star and a star in Set 2, respectively (i.e. $\bar{x} = (x, y, z, v_x, v_y, v_z)$).  
    We calculated $d_M$ between the target star (from Set 1) and each star in Set 2, and identified the target's 20th nearest phase-space neighbour at Mahalanobis distance, $d_{M, ~20}$ (W20). 
    \item To obtain the target's local phase-space density we inverted this distance, $\rho_{M,~20} = 20 \cdot d^{-6}_{M,~20}$. 
    \item We repeated Step 5 for each target star in Set 1, and normalised by the median to determine their relative phase-space densities, $\widetilde{\rho}_{M,~20}$. 
\end{enumerate}
Following this prescription, we calculated phase-space densities for all 3176 host stars with sufficient Set 1 neighbours.

As all of our host stars were within 1\,kpc of the Sun, the effect of converting to Galactocentric coordinates would have been minimal. Thus, to reduce the computational complexity of our calculations in Step 4, we used heliocentric Cartesian coordinates ($x = d \cos{\alpha} \cos{\delta}$, $y = d \sin{\alpha} \cos{\delta}$, $z = d \sin{\delta}$, $v_x = v_r \cos{\alpha} \cos{\delta} - d \, v_\alpha^\star \sin{\alpha} - d \, v_\delta \, \cos{\alpha} \sin{\alpha}$, etc) in Equation~\ref{eqn:mahalanobis}. 
% Relative PSD, looking for velocity and spatial clusters, so the frame does not matter [SER/ES 19/12/2025]
%We calculated $d_M$ between the target star (from Set 1) and each star in Set 2, and identified the target's 20th nearest phase-space neighbour at Mahalanobis distance, $d_{M, ~20}$ (W20).
%We set $N = 20$, in line with \citet{2020Winter}, who found that small changes in $N$ did not affect their conclusions.

%Step 5: To obtain the target's local phase-space density we inverted this distance, $\rho_{M,~20} = 20 \cdot d^{-6}_{M,~20}$. 
%Step 6: We repeated Step 5 for each target star in Set 1, and normalised by the median to arrive at their relative phase-space densities, $\widetilde{\rho}_{M,~20}$. 
%Following this prescription, we calculated phase-space densities for all 3176 host stars with sufficient Set 1 neighbours. 

\begin{figure*}[ht]
    \centering    
    \includegraphics[width=\linewidth]{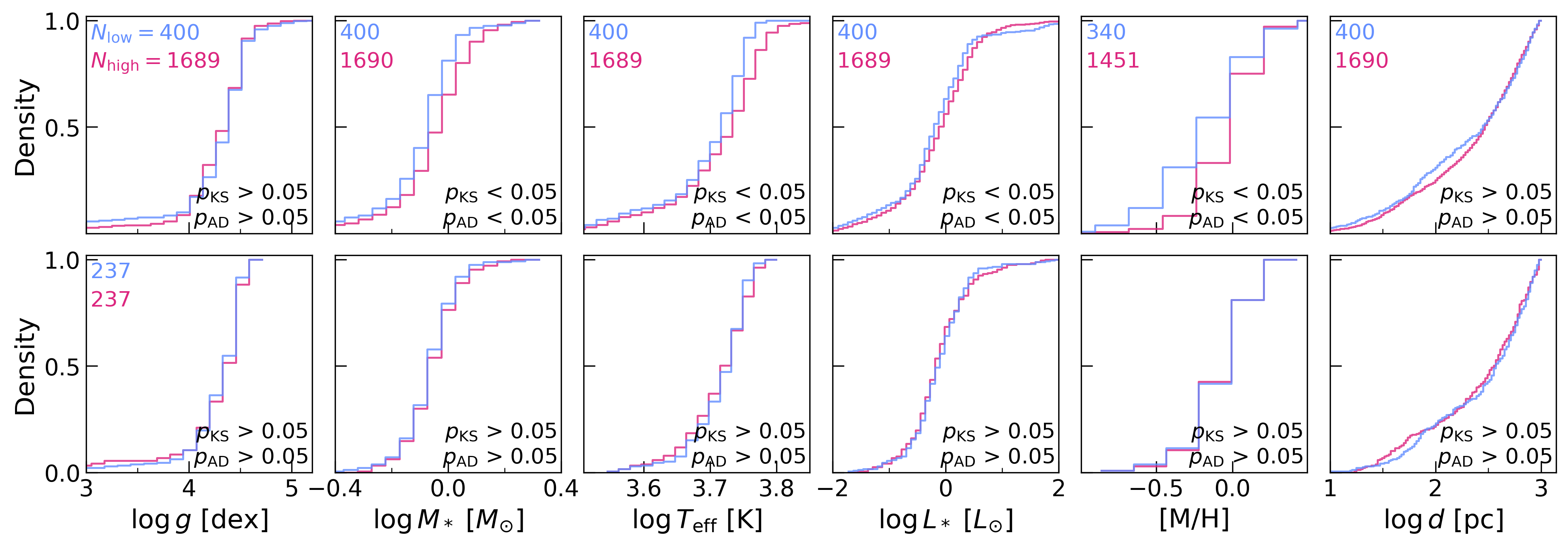}
    \caption{Astrophysical parameters of exoplanet host stars. 
    Cumulative distributions of (left to right) the logarithms of stellar surface gravity, mass, effective temperature, luminosity, bulk metallicity, and distance for our low (blue) and high (magenta) phase-space density host stars before (top row) and after (bottom row) we control for differences between the two subsamples.}
    \label{fig:ap_cdfs}
\end{figure*}

%--------------------------------------------------------------------
\subsection{Phase-space density classification}

After calculating the relative phase-space densities of a host star and its neighbours in Set 1, we plotted them as a histogram. 
To test whether both low and high phase-space density populations were present, we fitted two models, a single-component Gaussian (Model 1) and a two-component Gaussian (Model 2). 
Before fitting, we removed host star neighbours with $\widetilde{\rho}_{M,~20} > 50$ and automatically classified them as residing in high phase-space density, as stars with such high phase-space densities tend to be associated with gravitationally bound clusters \citep[W20;][]{2025Kontiainen}. 

We tested whether the added complexity in Model 2 was statistically justified by comparing the Akaike information criterion \citep[AIC;][]{1974Akaike} and Bayesian information criterion \citep[BIC;][]{1978Schwarz} of the two fits. 
In the vast majority of cases, the information criteria for Model 2 were lower than those for Model 1, confirming bimodal distributions in 98.9\% (3143) of the host stars' neighbourhoods. 
% significantly lower
Figures~\ref{fig:spatial_v_psd_eg}\,c and f show examples of the phase-space distributions of neighbours around two host stars, where there are clearly two stellar phase-space populations.

To classify a host star as a member of the low or high phase-space density population, we evaluated the low and high phase-space density curves at the host star phase-space density, $g_{\rm low}(\widetilde{\rho}_{M})$ and $g_{\rm high}(\widetilde{\rho}_{M})$, respectively, and normalised by the combined fit (their sum), $g(\widetilde{\rho}_{M})$. 
This produced probabilities that the host belonged to the local low ($p_{\rm low}$) and high ($p_{\rm high}$) stellar phase-space groups -- i.e. $p_{\rm high} = g_{\rm high}(\widetilde{\rho}_{M}) / g(\widetilde{\rho}_{M})$, and $p_{\rm low} + p_{\rm high} = 1$. 
% TODO: The ``This" probably needs editing but it's a bit complicated... [09/11/2026]

We classified hosts with $p_{\rm low}$\,$>$\,0.84 as low phase-space density, $p_{\rm high}$\,$>$\,0.84 as high phase-space density, and those with neither as ambiguous. As outlined by W20, the 0.84 threshold represents a compromise between maximising sample size while minimising the chance of misclassification. Reasonable changes in this value had little impact on their results (e.g. W20 Extended Data Fig.~2).
In total, 401 host stars were assigned low phase-space density, 1722 high, and 1020 ambiguous. 

%%%% Comparison with Kontiainen+25 PSDs
To test the effect of using Cartesian coordinates and heterogeneous datasets to calculate host star phase-space densities, we compared our $\widetilde{\rho}_{M,~20}$ with those  by \citet{2025Kontiainen}, who used Galactocentric coordinates and GDR3 6D astrometry exclusively. We found that our $\widetilde{\rho}_{M,~20}$ estimates agreed well, with mean offset 0.018 (15.2\% mean relative offset). % and offset standard deviation 0.125.
Our phase-space density classifications agreed in 71\% of the cases, while 27.7\% of hosts were classified as having ambiguous phase-space density in one study, but low or high in the other. 
%In 13.7\%, we classified stars as having ambiguous phase-space density which \citet{2025Kontiainen} classified as low or high. In 14.0\%, they classified hosts as ambiguous which we classified as low or high. 
Our classifications were only completely mismatched (i.e. low as high or vice versa) 0.44\% of the time. 
%We only had completely mismatched classifications (i.e. low as high or vice versa) 0.44\% of the time. 
To reduce the computational complexity of their phase-space density calculations, \citet{2025Kontiainen} set an upper limit of 600 stars on the number of Set 1 neighbours used to characterise the local environment. In contrast, we set no upper limit. 
It is plausible that the differences between our classifications of ambiguous phase-space density environments is due to this difference. 
Overall, the differences between our datasets and methodologies had little effect on our final phase-space density classifications, which agreed for the majority of hosts (71\%) and only differed to the extremes in less than 1\% of our overlapping samples (2036 hosts).

%-----------------------------------------------------------------
\subsection{The properties of host stars and their planets in low and high stellar phase-space density environments} 

After classifying the exoplanet host stars as residing in low, high, or ambiguous phase-space density, we compared the stellar populations to identify any differences which could bias their exoplanet populations. 
First, we compared their cumulative distributions in $\log{g}$, $\log{M_\star}$, $\log{T_{\textrm{eff}}}$, $\log{L_\star}$, [M/H], and $\log{d}$, as shown in Fig.~\ref{fig:ap_cdfs} (top row) for low (blue) and high (magenta) phase-space density host stars. 
We used the logarithms of $M_\star$, $T_{\textrm{eff}}$, $L_\star$, and $d$ in order to better analyse their extremes. 
% TODO: You may wish to say more about why they are in log, check what they look like not in log [04/11/2026]
% The trend between sE/sN occurence and st mass is linear. 

We tested whether the two subsamples were statistically equivalent or distinct using two-tailed Kolmogorov-Smirnov \citep[KS;][]{1933Kolmogorov, 1948Smirnov} and Anderson-Darling \citep[AD;][]{1952Anderson, 1962Anderson} tests. Our null hypothesis, $H_{0}$, was that the low and high phase-space density subsamples were drawn from the same distribution if the p-values, $p_{\rm KS}$ and $p_{\rm AD}$, were above 0.05. 
The outcomes of the KS and AD tests are displayed in the bottom-right corners of each subplot in Fig.~\ref{fig:ap_cdfs}, with the exact values available in Table~\ref{table:st_ks_ad_tests}. 
The distributions in $\log{g}$ and $\log{d}$ (Fig.~\ref{fig:ap_cdfs}, top row, far left and right, respectively) were statistically indistinguishable (p\,$>$\,0.05), but the distributions of $\log{M_\star}$, $\log{T_\mathrm{eff}}$, and [M/H] were not (p\,$<$\,0.05). 
All three of these parameters tended to be greater in the high phase-space density host star population. 

As giant planet occurrence scales with host star metallicity, and, to a lesser extent, host mass (and thus effective temperature and luminosity), we expected to see an excess of giant planets in high phase-space density when compared to low, which is exactly what we observed. 
In low phase-space density, 25.0\,$\pm$\,2.5\% of the planets were gas giants, whereas gas giants constituted 33.7\,$\pm$\,1.4\% of the plants in high phase-space density. 
We also observed an excess of HJs in high phase-space density when compared to low. HJs made up  8.3\,$\pm$\,1.3\% of the planets in low phase-space density but 17.3\,$\pm$\,1.0\% of those in high. 
Overall, planetary masses and radii tended to be higher in high phase-space density (Fig.~\ref{fig:pl_cdfs_pre_control}). 
Due to the differences between the APs of host stars in low and high phase-space density, we cannot determine whether the observed differences in their planetary populations reflect stellar phase-space density or distinct stellar mass and metallicity regimes. 

\begin{figure}[ht]
    \centering
    \includegraphics[width=\linewidth]{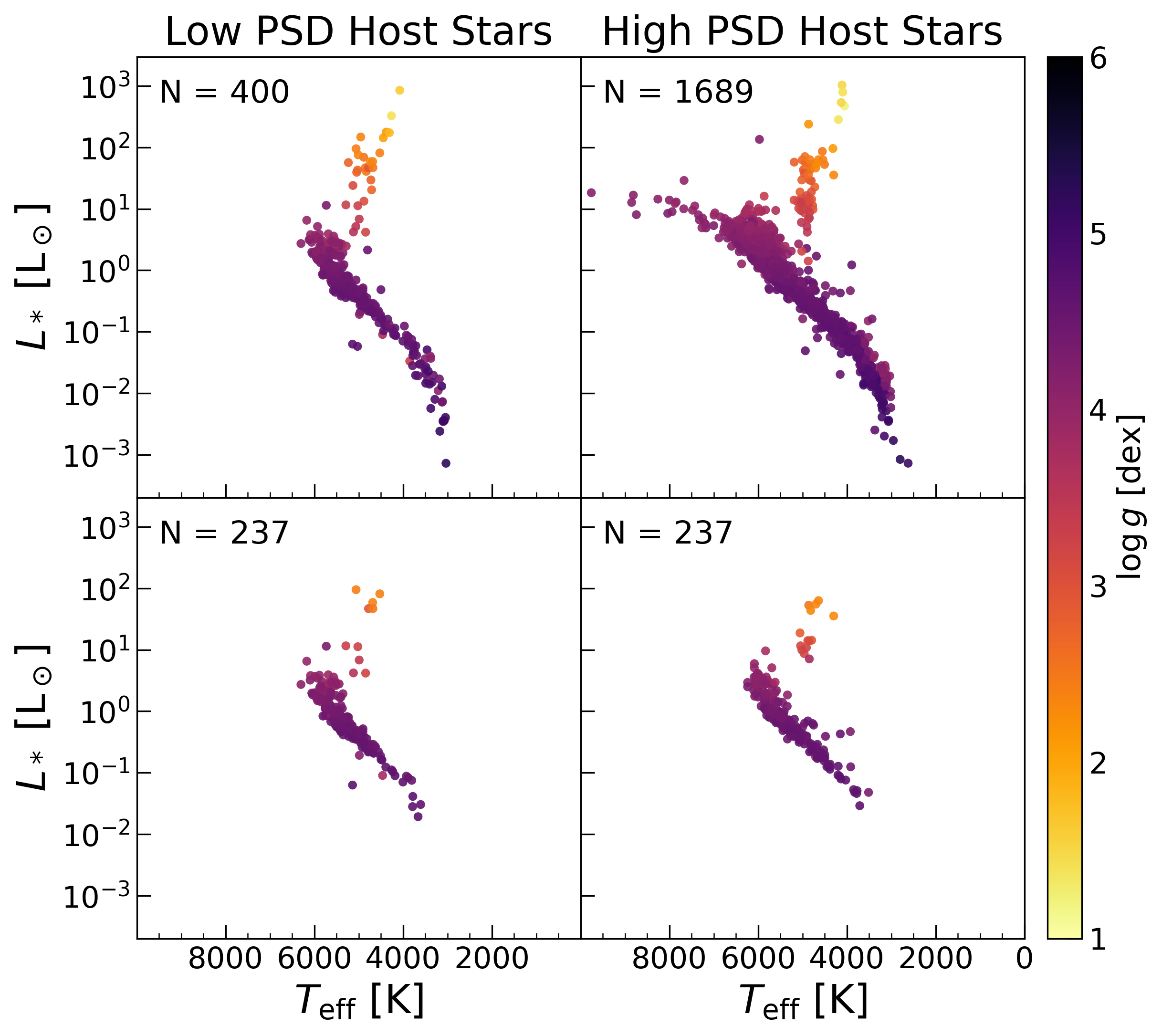}
    \caption{%Exoplanet host star HR diagrams. 
    Hertzsprung-Russell (HR) diagrams for exoplanet host stars in low (left column) and high (right column) stellar phase-space environments, both before (top row) and after (bottom row) we control for differences in the stellar APs of the two subsamples. The colour bar represents $\log{g}$ and numbers in the top left of each subplot denote the number of stars in the subsample with both luminosity and effective temperature available.}
    \label{fig:hr_logg}
\end{figure}

\begin{table}[ht]
\centering
\caption{Results of KS and AD tests.}
\begin{tabular}{l cc cc}
\hline
\hline
%\cline{2-5}
                                                     & \multicolumn{2}{c}{Pre-controls}                               & \multicolumn{2}{c}{Post-controls}                            \\ 
                                                     \hline
                                                     %\cline{2-5} 
                                                     & \multicolumn{1}{c}{$p_\mathrm{KS}$} & \multicolumn{1}{c}{$p_\mathrm{AD}$} & \multicolumn{1}{c}{$p_\mathrm{KS}$} & $p_\mathrm{AD}$ \\ \hline
\multicolumn{1}{l}{\textbf{$\log g$}}              & 
\multicolumn{1}{c}{0.0801}                    & 0.0564                   & 
\multicolumn{1}{c}{0.176}                    & 0.25                     \\ 

\multicolumn{1}{l}{\textbf{$\log M_\star$}}            & 
\multicolumn{1}{c}{0}                 & 0.001                    & 
\multicolumn{1}{c}{0.0629}                   & 0.0862                   \\ 

\multicolumn{1}{l}{\textbf{$\log T_\mathrm{eff}$}} & 
\multicolumn{1}{c}{0}                 & 0.001                    & 
\multicolumn{1}{c}{0.310}                    & 0.190                     \\ 

\multicolumn{1}{l}{\textbf{$\log L_\star$}}            & 
\multicolumn{1}{c}{0.0293}                   & 0.00352                   & \multicolumn{1}{l}{0.869}                    & 0.25                     \\ %\hline
\multicolumn{1}{l}{[M/H]}             & 
\multicolumn{1}{c}{0}                 & 0.001           & 
\multicolumn{1}{c}{0.869}                    & 0.25                     \\ 

\multicolumn{1}{l}{\textbf{$\log d$}}              & 
\multicolumn{1}{c}{0.0743}                    & 0.135                    & 
\multicolumn{1}{c}{0.804}                    & 0.25                     \\ \hline
\end{tabular}
\tablefoot{The columns show the p-values for the KS and AD tests ($p_{\mathrm{KS}}$ and $p_{\mathrm{AD}}$) before and after controlling for stellar parameters. We note that $p_{\mathrm{AD}}$ is floored at 0.001 and capped at 0.25.}
\label{table:st_ks_ad_tests}
\end{table}

\begin{figure}[ht]
    \centering
    \includegraphics[width=\linewidth]{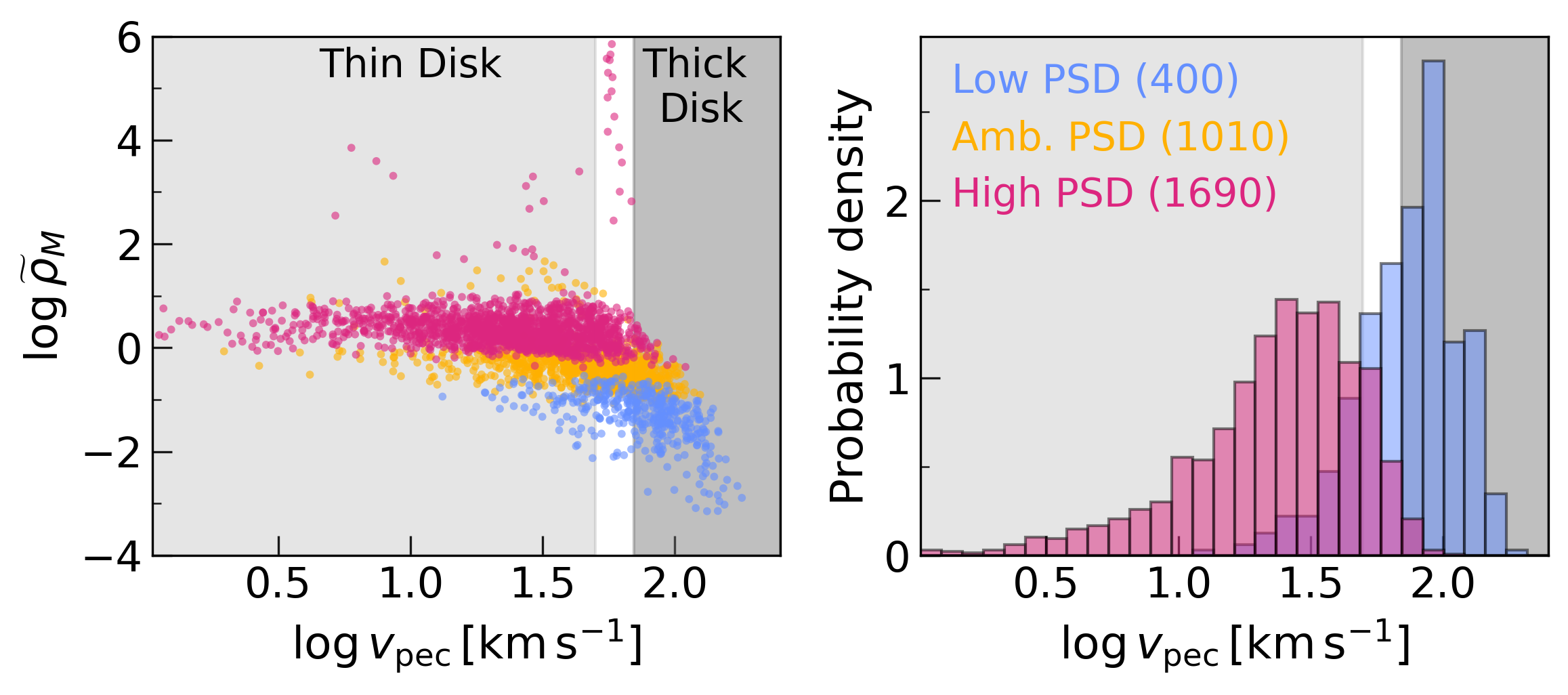}
    \caption{The relationship between stellar peculiar velocity ($v_\mathrm{pec}$) and relative phase-space density ($\widetilde{\rho}_{M}$) for exoplanet host stars (left panel), and their $v_\mathrm{pec}$ distributions (right panel), before we apply multi-variate bin matching. 
    Light and dark grey shaded regions denote $v_\mathrm{pec}$ typical of thin and thick disk stars, respectively \citep{2014Bensby}.}
    \label{fig:v_pec_pre_control_single_col}
\end{figure}

To gain a better understanding of the physical interpretation of stellar phase-space density, and the potential origins of the low and high phase-space density stellar populations, we compared their kinematics.
%We also compared the kinematics of host stars classified as low, ambiguous, and high phase-space density. 
We calculated host star peculiar velocities, $\nu_{\rm pec}$, while correcting for the solar motion $(U_{\odot},\,V_{\odot},\,W_{\odot}) = (11.1,\,12.24,\,7.25) ~\textrm{km s}^{-1}$ \citep{2010Schonrich}. 
In Fig.~\ref{fig:v_pec_pre_control_single_col} (left panel), we show host star relative phase-space density, $\log{\widetilde{\rho}_{M}}$, as a function of $\log{\nu_{\rm pec}}$, with host stars classified as low phase-space density denoted by blue dots, ambiguous by yellow and high by magenta. 
As also observed by \citet{2022Mustill}, there is a non-linear decrease in $\log{\widetilde{\rho}_{M}}$ with increasing $\log{\nu_{\rm pec}}$. 
In Fig.~\ref{fig:v_pec_pre_control_single_col} (right panel), it becomes apparent that high phase-space density stars tend to have the lowest peculiar velocities (median 25.24\,km\,s$^{-1}$) and the low phase-space density stars the highest (median 78.83\,km\,s$^{-1}$). 
Most (87.5\%) of the high phase-space density host star $\nu_{\rm pec}$ are consistent with those of Galactic thin disk stars (light grey shaded region), which are relatively young. In contrast, the majority (60.2\%) of low phase-space density stars have $\nu_{\rm pec}$ typically associated with the older thick disk population \citep{2014Bensby}. 
The differences between their $\nu_{\rm pec}$ distributions demonstrate that the low and high phase-space density classifications reflect distinct stellar kinematic populations, potentially with different ages.

% NOTE: The lower number of low and high PSD hosts is due to the mass cut that I did before applying multi-variate bin matching [11/11/2026]

%-----------------------------------------------------------------
\subsection{Host star property controls}\label{section:controls}

To reduce bias in our stellar populations, we implemented a randomised re-sampling method that selects low, ambiguous, and high phase-space density subsamples with statistically indistinguishable stellar parameter distributions. %, used in our main analysis.
Due to the interconnected nature of stellar position-velocity clustering and stellar age, we chose not to attempt to control for differences between the ages of field and overdensity stars, as such a control could create kinematically similar subsamples, reducing the effectiveness of our study. 
Furthermore, when we compared age estimates from CKS DR2, the NEA, and the GDR3 {\tt FLAME} pipeline, we found extremely poor agreement (Fig.~\ref{fig:age_diffs}), leaving us no means to assess their accuracy. 
This poor agreement is likely due to the slow evolution of late-type stars and the effect of degeneracies (age--mass--metallicity--distance) on the results of isochrone fitting methods. 
Instead, we focused our controls on $T_\mathrm{eff}$ (linked to stellar mass), [M/H], and $d$. 

Multi-variate matching methods are often applied to this type of problem by matching observed targets to their nearest neighbour(s) in a control dataset or by matching distribution quantiles \citep[e.g.][]{1973CochranRubin, 2025Tu, 2025Kontiainen, 2001OBrien, 2015Sgouropoulos}. These techniques were not apt for our purposes, so we developed our own method to sequentially match subsamples across multiple variables by matching bins, multi-variate bin matching, yielding statistically indistinguishable distributions. 
To explain the process, we will use $\log{d}$ as an example. 
%The distributions in mass, teff, lum, and distance were very bunched towards low values so it was difficult to visually and statistically notice differences between the distributions. Thus, when we applied the controls and when we plot the parameters, we take their logarithms to base 10. 

Firstly, we determined an appropriate bin width for the $\log{d}$ histograms.
We calculated the differences between $\log{d}$ in all catalogues where it was mutually available, $\delta \log{ d_{ij}}$, where $i$ is each host star $\log{d}$ and $j$ is each catalogue. 
We calculated the standard deviation of each set of residuals, $\sigma_{\delta \log{d_{ij}}}$, and set the bin width as the largest standard deviation, $\max{\sigma_{\delta \log{d_{ij}}}}$\,=\,0.133, thereby ensuring that we did not resolve beyond the agreement between data sources. 
%This ensured that we did not resolve beyond the agreement between data sources. 

We divided our $\log{d}$ sample into low and high phase-space density, and drew the two subsamples’ histograms with common bin edges, defined by the bin width above. 
For each bin, we found the subsample that contained the lowest counts, $N_{\min}$, 
and randomly resampled $N_{\min}$ data points from the same bin in the other subsample, yielding two subsamples of the same length. 

Finally, we checked the results of the $\log{d}$ control by performing KS and AD tests between the low and high phase-space density distributions of the six stellar APs of interest. 
%: $\log{g}$, $\log{M_\star}$, $\log{T_{\textrm{eff}}}$, $\log{L_\star}$, [M/H], and $\log{d}$.
If their distributions were such that we could accept $H_0$ ($p_{\rm KS}$, $p_{\rm AD}$\,$>$\,0.05), we concluded that the they contained statistically indistinguishable stellar populations and could be used to probe the effect stellar phase-space clustering on their planetary populations. 

We selected parameters to apply multi-variate bin matching to based on differences in the original stellar AP distributions in Fig.~\ref{fig:ap_cdfs} (top row).  
As the original $\log{M_\star}$, $\log{T_\mathrm{eff}}$, $\log{L_\star}$, and [M/H] distributions were distinct, we initially focused on matching bins in $\log{T_\mathrm{eff}}$ (linked with stellar mass, but better constrained) and [M/H]. 
This tended to yield subsamples with differing $\log{d}$ distributions, so we also matched for this parameter. 
Thus, we found that matching bins in $\log{T_\mathrm{eff}}$, then [M/H], and finally $\log{d}$ often yielded statistically indistinguishable subsamples while maximising sample size.
The multi-variate bin matching algorithm struggled to match stellar mass distributions due to high-mass outliers in the high phase-space density subsample, so, we limited the subsample to stars with masses below 2.1\,$\mathrm{M}_\odot$, to match the maximum mass in low phase-space density. This mass constraint removed 36 high phase-space density hosts. 
%(reaching $10.94~\textrm{M}_\odot$). 
% high PSD hosts in the end (minus the 36) 1690

We performed a leave-one-out analysis to test the efficiency of each individual AP in controlling the sample (Appendix~\ref{section:matching_testing}). We found that not controlling for [M/H] lead to the greatest discrepancy in the proportions of HJs in low and high phase-space density, followed by effective temperature (alongside mass), and distance (Table~\ref{tab:matching_testing}). %Not controlling for $\log{g}$ had a minimal effect on the HJ proportions, likely because $\log{g}$ differences between the subsamples was minimal and $\log{g}$ is sufficiently degenerate to typically be controlled through the other parameters.  

Due to its random nature, the fact that we matched on APs sequentially, and the interconnected nature of the APs, the matching algorithm was not always successful. 
Thus, we repeated the controls 1000 times, and only retained runs that produced low and high phase-space density subsamples where $p_{\rm KS}$, $p_{\rm AD}$\,$>$\,0.05 for all six stellar APs (98 runs). 
Of these successful runs, we compiled our ``main" sample from that which yielded the highest $\log{d}$ $p_\mathrm{KS}$, as shown in the bottom row of Fig.~\ref{fig:ap_cdfs}. 
We applied this additional $\log{d}$ constraint because we found that minor differences in the stellar distance distributions had an observable impact on exoplanet parameters. 

Our selected sample's low, ambiguous, and high phase-space density subsamples each contain 237 stars hosting 331, 331, and 337 planets, respectively, i.e. 17.2\% of our original sample, with $\sim$\,6\% in each subsample. % [09/11/2026]
%This produced new low, ambiguous, and high phase-space density subsamples, each containing 237 stars hosting 331, 331, and 337 planets, respectively, i.e. 17.2\% of our original sample, with $\sim$\,6\% in each subsample. 
% 17.2% of the original 4115 hosts in the NEA 
The majority of low and high phase-space density planets are transit detections (78.5\% low, 81.0\% high), followed by RV detections (21.1\% low, 16.6\% high). 
The leading exoplanet detection facilities for both the low and high phase-space density subsamples are \textit{Kepler} \citep[55.3\% low, 53.4\% high;][]{2010Borucki}, K2 \citep[8.8\% low, 11.9\% high;][]{2014Howell}, and TESS \citep[8.5\% low, 8.6\% high;][]{2014Ricker}. 

To verify that the resampled low and high phase-space density stellar populations were similar, we examined their HR diagrams in Fig.~\ref{fig:hr_logg} (bottom row), which follow similar distributions.
Both the low and high phase-space density host star subsamples are primarily composed of main sequence (MS) stars, with similar proportions of post-MS stars. 
%TODO: you could add percentages here, but it is pretty clear in the plot either way.

Even after multi-variate bin matching, our main low and high phase-space density subsamples appear to be drawn from differing Galactic kinematic populations (Fig.~\ref{fig:v_pec_hist_post_control}).
Most (89.0\%) high-phase-space density hosts have $\nu_{\rm pec}$ typical of the younger thin Galactic disk, and most (54.4\%) low phase-space density hosts have $\nu_{\rm pec}$ consistent with those of the older thick disk. Multi-variate bin matching had little impact on the median peculiar velocities, which were 24.09\,km\,s$^{-1}$ for high and 73.09\,km\,s$^{-1}$ for low phase-space density hosts after multi-variate bin matching.

%--------------------------------------------------------------------
\subsection{Statistical comparison of exoplanet parameters}

As our exoplanet sample is made up of a variety of detection and characterisation methods, incorporating their parameter measurement uncertainties in our analysis was crucial. 
To compare the error-aware parameters of exoplanets in the final low and high phase-space density subsamples, we applied energy statistics, namely, non-parametric tests sensitive to differences in the shape, location, and tails of distributions \citep[overview available in][]{2013Szekely}. 
Energy statistics are implemented as permutation tests, allowing for a natural approach to error incorporation via resampling \citep{2002Rizzo, 2004Szekely, 2004Baringhaus}.  
Furthermore, energy statistics are described by smooth functions that respond consistently to small perturbations, unlike KS and AD tests which are described by step functions that behave erratically under this approach. 

To compare, for example, low and high phase-space density exoplanet $\log{r_p}$ (=\,$x$), with true cumulative distribution functions (CDFs) $F(x)$ and $G(x)$, respectively, we calculated the energy distance between them, defined as,
\begin{equation}
    \varepsilon = 2 \int_{-\infty}^{\infty} \left(F(x) - G(x)\right)^2 \,\mathrm{d}x \mathrm{,}
\end{equation}
which is zero if and only if they follow the same distribution (full definition given in Eq.~\ref{eqn:ed_full}). 

We calculated the energy distance for the observed data sets, $\varepsilon_\mathrm{obs}$, and then normalised it by dividing by the standard deviation of the pooled (combined) data, $s_p$ (Eq.~\ref{equation:s_p}), to generate the dimensionless standardised energy distance, $\varepsilon_\mathrm{sdev}$. 
$\varepsilon_\mathrm{sdev}$ provides a measurement of the effect size, typically independent of sample size, unlike statistical significance \citep{2012Sullivan}. 
In log space, $\varepsilon_{\rm sdev}$ gives us the relative difference. For example, $\varepsilon_{\rm sdev}$\,=\,0.2\,dex in $\log{r_p}$ implies a factor of 1.6 radius difference between the two subsamples. 
Following thresholds typically applied to effect sizes in the medical and social sciences, a statistically significant difference (i.e. where $p$\,$<$\,0.05) is considered physically small if $\varepsilon_\mathrm{sdev}$\,$<$\,0.2, and large if $\varepsilon_\mathrm{sdev}$\,>\,0.8 \citep[e.g.][]{1988Cohen, 1992Cohen, 2012Sullivan, 2019Brydges}.

To generate the null distributions, we implemented the following permutation test over $10^5$ iterations: we perturbed the observed data within their asymmetric error bounds ($X_\mathrm{pert}$, $Y_\mathrm{pert}$), pooled (combined) the perturbed datasets ($Z_\mathrm{pool} = [X_\mathrm{pert} \ Y_\mathrm{pert}]$), randomly re-drew null datasets from the pooled data ($X_\mathrm{null}$, $Y_\mathrm{null}$), and calculated the energy distance between them, i.e. the ``null" energy distance, $\varepsilon_\mathrm{null}$. 
We calculated the observed p-value, $p_\mathrm{obs}$, as the fraction of $\varepsilon_\mathrm{null}$ that exceeded $\varepsilon_\mathrm{obs}$. 
Our null hypothesis was that the low and high phase-space density $\log{r_p}$ were described by the same distribution if $p_\mathrm{obs}$\,$>$\,0.05. 

In each iteration, we also calculated the energy distance between the perturbed subsamples (before pooling the data), $\varepsilon_\mathrm{pert}$, 
which we used to calculate the p-value for the perturbed data $p_\mathrm{pert}$ as the proportion of $\varepsilon_\mathrm{null}$ that exceeded the mean of $\varepsilon_\mathrm{pert}$. We employ $p_\mathrm{pert}$ to characterise the effect of measurement uncertainty biases (skew) on our results. 
% to check whether measurement errors inflated or reduced apparent differences between the subsamples. 

We provide the distribution of null energy distances between low and high phase-space density $\log{r_p}$ in Fig.~\ref{fig:pl_mc_cfds}~a. The blue vertical line denotes $\varepsilon_\mathrm{obs}$, which is offset to the right (higher energy distance) of the peak of $\varepsilon_\mathrm{null}$. In this example, only 0.4\% of the simulated null samples produced energy distances greater than the observed samples, so we reject the null hypothesis that low and high phase-space density $\log{r_p}$ are drawn from the same population.

%--------------------------------------------------------------------
\subsubsection{Energy distance sensitivity tests}
To test the sensitivity of energy statistics in the context of this work, we simulated known shifts in our HJ populations and searched for the point at which these became observable as $p_\mathrm{obs}$\,$<$\,0.05 in each exoplanet parameter. 
We defined HJs individually for each parameter as planets with $r_p$\,$>$\,9\,$\mathrm{R}_\oplus$, $m_p$\,$>$\,90\,$\mathrm{M}_\oplus$, $P$\,$<$\,10\,days, $a_p$\,$<$\,0.08\,au, and $e$\,$<$\,0.25. Thus, our HJ definition included all gas giants when we looked at radius and mass, all hot planets when we looked at period and semi-major axis, and all near-circular-orbit planets when we looked at eccentricity. 

Here we provide an example of our procedure for $\log{r_p}$. Our main sample contains radii for 244 and 253 planets in low and high phase-space density. Taking the lower number as our sample size, we randomly selected 244 planets from our original parent sample, irrespective of phase-space density classification, to form the first sample. We calculated the proportion of HJs in that sample, decided by what percentage we would increase the number of HJs in our second sample, for example, 10\%, and calculated the number of non-HJ planets that we would need to replace with HJs to achieve a 10\% increase, $N$.

To build our second sample, we removed $N$ non-HJs from the first sample, and replaced them with $N$ HJs from the original parent sample (without duplication). For the purpose of the $\log{r_p}$ sensitivity test, a HJ was any planet with $r_p$\,$>$\,9\,$\mathrm{R}_\oplus$ (i.e. any gas giant). 
We performed energy distance tests between the two samples, and increased the number of HJs in the second sample until $p_\mathrm{obs}$\,$<$\,0.05. 
For $\log{r_p}$, we were able to detect an 18\% difference in the HJ occurrence of the two subsamples as $p_\mathrm{obs}$\,=\,0.040, yielding standardised energy distance $\varepsilon_\mathrm{sdev}$\,=\,0.029. In our $\log{r_p}$ tests, a 17\% difference in HJ occurrence was not detectable ($p_\mathrm{obs}$\,=\,0.116, $\varepsilon_\mathrm{sdev}$\,=\,0.018). 

We repeated this process with $\log{m_p}$, $\log{P}$, $\log{a_p}$, and $e$. Table~\ref{tab:ed_sensitivity} summarises the resulting detection efficiencies. For detectable differences in the test distributions, $\varepsilon_\mathrm{sdev}$ varies between 0.019 ($\log{P}$) and 0.062 ($e$), both for 10\% differences in HJ occurrence. Thus, we can calibrate our $\varepsilon_\mathrm{sdev}$ thresholds, and say that, where $p_\mathrm{obs}$\,$<$\,0.05, an $\varepsilon_\mathrm{sdev}$\,$>$\,0.02 may be reflective of a small ($\sim$10\%) difference in the occurrence of at least one planetary population in our low and high phase-space density subsamples. 

\begin{table}[]
    \centering
    \caption{Results of energy distance sensitivity tests for each exoplanet parameter studied.}
    \begin{tabular}{l c c c c}
    \hline \hline
    Parameter      & Sample size    & \% increase & $p_\mathrm{obs}$ & $\varepsilon_\mathrm{sdev}$ \\
    \hline
    $\log{r_p}$     & 244            & 18          & 0.040             & 0.029                     \\
    %$\log{m_p}$     & 141            & 10          & 0.052             & 0.043                     \\
    $\log{m_p}$     & 141            & 11          & 0.015             & 0.062                     \\
    $\log{P}$       & 293            & 11          & 0.045             & 0.019                     \\
    $\log{a_p}$     & 208            & 10          & 0.048             & 0.028                     \\
    $e$            & 102            & 10          & 0.028             & 0.062                     \\
    \hline
    \end{tabular}
    \tablefoot{The (sub)sample sizes used in the tests, the percentage increase in HJ occurrence that led to a detected difference in the two subsample distributions, the p-value for that test ($p_\mathrm{obs}$), and corresponding standardised energy distance ($\varepsilon_\mathrm{sdev}$). %The sample sizes correspond to the size of the smaller sample used in our main analysis.
    }
    \label{tab:ed_sensitivity}
\end{table}

%-----------------------------------------------------------------
%-----------------------------------------------------------------
\section{Results}\label{section:results}

%-----------------------------------------------------------------
\subsection{Individual exoplanet properties}\label{section:results_main_pl_props}

\begin{figure*}[ht]
    \centering
    \includegraphics[width=0.8\linewidth]{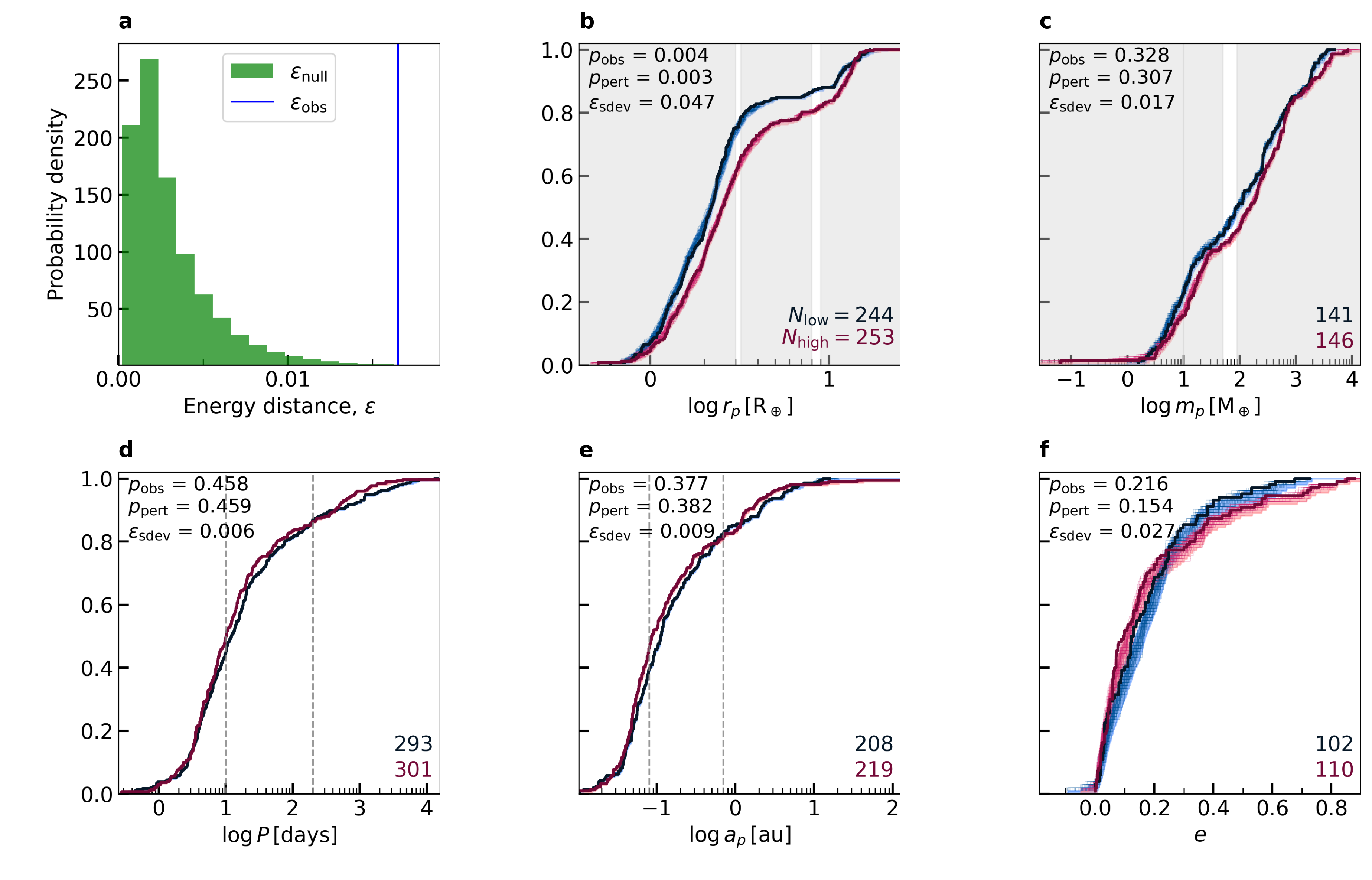}
    \caption{An example of the a null energy distance distribution (in planetary radius) and distributions of the properties of exoplanets in low (dark blue) and high (dark red) stellar phase-space density environments. 
    \textbf{(a)} The blue line denotes the energy distance between the final low and high phase-space density (PSD) subsamples' logarithmic planetary radius ($\log{r_{\mathrm{p}}}$) distributions. 
    The green histogram represents the energy distances between their null distributions ($\varepsilon_\mathrm{null}$). 
    \textbf{(b-f)} The light blue and light magenta regions are the $95\%$ confidence bounds obtained by perturbing the data. The numbers of planets in low ($N_{\mathrm{low}}$) and high ($N_{\mathrm{high}}$) phase-space density are shown in dark blue and red, respectively, in the bottom-right corner of each subplot. 
    We report the observed p-value ($p_{\mathrm{obs}}$), the p-value for the perturbed dataset ($p_{\mathrm{pert}}$), and the standardised energy distance between the distributions ($\varepsilon_{\mathrm{sdev}}$).
    Grey shaded regions separate rocky ($r_p < 3 ~\mathrm{R}_\oplus$, $m_p < 10 ~\mathrm{M}_\oplus$), Neptune-like ($3.2 < r_p < 8 ~\mathrm{R}_\oplus$, $10 < m_p < 50 ~\mathrm{M}_\oplus$), and gas giant ($r_p > 9 ~\mathrm{R}_\oplus$, $m_p > 90 ~\mathrm{M}_\oplus$) planets, while dashed lines separate hot ($P < 10$~days, $a_p < 0.08$~au), warm ($10 < P < 50$~days, $0.08 < a_p < 0.7$~au), and cold ($P > 50$~days, $a_p > 0.7$~au) planets.}
    \label{fig:pl_mc_cfds}
\end{figure*}
% TODO: Replace AU with au in figures [02/11/2026]

Figure \ref{fig:pl_mc_cfds}(b-f) displays the cumulative distributions of the properties of exoplanets in our main low (blue) and high (magenta) phase-space density subsamples. 
Of the 668 planets in our main sample, 74\% (497) of the planets have observationally measured radii available, yielding a good sample size for comparing the radii of planets in low and high phase-space density.  
As can be seen in Fig.~\ref{fig:pl_mc_cfds}~b, the observed distributions of $\log{r_p}$ are distinct ($p_\mathrm{obs}$\,=\,0.004), with high phase-space density planets tending to have greater radii. 
%These differences are due to an excess of low phase-space density planets with radii $\log{r_p}$\,$<$\,0.5 ($r_p$\,$<$\,3.2\,$\mathrm{R}_\oplus)$, and an excess of high phase-space density planets with $\log{r_p}$\,$>$\,0.5. 
These differences are due to an excess of low phase-space density planets with radii $r_p$\,$<$\,3.2\,$\mathrm{R}_\oplus$, and an excess of high phase-space density planets with $r_p > 3.2 \mathrm{R}_\oplus$. 
The mean of the error-perturbed distributions is also indicative of distinct distributions, with the p-value decreasing to $p_\mathrm{pert}$\,=\,0.003, suggesting that the difference in $\log{r_p}$ is enhanced when accounting for skew in measurement uncertainty. 

As the $\log{r_p}$ distributions are statistically distinct, we may use the standardised energy distance to characterise the size of the difference. The value $\varepsilon_\mathrm{sdev}$\,=\,0.047\,dex represents a small overall difference, i.e. the high phase-space density planets tend to have radii a factor of 1.1 greater than those in low phase-space density. 
Although the overall difference is small, our energy distance sensitivity tests (Table~\ref{tab:ed_sensitivity}) suggest that $\varepsilon_\mathrm{sdev}$\,=\,0.047 could indicate a greater than 18\% difference in the proportion of at least one planetary population, e.g. HJs, in low and high phase-space density. 
However, when we restricted the main sample to planets with $r_p$ measurements and their host stars, the effects of multi-variate bin matching somewhat decomposed. 

When constructing our main sample via multi-variate bin-matching, we matched the low and high phase-space density subsamples as a whole, without accounting for the fact that some planets are missing certain parameters. Thus, when we compare the low and high phase-space density distributions of a single planet parameter, a small bias in their host star APs may emerge. 
%This is 
Such differences are due to survey and detection method biases; radii are calculated from transit photometry, while masses and eccentricities are typically calculated from radial velocity (RV) data.
To examine whether such differences emerged when analysing the distributions of each planetary parameter, we performed AD and KS tests on their hosts' AP distributions. 
Where any APs had $p_\mathrm{KS}$ or $p_\mathrm{AD}$\,$<$\,0.05, we have reported them alongside the exoplanet parameter results. 
When examining the APs of stars hosting planets with $r_p$ measurements, we found that their $\log{g}$ distributions were statistically distinct ($p_\mathrm{KS}$\,=\,0.0012 and $p_\mathrm{AD}$\,=\,0.0050), with high phase-space density hosts tending to have slightly higher $\log{g}$ (mean 4.44~dex) than low (mean 4.40~dex). 
In Sect.~\ref{section:rp_only}, we repeat our analysis for the ``$r_p$-only" case by limiting the original sample to planets with radius measurements, and repeating multi-variate bin matching to better control for differences in their host star APs. 

Only 43\% (287) of the planets in our main sample have observationally determined masses available in the NEA. %This 
The small proportion of planets with $m_p$ available reflects the fact that only 19\% are RV detections, with masses measured during their discovery, while 80\% are transit detections, with radius measurement possible during detection and mass measurement requiring RV follow-up. 
Figure~\ref{fig:pl_mc_cfds}~c shows us that while high phase-space density planets appear to have slightly higher $\log{m_p}$ than low phase-space density planets (by a factor of 1.04), the observed distributions (dark purple and blue solid lines, respectively) are statistically indistinguishable, with $p_\mathrm{obs}$\,=\,0.33. The same applies to the mean of the error-perturbed distributions, with $p_\mathrm{pert}$\,=\,0.31, indicating that skew in $m_p$ measurement uncertainty has little impact on our findings. 
The 95\% confidence bounds determined from the error-perturbed distributions are highlighted in light blue and light pink, for low and high phase-space density planets, respectively. 
%The $\log{m_p}$ confidence bounds overlap in several regions, including $\log{m_p}$\,$<$\,1, $\log{m_p}$\,$\sim$\,1.3 (20.0~M$_\oplus$), $\log{m_p}$\,$\sim$\,2.4 (151~M$_\oplus$), and $\log{m_p}$\,$\sim$\,3, demonstrating that the distributions are similar when accounting for measurement uncertainty. 
The $\log{m_p}$ confidence bounds overlap in several regions, including $m_p < 10 ~\mathrm{M}_\oplus$, $m_p \sim 30.0 ~\mathrm{M}_\oplus$, $m_p \sim 200 ~\mathrm{M}_\oplus$, and $m_p \sim 1000 ~\mathrm{M}_\oplus$, demonstrating that the distributions are similar when accounting for measurement uncertainty. 

%%%%Period
Orbital periods are available for 89\% (594) of the planets in our main sample. 
The tight confidence bands around the low and high phase-space density $\log{P}$ distributions in Fig.~\ref{fig:pl_mc_cfds}~d show that orbital period is one of the best constrained exoplanet properties, due to the fact that it can be determined directly from transit and radial velocity data. 
%The observed distributions of $\log{P}$ are extremely close together and overlap in many regions ($\log{P}$\,$<$\,1, $\log{P}$\,$\sim$\,1.4, and $\log{P}$\,$\sim$\,2.2). 
%, reflected in the standardised energy distance of $0.006$ (a factor of $1.01$ difference). 
The observed distributions of $\log{P}$ are extremely close together and overlap in many regions ($P \lesssim 10$~days, $P \sim 20$~days, and $P \sim 200$~days). 
The observed p-value of $0.458$ tells us that the observed distributions are statistically indistinguishable, and is very close to the p-value of the mean perturbed distributions ($p_\mathrm{pert}$\,=\,0.459), showing that error skew has little impact on this result. 

%%%%sma
While available for slightly fewer exoplanets (64\%, 472), the semi-major axes tell a similar story. 
In Fig.~\ref{fig:pl_mc_cfds}~e, the observed low and high phase-space density $\log{a_p}$ distributions are very close together, with high phase-space density $\log{a_p}$ appearing to be slightly lower (by a factor of 0.98). 
%Even though the 95\% confidence bands are tight, the distributions overlap in the regions $\log{a_p}$\,$<$\,$-1$ ($a_p$\,$<$\,0.1\,au), $\log{a_p}$\,$\sim$\,0 ($a_p$\,$\sim$\,1\,au), and $\log{a_p}$\,$>$\,0.7 ($a_p$\,$>$\,5\,au). 
Even though the 95\% confidence bands are tight, the distributions overlap in the regions $a_p$\,$\lesssim$\,0.05\,au, $a_p$\,$\sim$\,0.5\,au, $a_p$\,$\sim$\,1.0\,au, and $a_p$\,$>$\,5\,au. 
The energy distance tests tell us that the $\log{a_p}$ distributions are statistically indistinguishable, with $p_\mathrm{obs}$\,=\,0.377 and $p_\mathrm{pert}$\,=\,0.382. 
%, and the standardised energy distance of $0.009$ tells us that they only differ by a factor of $1.02$.

%%%%Eccentricity
Of the five planetary parameters we examine, eccentricity is available for the fewest planets; 32\% (212) of the planets in our main sample, with 102 in low and 110 in high phase-space density. This is because, like masses, planetary eccentricities are typically inferred from radial velocity data, and our main sample is primarily comprised of transit detections. 
%Percentage of transit detections with eccentricity measurements: 47.17%
%Percentage of RV detections with eccentricity measurements: 51.42%
%Percentage of planets with mass and eccentricity measurements: 26.65%
%Percentage of planets with mass measurements, that also have eccentricity measurements: 62.02%
The lower statistics and the indirect nature of eccentricity estimation is likely responsible for the wide 95\% confidence bounds in the $e$ distributions in Fig.~\ref{fig:pl_mc_cfds}~f. 
For both populations, we observe a skew in the confidence bounds towards higher $e$ than is observed. % and at one point ($e$\,$\simeq$\,0.15), the observed low phase-space density $e$ curve lies just above the bounds' upper limit. This shows us that uncertainties in $e$ are often skewed towards the positive. % removed 04/09/2026
%Likely because $e$ is a small number and cannot go below zero. 
%Some low $e$ measurements had uncertainties that take the values below zero. We did not remove these measurements as doing so would bias our results towards higher $e$.
The observed distributions overlap at low ($e$\,$\lesssim$\,0.05) and intermediate ($\simeq$\,0.25) $e$. Furthermore, the confidence bounds overlap in the region 0.2\,$\lesssim$\,$e$\,$\lesssim$\,0.6.
%, which is more pronounced in the coarser-binned histogram of Fig.~\ref{fig:pl_mc_hists}~e. 
The energy distance tests tell us that the observed distributions are statistically indistinguishable ($p_\mathrm{obs}$\,=\,0.216). Accounting for error skew decreases the p-value ($p_\mathrm{pert}$\,=\,0.154), but still does not suggest a significant difference. 
% 10**0.027 = 1.06

%%%%Biases in the stellar parameters of planets with eccentricities
As only a small proportion of exoplanets had $e$ available, we suspected that biases in the APs of their host stars could influence the result. 
We found that their low and high phase-space density distributions of host star $\log{g}$ ($p_\mathrm{KS}$\,=\,0.017, $p_\mathrm{AD}$\,=\,0.006) and $\log{L_\star}$ ($p_\mathrm{KS}$\,=\,0.020, $p_\mathrm{AD} = 0.043$) were statistically distinct according to both the KS and AD tests, and that $\log{d}$ was distinct according to the KS test ($p_\mathrm{KS}$\,=\,0.020). 
Thus, we later repeated our analysis when limiting the sample to exoplanets with $e$ measurements and their host stars, so that we could better control for differences between the low and high phase-space density hosts of planets with $e$ available (Sect.~\ref{section:e_only}).

%%%%% NEW %%%%%
%%%% The planet p-value CDF plots [21/08/2026]
%Demonstrate robustness across the full set of 98 successful runs: From my reading, it appears the authors select one “main” realization with the shortest distance from 98 successful runs/1000 (section 3.4) from which to do the main demographic analyses. It would strengthen the manuscript to demonstrate that the principal conclusions are robust across the other 97 successful runs. 
%To verify whether these results are % [10/11/2026]
To verify whether our main sample's exoplanet property distributions are representative of the 98 successful instances of our multi-variate bin matching, we performed KS and AD tests on each set of low and high phase-space density planet properties and examined their p-value distributions (Fig.~\ref{fig:pl_p_value_cdfs}). 
For $\log{r_p}$, $p_\mathrm{AD}$ exceeds our critical value of 0.05 in $\sim$40\% of the samples and $p_\mathrm{KS}$ exceeds 0.05 in over 60\% of the samples. 
In our main sample (Fig.~\ref{fig:pl_mc_cfds}~b), we observe a small difference in the $\log{r_p}$ distributions, constituting a small difference in the area between them, which is what an AD test measures. Due to differing gradients, at points, the maximum difference between the distributions is large, which is what a KS test measures. 
Thus, the $\log{r_p}$ distributions of our main sample represent those of the other successfully AP-matched subsamples well. 
The majority of the 98 iterations have statistically indistinguishable distributions in $\log{m_p}$, $\log{P}$, $\log{a_p}$, and $e$ according to both the KS and AD tests, consistent with our main sample. 

While these results can guide us on whether our main sample is representative, they do not account for measurement uncertainty on the planet parameters, and thus do not account for the heterogeneity of our exoplanet sample. 
Furthermore, a rejection of the null hypothesis in e.g. 60\% of cases at level $\alpha = 0.05$ does not indicate a greater or lesser difference between the distributions than the p-value for a single sample. 
However, it does demonstrate that our main sample is not an outlier.

%-----------------------------------------------------------------
\subsection{Occurrence rates} % Planetary populations

\begin{figure}[ht]
    \centering
    \includegraphics[width=0.75\linewidth]{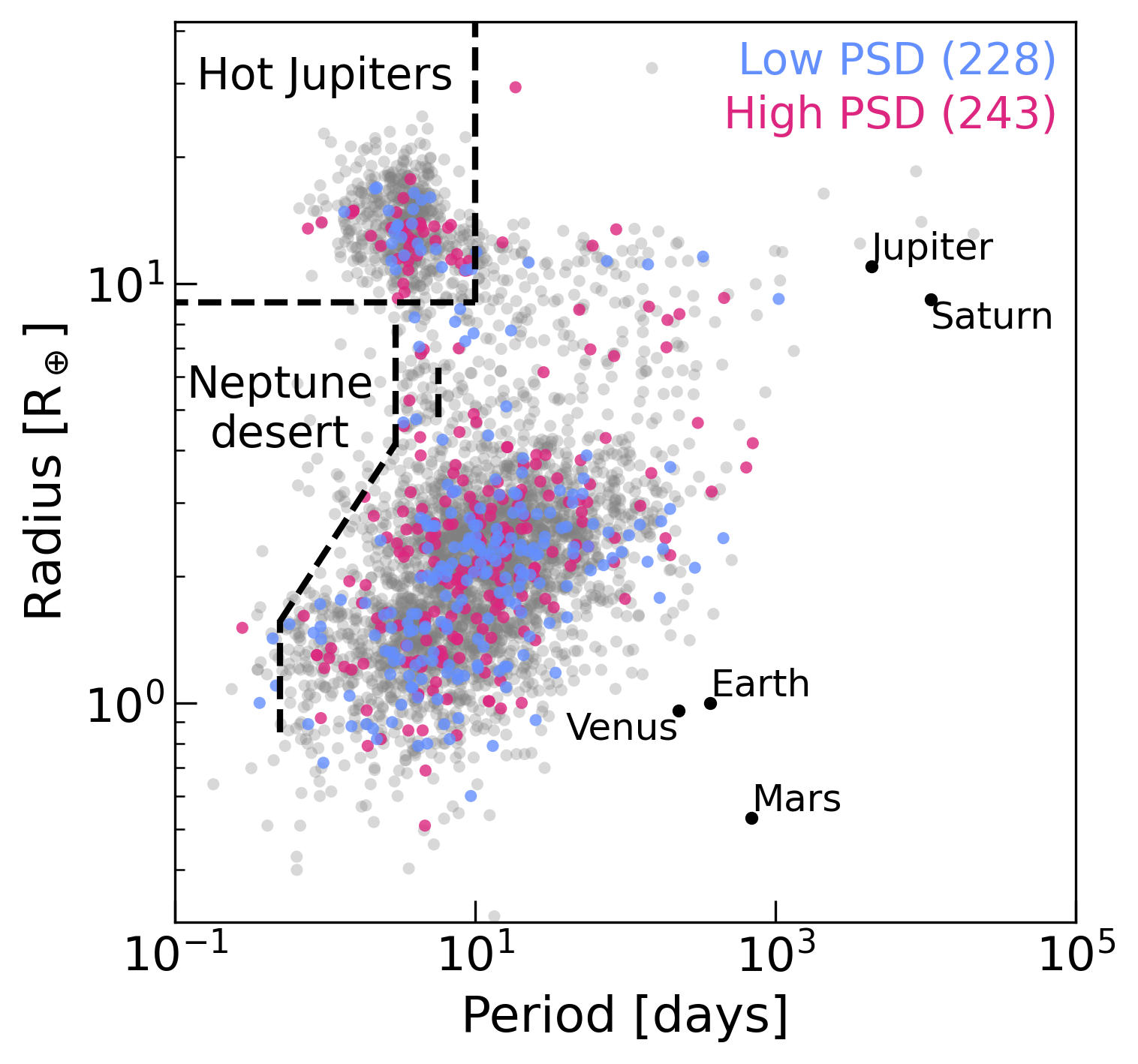}
    \caption{Distribution of radii and orbital periods for planets in our main sample of low (blue) and high (magenta) phase-space density environments, and the original sample (grey). Dashed lines delineate HJs (top-left) and the hot Neptune desert \citep[centre-left; as defined by][]{2024Castro-Gonzalez}. 
    %The periods and radii of Solar System planets are included (black dots) for comparison.
    }
    \label{fig:rp_vs_P}
\end{figure}

To test whether the excess of HJs remains after applying multi-variate bin matching, or whether stellar phase-space density has an affect on any other planet populations, we examined the planetary radius-period distributions (Fig.~\ref{fig:rp_vs_P}) and calculated the proportions of rocky, Neptune-like, gas giant, and HJ planets in each subsample (Table~\ref{table:pl_pops_pre_post_control}). 
The radius-period distributions of planets in regions of low (blue) and high (magenta) stellar phase-space clustering are remarkably similar and tend to follow the overall exoplanet distribution (grey), with the exception of a brown dwarf in high stellar phase-space density, Kepler-1979~b, with $r_p$\,$\thickapprox$\,30\,R$_\oplus$ and $P$\,$\thickapprox$\,20\,days. 
%orbiting a G-type Sun-like star. 
% spectype: G, Teff: 5544.996, lum: 0.805378, mass: 0.903775, m/h: -0.010689, MS (nearish the RGB turn-off?)
Most of the planets are clustered towards the lower-left of the r-P diagram, at radii consistent with rocky ($r_p$\,$<$\,3.0\,R$_{\oplus}$) and Neptune-like (3.2\,$>$\,$r_p$\,$>$\,8\,R$_{\oplus}$) planets. 
Each phase-space population has a subset of HJs ($r_p$\,$>$\,9.0\,R$_{\oplus}$, $P$\,$<$\,10\,days; upper-left), and an absence of planets in the hot Neptune dessert (centre-left), as defined by \citet{2024Castro-Gonzalez}, where photoevaporation strips planetary atmospheres, preventing high-radius planet survival. 

As shown in the lower rows of Table~\ref{table:pl_pops_pre_post_control}, after matching the distributions of stellar APs, we observe a slight excess of HJs in high phase-space density environments, but this is less marked than before matching. 
Given the error margins, the HJ frequency in phase-space overdensities is 5\,--\,40\% greater than that in the field, with a nominal difference of 23\%. 
% The range of difference between the pre and post-control HJ rates:
% Min difference: ( (0.139 - 0.023) - (0.087 + 0.018) ) / ( (0.139 - 0.023) + (0.087 + 0.018)) = 0.04977
% Max difference: ( (0.139 + 0.023) - (0.087 - 0.018) ) / ( (0.139 + 0.023) + (0.087 - 0.018)) = 0.4026
% Nominal difference: ( 0.139 - 0.087 ) / ( 0.139 + 0.087) = 0.2301
Compared to before we performed multi-variate bin matching, the HJ proportion decreased by 11\% in high phase-space density and increased by 2.4\% in low phase-space density, demonstrating that reducing differences between their stellar AP distributions also reduced differences between their planet populations. 
% (0.173 - 0.139) / (0.173 + 0.139) =  0.10897
% Say how much it increased in low PSD
% (0.087 - 0.083) / (0.087 + 0.083) = 0.02353
%Within error margins, 
We do not detect a difference in the proportions of low and high phase-space density rocky planets, Neptunes (Table~\ref{table:pl_pops_pre_post_control}), hot Neptunes, warm Neptunes, warm Jupiters, or cold Jupiters (Table~\ref{table:pl_pops_extended}). 
% The difference in HJ occurence rates could be due to psd, a remnant of the differing log g distributions of the hosts of planets with radii, or due to different stellar populations (age) [11/05/2026].

To verify whether the HJ excess we detect in our main sample is representative of all 98 successful iterations of multi-variate bin matching, we calculated the proportions of HJs in each of their low and high phase-space density subsamples. In 64\% of these iterations, 
%the HJ fractions did not overlap within error margins, and 
HJs are more common in high phase-space density systems. There was only one iteration in which there was an HJ excess in low phase-space density. Thus, the HJ excess we detected in high phase-space density for our main sample is representative of the majority.
%Fraction of runs where low and high PSD Hot Jupiter fractions do not overlap: 64.15%
%Fraction of runs where low and high PSD Hot Jupiter fractions overlap: 35.85%

{\renewcommand{\arraystretch}{1.5}
\begin{table}[ht]
\caption{Proportions of different types of planets in our main low and high phase-space density subsamples.} % Shortened 16/11/2026
\label{table:pl_pops_pre_post_control}
\begin{tabular}{l c c c c c c c c c}
\hline \hline
PSD & Rocky                      & Neptune                   & Gas Giant                 & Hot Jupiter              \\ \hline 
Low &
$0.629^{+0.046}_{-0.071}$ & $0.129^{+0.066}_{-0.045}$ & $0.250^{+0.025}_{-0.025}$ & $0.083^{+0.013}_{-0.013}$   \\ 
High & 
$0.516^{+0.044}_{-0.060}$ & $0.149^{+0.068}_{-0.049}$ & $0.337^{+0.014}_{-0.014}$ & $0.173^{+0.010}_{-0.010}$ \\ 
\hline
Low & 
$0.625^{+0.057}_{-0.082}$ & $0.136^{+0.084}_{-0.042}$ & $0.236^{+0.031}_{-0.031}$ & $0.087^{+0.018}_{-0.018}$ \\ 
High & 
$0.505^{+0.071}_{-0.065}$ & $0.184^{+0.072}_{-0.059}$ & $0.294^{+0.035}_{-0.035}$ & $0.139^{+0.023}_{-0.023}$ \\ 
\hline
\end{tabular}
\tablefoot{
Upper: results before we applied multi-variate bin matching (original sample); lower: after we applied multi-variate bin matching (main sample). 
Fractions are relative to the number of planets in each subsample. Planet definitions are as follows. Rocky: $r_p$\,$<$\,3\,R$_\oplus$ or $m_p$\,$<$\,10\,M$_\oplus$. Neptune: 3.2\,$<$\,$r_p$\,$<$\,8\,R$_\oplus$ or 10\,$<$\,$m_p$\,$<$\,50\,M$_\oplus$. Gas giant: $r_p$\,$>$\,9\,R$_\oplus$ or $m_p$\,$>$\,90\,M$_\oplus$. Hot Jupiter (HJ): a gas giant with $P$\,$<$\,10\,days or $a_p$\,$<$\,0.08\,au.}
\end{table}
}

%--------------------------------------------------------------------
\subsection{Planetary radii only}\label{section:rp_only}

\begin{figure*}
    \centering
    \includegraphics[width=\linewidth]{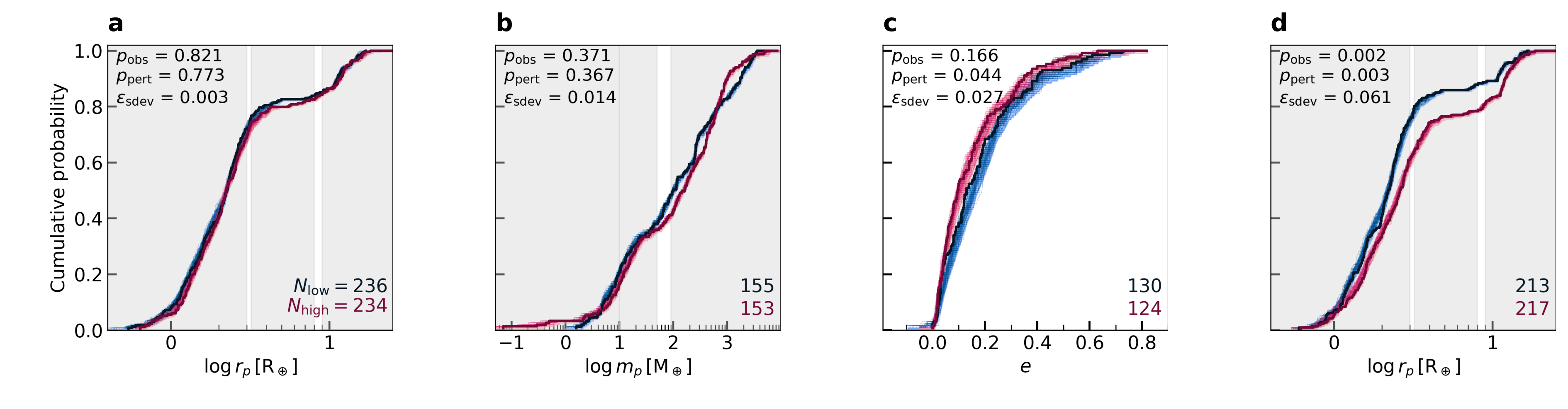}
    \caption{Distributions of planetary $\log{r_p}$ (\textbf{a}), $\log{m_p}$ (\textbf{b}), and $e$ (\textbf{c}) for planets with those parameters available, and of planetary $\log{r_p}$ in our single-star sample (\textbf{d}). 
    In each case, the low (blue) and high (magenta) phase-space density subsamples were drawn via multi-variate bin matching, and we performed energy distance tests between the low and high phase-space density distributions of the planetary chosen parameter.}
    \label{fig:pl_params_repeated}
\end{figure*}

As discussed in Sect.~\ref{section:results_main_pl_props}, when analysing our main sample, we found a small but statistically significant difference in $\log{r_p}$, with an excess of high $\log{r_p}$ planets (Fig.~\ref{fig:pl_mc_cfds}~b) and HJs (Table~\ref{table:pl_pops_pre_post_control}) in clustered (high) stellar phase-space environments. 
However, we also detected a difference in the $\log{g}$ distributions of the hosts of planets with $r_p$ measurements. Enhanced $\log{g}$ for these high phase-space density hosts could also be indicative of greater stellar masses, and thus, plausibly more massive planets. 

To verify whether the observed trend between planet radius and stellar phase-space density reflects this bias in host $\log{g}$, or is due to enhanced giant planet formation in more dynamically active stellar environments, we restricted the original sample to exoplanets with $r_p$ measurements and their host stars
%($2369$ hosts, $76\%$ of the original sample) 
and repeated multi-variate bin matching in $\log{T_\mathrm{eff}}$, [M/H], and finally $\log{d}$.  
This produced subsamples of 170 low and high phase-space hosts (340 total, 10.8\% of the original sample) with indistinguishable distributions in $\log{g}$, $\log{M_\star}$, $\log{T_\mathrm{eff}}$, $\log{L_\star}$, [M/H], and $\log{d}$, according to KS and AD tests. 
% 340 / 3136 = 0.1084
% (474 - 340) / (474+340) = 0.165 host decrease comp to main sample
We will call this our ``$r_p$-only" sample.
There were 236 planets associated with low phase-space density and 234 with high. Thus, restricting the sample to planets with $r_p$ measurements and then repeating multi-variate bin matching only decreased the sample size by 2.8\%, when compared to our main sample. %We will call this our ``$r_p$-only" sample. 
% 244 + 253 = 497 main pls rp
% 236 + 234 = 470 rp only pls
% difference (497 - 470) / (497 + 470) = 0.0279

%%%%Radius distributions
The resulting $\log{r_p}$ distributions for the low and high phase-space density planets (Fig.~\ref{fig:pl_params_repeated}~a) are statistically indistinguishable ($p_\mathrm{obs}$\,=\,0.821 and $p_\mathrm{pert}$\,=\,0.773), and the standardised energy distance is $\varepsilon_\mathrm{sdev}$\,=\,0.003, a reduction of 88\% relative to our main sample. 
%fell by 88\% to $\varepsilon_\mathrm{sdev}$\,=\,0.003. 
% (0.047 - 0.003) / (0.047 + 0.003) = 0.87999..
Thus, the apparent difference between the $\log{r_p}$ distributions of low and high phase-space density planets disappears after we better control for differences between their host star APs, demonstrating how sensitive individual planet parameters are to their hosts’ properties. 
%This suggests that it is unlikely that there is a greater than 18\% difference in the HJ and/or gas giant occurrence rates in low and high phase-space density environments (Table~\ref{tab:ed_sensitivity}). 
%Indeed, 
Furthermore, for planets with $r_p$ measurements, we find no difference in the proportions of HJs (low 12.9\,$\pm$\,2.5\%, high 12.4\,$\pm$\,1.7\%) %, $3.4\%$ excess in low) 
or gas giants (low 15.3\,$\pm$\,2.7\%, high 16.7\,$\pm$\,2.9\%) %, $4.0\%$ excess in high) 
in low and high phase-space density environments, within measurement uncertainties. 

Due to the uniform manner in which planetary radii are determined, our $r_p$-only study may also reflect the impact of using a more homogenous exoplanet dataset. When filtering the NEA, we only retained planets with radii determined via the transit method or direct imaging, as we removed radii (and masses) derived from the empirical mass-radius relation. In our $r_p$-only sample, 98.3\% of the planets are transit detections (the remainder being radial velocity and imaging detections), 76.4\% were detected by \textit{Kepler} or K2, and 12.0\% by TESS. 
% \citep{2010Borucki, 2014Howell} \citep{2014Ricker}
Furthermore, as transit surveys have good completeness at short periods \citep{2013Batalha, 2018Thompson, 2020Bryson} 
%, and planetary radii are typically measured within $\sim$10\% precision \citep{2017Stassun, 2018Berger, 2018Fulton}, 
we expect the HJ proportions to be representative of the true transiting planet population. 

% discoverymethod
%Transit            695
%Radial Velocity     10
%Imaging              2
% 98.3\% were transit detections

As we limited the sample to planets with $r_p$ measurements and controlled their host star APs, it is not meaningful to repeat the energy distance tests for other exoplanet parameters using this sample. 
In the following sections, we repeat multi-variate bin matching and the energy distance analysis on the two properties available for the fewest planets, $m_p$ and $e$, in turn.

%--------------------------------------------------------------------
\subsection{Planetary masses only}\label{section:mp_only}

To better control for biases in the host star APs of planets with mass measurements, we repeated multi-variate bin matching for all stars hosting planets with mass measurements (1666 stars, 53\% of the original sample), creating our ``$m_p$-only" sample. 
As with our main and $r_p$-only samples, we matched on $\log{T_\mathrm{eff}}$, [M/H], and then $\log{d}$ over 1000 iterations, and selected the iteration with the greatest $\log{d}$ $p_\mathrm{KS}$, producing host star subsamples with indistinguishable distributions in $\log{g}$, $\log{M_\star}$, $\log{T_\mathrm{eff}}$, $\log{L_\star}$, [M/H], and $\log{d}$. 
The low and high phase-space density subsamples each contained 117 host stars (total 234, 9.6\% of the original sample) with 155 planets in low and 153 in high phase-space density. Thus, restricting the sample to planets with $m_p$ measurements before applying multi-variate bin matching increased the $m_p$ sample size by 5.3\% when compared with our main sample. % (Fig.~\ref{fig:pl_mc_cfds}~c). 
% Masses available for 2432 planets in the original sample (1666 host stars, 53\%)
% 1666 / 3136 = 0.53125
% 234 / 2432 = 0.09621
% main 141 + 146 = 187
% m_p only 155 + 153 = 208
% (208 - 187) / (208+187) = 0.0532

%%%%Planetary masses
Similarly to our main analysis, the resulting $\log{m_p}$ distributions (Fig.~\ref{fig:pl_params_repeated}\,b) are statistically indistinguishable ($p_\mathrm{obs}$\,=\,0.371, $p_\mathrm{pert}$\,=\,0.367), and the standardised energy distance has decreased by 9.6\% (to $\varepsilon_\mathrm{sdev}$\,=\,0.014). 
%(0.017 - 0.014) / (0.017 + 0.014) = 0.09677
Thus, it appears that the $\log{m_p}$ analysis applied to our main sample (Fig.~\ref{fig:pl_mc_cfds}~c) is representative of planets with mass measurements and better controlled stellar APs. 
%and we can rule out out a greater than 10\% difference in the occurrence rates of their planetary populatioin the HJ and/or gas giant occurrence rates in low and high phase-space density environments (Table~\ref{tab:ed_sensitivity}). 
Furthermore, for planets with $m_p$ measurements, we find no difference between the proportions of HJs (low 22.1\,$\pm$\,4.2\%, high 24.2\,$\pm$\,4.4\%), or gas giants (low 54.5\,$\pm$\,7.4\%, high 61.4\,$\pm$\,8.05) in low and high phase-space density environments, within measurement uncertainties. 

The $m_p$-only sample contains a mixture of RV (49.9\%) and transit (48.4\%) detected planets. The transit-detected planets primarily have mass measurements from RV follow-up observations, with a few from direct imaging. Thus, similar to our main sample, the $m_p$-only dataset is heterogeneous. Radial velocity surveys and follow-up suffer from strong selection bias effects, being more sensitive to gas giant planets than to smaller planets. 
Thus, the gas giant (and HJ) proportions may be enhanced by the lack of smaller planet detections. 
However, as we have controlled for system distance, we expect the low and high phase-space density subsamples to have similar HJ-detection completeness, so the lack of a difference between low and high phase-space density HJ occurrence likely reflects the true population. 
%as we expect these HJ detections to have good completeness, the lack of a difference between low and high phase-space density HJ occurrence likely reflects the true population. 
% TODO: cite something here? [03/09/2026]

% Note [13/11/2026]: RV systems tend to be closer than transit systems
%\textit{Kepler} detected the majority of transit-detected systems, with a wide range of system distances extending up to over 1000~pc. In contrast, most RV-detected systems are closer, alongside ground-based transiting planet survey detections such as those by SuperWASP and HATNet (CITE). RV detections have poor completeness for small planets, and are most complete for gas giants, while ground based transit facilities are near-exclusively sensitive to HJs. 

% discoverymethod
%Radial Velocity                  237 - 0.49894736842105264
%Transit                          230 - 0.4842105263157895
%Transit Timing Variations          5
%Imaging                            2
%Orbital Brightness Modulation      1

%--------------------------------------------------------------------
\subsection{Planetary eccentricities only}\label{section:e_only}

Eccentricities were available for 1694 exoplanets in our original sample, hosted by 1228 stars (39\% of the original sample). 
% 1228 / 3136 = 0.3916
We first attempted multi-variate bin matching on $\log{T_\mathrm{eff}}$, [M/H], and $\log{d}$, in line with our main analysis, but this did not lead to any successful matches over 1000 iterations. The unmatched AP distributions were distinct in $\log{M_\star}$, $\log{T_\mathrm{eff}}$, and [M/H], leading us to experiment with controls on (1) either $\log{M_\star}$ or $\log{T_\mathrm{eff}}$, and (2) [M/H]. 
For the hosts of planets with $e$ measurements, we found that controlling for [M/H] and then $\log{T_\mathrm{eff}}$ yielded indistinguishable distributions in all six stellar APs. We did not apply bin matching to $\log{d}$, but we did impose an indirect constraint by selecting the iteration (of 1000) that yielded the greatest $\log{d}$ $p_\mathrm{KS}$. 
This procedure gave us subsamples of 95 low and high phase-space density stars (total 190, 6.1\% of the original sample), hosting 130 low and 124 high phase-space density planets. 
Thus, when limiting our sample to planets with $e$ available before applying multi-variate bin matching, we increased the sample of planets with $e$ available by 9.0\%, relative to our main sample. 
%This represents a 9.0\% sample size increase compared to the number of planets with $e$ available in our main sample. 
% main sample pl e 102 + 110 = 212
% e only 130 + 124 = 254
% % difference (increase) between main and e only (254 - 212) / (254+212) = 0.0901
% 190 / 3136 = 0.0606

Better controlling for host star APs decreased the observed ($p_\mathrm{obs}$\,=\,0.166) and perturbed ($p_\mathrm{pert}$\,=\,0.044) p-values, but the standardised energy distance remained the same as it was for our main sample ($\varepsilon_\mathrm{sdev}$\,=\,0.027), indicative of a small overall difference in the field and over-dense planet populations (Table~\ref{tab:ed_sensitivity}). 
While the observed p-value remained above 0.05, the perturbed p-value dropped below 0.05, indicating that, given measurement uncertainty skew, we should reject the null hypothesis that the $e$ subsamples are drawn from the same distribution. 
While the observed distributions (Fig.~\ref{fig:pl_params_repeated}~c) are close together and overlap in the region $e$\,$<$\,0.05 and at $e$\,=\,0.3, the 95\% confidence bounds show little overlap, particularly in the region 0.1\,$<$\,$e$\,$<$\,0.3. Overall, planetary eccentricities in over-dense phase-space environments appear to be lower than those in the field, which could be indicative of enhanced tidal circularisation in over-dense, dynamically active environments, or of recent eccentricity excitement in field systems who have not yet had time to dynamically relax. Nonetheless, these results come with a strong caveat. 

Of the five planetary properties we have studied, eccentricity is by far the most difficult to determine. 
Eccentricity can be estimated using RV data, transit photometry, transit timing variations, direct imaging, and astrometry, or from a combination of data. 
Each method suits certain types of planets and stars, and, due to the difficulty of constraining exoplanet eccentricities, efforts often focus on potentially dynamically ``interesting" systems. By restricting our sample to planets with eccentricity measurements, we may be highlighting observational biases that cannot be controlled via multi-variate bin matching. 
Thus, we recommend further dedicated studies into the effect of stellar dynamics on planetary eccentricity that utilise homogeneous data sets.

%--------------------------------------------------------------------
\subsection{The impact of multi-star systems}
% TODO: YOU ARE HERE (re-reading) [20/11/2026]

Due to the possibility of a stellar companion contaminating host star astrometric measurements (particularly velocities) and difficulties in characterising host star APs in multi-star systems (e.g. spectroscopic and astrometric binaries), some studies opt to remove multi-star systems from their sample \citep[e.g.][]{2021aChen, 2021Dai, 2024Schmidt, 2025Tu}. 
As stellar companions are theorised to play a role in the formation of HJs, others choose to include them \citep[e.g.][]{2022HamerSchlaufman}. 
We adopted the latter approach and conducted our main analysis while including multi-star systems.
Here, we test whether the results from our main sample are robust by studying the effect of removing multi-star systems. 

We limited the original host star sample to single-star systems by removing those listed as multi-star systems in the NEA, those flagged as binaries in GDR3, and those with GDR3 renormalised unit weight error (RUWE) greater than 1.4 \citep{2021Lindegren}, leaving us with 2592 host stars ($83\%$ of the original sample). 
%(\texttt{non\_single\_star}\,$>$\,0)
%This left us with 2592 host stars ($83\%$ of the original sample). [09/11/2026]
We used multi-variate bin matching (in $\log{T_\mathrm{eff}}$, [M/H], and $\log{d}$) to draw low and high phase-space density subsamples with indistinguishable distributions in all six of the APs of interest, resulting in a total of 416 single star systems (6.6\% of the original sample, 6.5\% smaller than the main sample) hosting $582$ planets. We call this our ``single-star" sample. 
% 208 / 3136 = 0.066 fraction of stars from original sample
% 284 low PSD planets, 298 high PSD planets

Similarly to when multi-star systems were included, the low and high phase-space density distributions of $\log{m_p}$, $\log{a_p}$, $\log{P}$, and $e$ were statistically indistinguishable in single-star systems. 
Also in agreement with our main analysis, high phase-space density planets in single-star systems tended to have greater $\log{r_p}$ than those in low phase-space density (Fig.~\ref{fig:pl_params_repeated}~d), with statistically distinct observed ($p_\mathrm{obs}$\,=\,0.002) distributions. 
%and error-perturbed ($p_\mathrm{pert}$\,=\,0.003) distributions, and 
The standardised energy distance quantifying this difference increased slightly (by 13\%) when compared with our main analysis to $\varepsilon_\mathrm{sdev}$\,=\,0.061. 
%Radii were available for 213 and 217 single-star planets in low and high PSD
Furthermore, as with our ``$r_p$-only" sample, when repeating our analysis for single-star hosts of planets with $r_p$ measurements, the distinction between low and high phase-space density $\log{r_p}$ disappeared ($p_\mathrm{obs}$\,=\,0.070). %, $p_\mathrm{pert}$\,=\,0.098). % 152 x 2 (single-rp) hosts, 207 low and 230 high PSD planets.
Overall, our results for single-star systems are remarkably consistent with those of our main and ``$r_p$-only" samples, showing that including multi-star systems has little impact on our findings.

%-----------------------------------------------------------------
%-----------------------------------------------------------------
\section{Discussion}\label{section:discussion}

% [GDM] And you can also add, after that text or elsewhere in the article: "we found that not controlling for stellar metallicity [ow as it distance?] (appendix B) leads to elevated counts of hot jupiter that are similar to those reported in [other papers, winter et al.?]
% TODO: SER: put that in the discussion [02/09/2026]

% W20 HJ def on my original (pre-control) sample: low 11.7 $\pm$ 1.6 \%; high 20.2 $\pm$ 1.1 \% (frac diff 26.5 $\pm$ 6.8 \%)
% When applying the HJ definition used in W20 to our sample: low PSD HJs were 12.3 $\pm$ 2.1\% of planets, high PSD HJs 15.5 $\pm$ 2.4\% (frac diff 11.6 $\pm$ 11.4 \%). 
% 'HJ W20': {'mass': [50, 20000], 'radius':[8, 42], 'period': [0, 30], 'sma': [0, 0.2]}, # hot Jupiter definition from Winter et al. (2020)
% When we applied our HJ definition to the W20 sample: 

We show that, without controlling for differences in the APs of host stars in regions of low and high phase-space density, there is a detectable excess of gas giants and HJs in phase-space overdensities, with high phase-space density planets tending to have greater radii and masses. 
However, we also detect a tendency for hosts in phase-space overdensities to have greater masses, effective temperatures, luminosities, and metallicities than hosts in the field. 
These differences in the stellar populations could plausibly lead to an excess of gas giants (and thus HJs) in over-dense environments. 

In contrast, after resampling the low and high phase-space density exoplanet host stars such that they have similar distributions in $\log{g}$, $\log{T_\mathrm{eff}}$, $\log{L_\star}$, $\log{M_\star}$, [M/H], and $\log{d}$, we detect no excess of gas giants in either population, and the excess of HJs in over-dense environments is less pronounced. 
Furthermore, after resampling, we find no difference in the populations' distributions of planetary $\log{m_p}$, $\log{P}$, $\log{a_p}$, or $e$, suggesting that effects due to phase-space density of the order $\sim$\,10\% or greater are unlikely. 
%ruling out effects due to phase-space density of the order $\sim$\,10\%. [10/11/2026]

We do detect a difference in the $\log{r_p}$ distributions, with high phase-space density planets tending to have greater radii than those in the field, but this difference may be attributable to a difference in the $\log{g}$ distributions of the hosts of planets with radius measurements available or the heterogeneity of our exoplanet sample. 
%Once we restricted % [10/11/2026]
When we restrict our sample to planets with $r_p$ available and their host stars, allowing us to better control for differences between their field and over-dense subsamples, we find no difference between low and high phase-space density planetary radii or HJ occurrence rates. 
The latter also applies when we limit the sample to planets with mass measurements. 
Thus, after restricting our sample to primarily (98.3\%) transiting planets and better controlling for differences in host star $\log{g}$, $\log{M_\star}$, $\log{T_\mathrm{eff}}$, $\log{L_\star}$, [M/H], and $\log{d}$, we do not observe a difference in the properties or populations of planets in field and over-dense phase-space environments.

In our work, we adopt a more conservative HJ definition than W20. We define HJs as planets with $P < 10$~days (or $a_p < 0.08$~au) and $r_p > 9 ~\mathrm{R}_\oplus$ (or $m_p > 90 ~\mathrm{M}_\oplus$), whereas W20 set the bounds $a_p < 0.2$~au and $m_p > 50 ~\mathrm{M}_\oplus$. To directly compare our results with theirs, we recalculated the proportions of HJs in our low and high phase-space density subsamples according to W20's HJ definition, extended to also include approximately equivalent radius and period thresholds ($r_p > 8 ~\mathrm{R}_\oplus$ and $P < 30$~days). 
When applying the W20 HJ definition to our main sample's low and high phase-space density systems, we do not detect a difference between their HJ proportions (12.3 $\pm$ 2.1\% and 15.5 $\pm$ 2.4\%, respectively). 
% low PSD HJs were 12.3 $\pm$ 2.1\% of planets, high PSD HJs 15.5 $\pm$ 2.4\% (frac diff 11.6 $\pm$ 11.4 \%)
In contrast, when we apply the same HJ definition to our original, unmatched sample, we detect a 26.5 $\pm$ 6.8~\% HJ excess in high phase-space density (low 11.7 $\pm$ 1.6 \%; high 20.2 $\pm$ 1.1 \%). 
% W20 HJ def on my original (pre-control) sample: low 11.7 $\pm$ 1.6 \%; high 20.2 $\pm$ 1.1 \% (frac diff 26.5 $\pm$ 6.8 \%)
Thus, multi-variate bin matching reduced the trend observed by W20.

We postulate that W20 likely detected a dependence due to underlying biases in their host star subsamples. Their host stars tended to have higher [M/H] and were at greater distances from the Earth than low phase-space density hosts. 
Thus, the excess of HJs in high phase-space density could be explained by the positive correlation between giant planet occurrence and stellar metallicity, and distance-related detection survey biases (e.g. limiting magnitudes, instrument resolution, space versus ground-based facilities, and science goals). 

When testing the impact of individual stellar APs on the HJ differences via a leave-one-out analysis, we find that excluding the [M/H] control has the greatest impact on the HJ discrepancy, leading to results the most similar to those for our original, unmatched sample and those reported by W20 (Table~\ref{tab:matching_testing}). 
Omitting the [M/H] control means that the high phase-space density hosts tend to have greater metallicities and an excess of HJs relative to low phase-space density hosts, aligning with predictions by \citet{2025Rampalli}, who show that stellar phase-space density tends to increase with stellar Galactocentric birth radius, alongside stellar metallicity, and thus HJ occurrence when applying the HJ-metallicity relation by \citet{2023Chen}. % [09/11/2026]
%This aligns with predictions by \citet{2025Rampalli}, who showed that stellar phase-space density tends to increase with stellar Galactocentric birth radius, alongside stellar metallicity, and thus HJ occurrence when applying the HJ-metallicity relation by \citet{2023Chen}. % [09/11/2026]

% W20 HJ def on my original (pre-control) sample: low 11.7 $\pm$ 1.6 \%; high 20.2 $\pm$ 1.1 \% (frac diff 26.5 $\pm$ 6.8 \%)
% When applying the HJ definition used in W20 to our main sample: low PSD HJs were 12.3 $\pm$ 2.1\% of planets, high PSD HJs 15.5 $\pm$ 2.4\% (frac diff 11.6 $\pm$ 11.4 \%). 
% 'HJ W20': {'mass': [50, 20000], 'radius':[8, 42], 'period': [0, 30], 'sma': [0, 0.2]}, # hot Jupiter definition from Winter et al. (2020)
% When we applied our HJ definition to the W20 sample: 

Similar to \citet{2022Mustill}, we demonstrate that, for exoplanet host stars, stellar phase-space density largely reflects stellar kinematics, as stars classified as residing in regions of low phase-space density tend to have higher peculiar velocities than those in overdensities (Fig.~\ref{fig:v_pec_pre_control_single_col}). 
As such, low phase-space density stars appear to be dynamically hotter and older residents of the Galactic thick disk, whose violent past interaction history sent them into the field, where they now reside in isolation. 
In contrast, stars in phase-space overdensities may be dynamically cooler and younger members of the thick disk, where they are exposed to recent (sub-Gyr) and on-going perturbations. 
Stellar phase-space density naturally reflects these more recent perturbations \citep{2021Kruijssen}. 
In such clustered and dynamically active environments, it is theorised that wide (1000s of au) stellar flybys could induce Zeipel–Kozai–Lidov (ZKL) oscillations in a planetary system if mediated by a wide (100s of au) binary companion, altering planetary orbits over giga-year timescales \citep{2023Li, 2024Li}. 
So, why do we not observe a trend between host star phase-space density and exoplanet properties?

Firstly, the chance that a HJ forms via this mechanism within one Gyr is estimated at only 2\% \citep{2023Li}, which is well below the detection sensitivity of this work ($\sim$10\%). 
%Such a small population may not be observable, particularly in our sample, where we group all systems in regions of local high phase-space density together, irrespective of their absolute phase-space densities.
It is also possible that our phase-space density metric itself is an inaccurate representation of recent stellar perturbations. 
Phase-space density takes six-dimensional information, compresses it into a single value, and then into a three-option classification problem; low, ambiguous, and high. 
Furthermore, the spatial dimension is limited to a radius of 40\,pc around each host star but no restriction is placed on the velocity selection radius, giving the spatial information a lesser weighting than the velocity information. 
A solution could be to look for velocity clustered groups within 40\,pc of the host star, i.e. excluding the spatial distribution of stars within the already restricted region. 
Classifying stars based on three-dimensional velocity information would result in classifications with greater physical meaning and less simplification. 
Alternatively, instead of grouping information together, other studies run parallel analyses of distinct stellar dynamical indicators, such as height above the Galactic mid-plane, Galactocentric orbital eccentricity, Galactocentric radius, and $\alpha$-element abundance, while individually addressing the peculiarities of each metric \citep{2019BashiZucker, 2023Zink, 2023Swastik, 2025Sagear}. 
Repeating such studies while controlling for differences in the APs of exoplanet host star subpopulations could shed new light on the impact of Galactic-scale dynamical interactions on planetary systems. 

Our findings agree with those of \citet{2025Kontiainen}, who, after controlling for differences in the ages, masses, and metallicities of host stars in their low and high phase-space density subsamples, did not identify an excess of HJs in either phase-space group. 
In a separate test, they exclusively controlled for stellar age by de-trending relative phase-space density against age, also finding no significant difference between low and high phase-space density HJ occurrence. 
In contrast, in our study, we do not directly control for stellar age due to high uncertainties for MS stars, which make up the majority of our sample. 
Furthermore, because stars' peculiar velocities evolve over time, matching our subsamples in age could make them less distinct in velocity and thus phase-space density, and less likely to reflect differing dynamical histories; we would end up drawing low and high phase-space density stars in the region of overlap in Fig.~\ref{fig:v_pec_pre_control_single_col} (right panel). 
As thin disk stars tend to be younger than thick disk stars, this suggests that our main sample suffers from an age bias, with high phase-space density stars tending to be younger than those in low phase-space density. 
If our sample is indeed biased in stellar age, while our results agree with those of \citet{2025Kontiainen}, the ages of MS stars may not play such an important role in exoplanet demographics as previously thought. 

To gain further insight into the age difference between our main low and high phase-space density subsamples, we compared their cumulative probability distributions in stellar age, as listed in the NEA (Fig.~\ref{fig:st_age_hists}), and performed energy distance tests to quantify the difference. While stellar age estimates are generally poor for MS stars, this provides extra context for the $\nu_{\rm pec}$ distributions. 
The cumulative NEA age distributions of stars in our low and high phase-space density populations do not overlap, even when accounting for measurement uncertainty, with low phase-space density stars tending to be older, in agreement with their higher median $\nu_{\rm pec}$. 
The p-values of the observed and mean error perturbed distributions are below 0.001, showing that there is a statistically significant difference between the ages of the two stellar populations. The standardised energy distance of 0.193 (i.e. $\sim1/5$ of a standard deviation) lies on the borderline between a minimal and small difference in the distributions \citep{1988Cohen, 1992Cohen}, when taking measurement uncertainty into account. 
The median NEA ages of 4.90\,Gyr and 3.60\,Gyr for low and high phase-space density stars ($\sim$1.3\,Gyr difference), respectively, reflect this relatively small overall age difference, given MS stellar lifetimes.
To verify whether stellar age influences planet properties independently of other stellar APs, one could use better constrained, homogeneous ages to define more distinct subsamples of young and old exoplanet host stars with carefully matched AP distributions, and compare the properties of their exoplanets. A work which is outside the scope of this paper. 
%The age distributions in the two groups are quite similar, with the overall difference between them being less than one-fifth of a standard deviation. This suggests age is not a strongly differentiating factor between these groups.
%Also, age is linked with metallicity, so the [M/H] control may have inadvertently controlled for age. 
% And, it is difficult to detect planets around very young stars, so, the sample of known exoplanet hosts may have a smaller age range than the true population of exoplanet hosts. This makes it further difficult to constrain correlations with age.
As stellar dynamics and ages are intrinsically linked, we argue that it is impossible to determine which is responsible for any observed correlation with exoplanet demographics. Ageing alone does not change a planetary system, but events occurring and evolving over time can.

We note that redrawing subsamples via multi-variate bin matching significantly reduced the sample sizes. 
For example, compared to our pre-control analysis, the ``radius-only" analysis was performed on 60\% and 14\% of the low and high phase-space density planets with radii available, respectively, and we cannot be certain that they are representative of the entire population. 
% 236 / 394 = 0.599
% 234 / 1727 = 0.135
Furthermore, these planets pertain to systems in the region where the six controlled stellar APs overlap, and we cannot rule out the alternative hypothesis that phase-space density plays a stronger role in the extremes. However, in this study, we are unable to test such effects while excluding correlations between e.g. stellar metallicity and giant planet occurrence. 

% For rp-only sample ages [02/09/2026]
%pKS age:  0.00018143325191285887
%pAD age:  0.001
%Mean age of low PSD stars:  5.4282236842105265
%Median age of low PSD stars:  4.68
%Sdev age of low PSD stars:  2.742776662141201
%Mean age of high PSD stars:  4.171548611111111
%Median age of high PSD stars:  3.935
%Sdev age of high PSD stars:  2.58268549626875
%Age (median) difference 0.7449999999999997

%--------------------------------------------------------------------
%-----------------------------------------------------------------
\section{Conclusions}\label{section:conclusions}

In this work, we constructed as-complete-as-possible catalogues of exoplanet host star astrometry and astrophysical parameters, by comparing and combining data from various sources. 
We calculated and classified exoplanet host star phase-space densities, a metric that characterises the level of spatial and kinematic clustering in a star's local neighbourhood. 
We demonstrate that host stars in over-dense phase-space environments tend to have greater masses, effective temperatures, luminosities, and metallicities along with smaller system distances than hosts in the field, which plausibly leads to a detected excess of HJs in over-dense environments. 
Host stars in phase-space overdensities also tend to have lower peculiar velocities, suggesting that they are primarily composed of younger thin disk stars, while the field stars have peculiar velocities more consistent with the older, thick disk population. 

To reduce the effect of biases, we implemented multi-variate bin matching to build our main low and high phase-space density host star subsamples such that they have indistinguishable distributions in $\log{g}$, $\log{T_\mathrm{eff}}$, $\log{L_\star}$, $\log{M_\star}$, [M/H], and $\log{d}$. We did not attempt to control for differences in stellar age. 
Using our main sample, we compared the properties of exoplanets orbiting hosts in low and high phase-space density, finding no difference in their $\log{m_p}$, $\log{a_p}$, $\log{P}$ and $e$ distributions. %, ruling out effects of the order $\sim$\,10\%. 
We detect a small, but statistically significant difference in the main sample's $\log{r_p}$ distributions, with high phase-space density planets tending to have greater radii. We also detect a 5\,--\,40\% excess of HJs in over-dense phase-space environments. 
However, when further limiting our main sample to planets with radius measurements, we notice that the high phase-space density hosts tend to have greater $\log{g}$ than the low phase-space density hosts of planets with $r_p$ measurements.
When restricting our sample to planets with $r_p$ available and their host stars, and better controlling for differences between their field and over-dense host star subsamples, we find no difference in their $\log{r_p}$ distributions. 

As more of our planets have radii available than masses, we theorise that the difference in stellar $\log{g}$ for planets with $r_p$ and/or the heterogeneity of our exoplanet sample could drive the difference in HJ occurrence in low and high phase-space density. 
Indeed, for our more homogeneous ``$r_p$-only" sample, we do not detect an excess of HJs in either population, which is also the case for our ``$m_p$-only" sample (although the latter relies on a smaller sample). 

We argue that the trends detected between stellar phase-space density and exoplanet demographics by prior studies are likely attributable to differences in the metallicities of and distances to stars in their respective low and high phase-space density subsamples. 
Our work highlights the importance of controlling for known correlations between stellar and planetary parameters, e.g. stellar metallicity and giant planet occurrence, when investigating the impact of other variables. 

Unlike other recent studies, we did not impose a control on stellar age, even though our high phase-space density host stars are likely younger than the field stars.  
Yet, in agreement with those studies, and after controlling for other stellar astrophysical parameters, we find little evidence of a HJ excess in either subsample. 
%This suggests that, over relatively small timescales ($\sim$\,1.3\,Gyr), the ages of MS stars have little observable impact on planet demographics. 
% This
Our findings may suggest that, if there is a correlation between exoplanet properties and host star age, matching low and high phase-space density $\log{g}$, $\log{M_\star}$, $\log{T_\mathrm{eff}}$, $\log{L_\star}$, [M/H], and $\log{d}$ distributions minimised the effect of age differences on their exoplanet populations. % NEW [02/11/2026] 

The fact that we do not detect a trend between exoplanet demographics and stellar position-velocity clustering does not necessarily rule out connections between exoplanet properties and stellar dynamics. It does tell us that, if such trends exist, they are not observable when applying the phase-space density metric employed in this work. 
We encourage future studies to investigate correlations between stellar clustering and dynamics and exoplanet demographics using more direct metrics, such as peculiar velocities, and Galactocentric coordinates, while ensuring that they compare subsamples with similar stellar astrophysical parameters, particularly masses (or effective temperatures), metallicities, and distances. % removed "surface gravities," [10/11/2026]

%--------------------------------------------------------------------
\section*{Data and code availability}

The code and the majority of data used for this study is publicly available on GitHub at \url{https://github.com/Scarletaeta/stellar_psd_exoplanets}. 
The main datasets are available on CDS/Vizier.

%-----------------------------------------------------------------
%-----------------------------------------------------------------
\begin{acknowledgements}

%Scarlett
We thank the anonymous referee for their engagement and their suggestions that have strengthened this work. 
S.E.R. gratefully acknowledges the support of the Institute of Physics through a Bell Burnell Graduate Scholarship Fund, and support from the UK Science and Technology Facilities Council.  
S.E.R. thanks S. N. Longmore, M. Chevance, J. M. D. Kruijssen, J. V. Seidel, J.-M. Des\'ert, and R. Sordo for helpful discussions on this work. 

G.D.M. acknowledges support from FONDECYT project 1252141 and the ANID BASAL project FB210003. 

This research was supported by the International Space Science Institute (ISSI) in Bern, through the ISSI International Teams project \#558 (Transformation of Planetary Systems by Environmental Perturbations), P.I. Kruijssen.

This research has made use of the NASA Exoplanet Archive, which is operated by the California Institute of Technology, under contract with the National Aeronautics and Space Administration under the Exoplanet Exploration Program, the SIMBAD database, operated at CDS, Strasbourg, France, the VizieR catalogue access tool, CDS, Strasbourg, France \citep{10.26093/cds/vizier, vizier2000}, data from the European Space Agency (ESA) mission {\it Gaia} (\url{https://www.cosmos.esa.int/gaia}), processed by the {\it Gaia} Data Processing and Analysis Consortium (DPAC, \url{https://www.cosmos.esa.int/web/gaia/dpac/consortium}), and data from the SDSS-III \url{http://www.sdss3.org/}.

\newline
\textit{Software}: {\tt Python} \citep{1995vanRossum}, {\tt Numba} \citep{2015Lam}, {\tt scikit-learn} \citep{2011Pedregosa}, {\tt astropy} \citep{astropy:2013, astropy:2018, astropy:2022}, {\tt statsmodels} \citep{2010Seabold}, {\tt scipy} \citep{2020Virtanen}, {\tt numpy} \citep{2020Harris}, {\tt Matplotlib} \citep{2007Hunter}, {\tt seaborn} \citep{Waskom2021}, and {\tt pandas} \citep{2010Mckinney}.
      
\end{acknowledgements}


\bibliographystyle{aa}
\bibliography{bibliography}

\clearpage

\begin{appendix} %First appendix

%-----------------------------------------------------------------
%-----------------------------------------------------------------
\section{Detailed Data Processing}\label{app:data_details}

\subsection{CKS DR1 and DR2}\label{section:CKS}

%The California Kepler Survey (CKS) is a project that aims to characterise the host stars of exoplanets discovered by NASA’s \textit{Kepler} mission, thereby improving estimates of associated exoplanet properties. 
%In their first data release \citep[DR1;][]{2017Petigura}, the collaboration used high-resolution (R $\geq 60\,000$) high signal-to-noise (S/N $\geq 45 ~\textrm{pixel}^{-1}$) optical spectra collected by HIRES at the W. M. Keck Observatory to build a uniform catalogue of the spectroscopic parameters of 1,305 stars, hosting 2\,075 transiting planets. 
%Derived spectroscopic parameters include $T_{\textrm{eff}}$, $\log g$, [Fe/H] and $v \sin i$. 
%Auxiliary data include stellar radial velocities to 0.1 km s$^{-1}$ precision. 
%CKS DR1 also lists coordinates $\alpha$ and $\delta$ from the Kepler Input Catalogue \citep[KIC;][]{2009KOI}. 
%To make use of $\alpha$, $\delta$, and $v_r$ from CKS DR1, we merged with the NEA, yielding 890 matches. 
% on Kepler ID. 
%Of the 1,305 host stars in DR1, 890 were matched with hosts in the PSCompPars table, after our initial filtering procedure described in Section~\ref{section:exoplanet_data}. 

The California Kepler Survey (CKS) aimed to characterise the host stars of \textit{Kepler} exoplanet candidates. 
%with high-resolution, high S/N optical spectra. 
%Their first data release \citep[CKS DR1;][]{2017Petigura} contains stellar atmospheric parameters (including $T_{\textrm{eff}}$, $\log{g}$ and [Fe/H]) and radial velocities to 0.1~km\,s$^{-1}$ precision for $1305$ candidate host stars. 
In their first data release \citep[CKS DR1;][]{2017Petigura}, the collaboration published stellar atmospheric parameters (including $T_{\textrm{eff}}$, $\log{g}$ and [Fe/H]) and radial velocities to 0.1~km\,s$^{-1}$ precision for $1305$ candidate host stars. They also included $\alpha$ and $\delta$ from the Kepler Input Catalogue \citep[KIC;][]{2009KOI} in CKS DR1. % [11/11/2026]
%CKS DR1 also lists $\alpha$ and $\delta$ from the Kepler Input Catalogue \citep[KIC;][]{2009KOI}. 
%To make use of $\alpha$, $\delta$, and $v_r$ from CKS DR1, we merged with the NEA, yielding 890 matches. 

%CKS DR1 from 2017Petigura:
% 1305 stars classified as Kepler objects of interest, hosting a total of 2075 transiting planets.
% The spectroscopic parameters were determined with two different codes, one based on template matching and the other on direct spectral synthesis using radiative transfer. We demonstrate a precision of 60K in Teff , 0.10dex in log g, 0.04dex in [Fe H], and 1.0 km s-1 in V sin i. 

CKS DR1 focused on hosts with masses in the range $0.8 - 1.4 \, \mathrm{M}_{\odot}$, which CKS DR2 \citep{2022Petigura} expanded on by analysing both archival and new spectral data for stars with masses in the range $0.5 - 1.4 \, M_{\odot}$. As well as improved atmospheric parameters $T_{\textrm{eff}}$, $\log{g}$, and [Fe/H], DR2 also includes $M_\star$ and age estimates determined from isochrone fitting. % for 1299 \textit{Kepler} candidate exoplanet host stars . % following methodololgy similar to \citet{2018FultonPetigura}. % , $R_\star$,
% 628 CXM stars in DR1, 260 new CXM stars in DR2. 411 additional spectra. 888 CXm hosts total. 
In this work, we used $v_r$ from CKS DR1 in our phase-space density calculations (where not available in GDR3) and stellar APs from CKS DR2 to characterise our exoplanet host stars. 

\subsection{Crossmatching the NEA with CKS and GDR3}
Using the NASA Exoplanet Archive's table of Kepler Confirmed Names\footnote{\url{https://exoplanetarchive.ipac.caltech.edu/cgi-bin/TblView/nph-tblView?app=ExoTbls&config=kep_conf_names}}, we added stellar and planetary Kepler and Kepler Object of Interest (KOI) identifiers to the NEA, and crossmatched with CKS using the KOIs. 
%This allowed us to crossmatch the NEA with CKS. %\citep{2017Petigura}. 
%containing 2,816 Kepler-discovered planets and cross-matched with the PSCompPars table. 
When the data were downloaded, the NEA contained host star GDR2 identifiers (IDs), but not their GDR3 IDs. 
Thus, we crossmatched the GDR2 IDs with their corresponding DR3 IDs using the {\tt dr2\_neighbourhood} auxiliary table, as recommended by \citet{2023Hambley}. 
We set a limit of 0.1 for the difference in magnitude reported by GDR2 and GDR3, and corrected duplicated matches ($2$ sets) by searching SIMBAD. 
%The NEA now lists both GDR2 and GDR3 IDs. 

For hosts without GDR2 IDs listed in the NEA (45 stars), we TAP queried the SIMBAD (\texttt{Python} module \texttt{astroquery.simbad}) \texttt{ids} table for all identifiers associated with each star’s hostname, and extracted GDR2 and GDR3 IDs, where available. 
For stars still missing \textit{Gaia} IDs, we performed an asynchronous coordinate search within a 1 arcsecond radius ({\tt Gaia.launch\_job\_async()}). 
For host stars with their GDR2 designations listed as Gaia-1, Gaia-2, and Gaia-3, we found their true \textit{Gaia} IDs by searching SIMBAD. 
In total, we found GDR2 and GDR3 IDs for 4091 and 4047 host stars, respectively.

%--------------------------------------------------------------------
\subsection{\textit{Gaia} DR3}\label{section:gdr3}

To obtain GDR3 $\alpha$, $\delta$, $\mu_{\alpha\star}$ ($\mu_\alpha \cos{\delta}$), $\mu_{\delta}$, and $v_r$ for our exoplanet host stars, we uploaded a table of their GDR3 source IDs to the \textit{Gaia} TAP+ server ({\tt astroquery.gaia}) and joined with the \textit{Gaia} \texttt{source} table, while imposing the quality control $\varpi/\sigma_{\varpi} > 4.5$. 
%\texttt{parallax\_over\_error} $> 4.5$.  
After this data cut, $\alpha$ and $\delta$ were available for 4023 host stars, $\mu_{\alpha\star}$ and $\mu_{\delta}$ for 4014, and $v_r$ for 3033 hosts.

We also downloaded distances determined by the \textit{Gaia} {\tt GSP-Phot} pipeline, which uses astrometry, photometry, and low-resolution BP/RP spectra. GDR3 distances are known to be unreliable at larger distances (particularly where $d > 2000 ~\mathrm{pc}$) and where $\varpi/\sigma_{\varpi}$ is low \citep{2023Creevey, 2023Fouesneau}. 
Hence, we later applied the distance selection criteria $\varpi/\sigma_{\varpi} > 10$ ($3552$ hosts).
%,\texttt{parallax\_over\_error} $> 10$ ($3552$ hosts). 

We queried the GDR3 \texttt{astrophysical\_parameters} table for stellar $T_{\textrm{eff}}$, $\log g$, and [M/H] determined by the photometric and spectroscopic branches of the GSP pipeline ({\tt GSP-Phot} and {\tt GSP-Spec}, respectively) \citep{2023Creevey}, as well as $L_\star$ and $M_\star$ inferred by the Final Luminosity Age Mass Estimator ({\tt FLAME}) from photometry, parallaxes, and {\tt GSP-Phot} APs \citep{2023Fouesneau}. 
We applied filters to the entire set of APs and to parameters from specific pipelines in line with their known limitations. 
Firstly, we removed all APs (derived via any pipeline) with  $\varpi/\sigma_{\varpi} > 10$.
%\texttt{parallax\_over\_error} $> 10$. 
We also deleted APs for all hosts flagged as belonging to multi-star systems in \texttt{non\_single\_star}, as most \textit{Gaia} pipelines assume that the source is a single star. 

As {\tt GSP-Phot} $T_{\textrm{eff}}$ tends to be underestimated at high extinctions, we deleted {\tt GSP-Phot} $T_{\textrm{eff}}$ where \texttt{azero\_gspphot}\,$>$\,4 \citep{2023GaiaCollabCreevey}. 
{\tt GSP-Phot} systematically underestimates [M/H], so we applied the empirical polynomial calibration formulated by \citet{2023Andrae}, who note that the calibration is unreliable outside of the [M/H] and $T_{\textrm{eff}}$ parameter space of the LAMOST DR6 data set used to train their calibration model ($-2.5 < \mathrm{[M/H]} < 1 ~\mathrm{dex}$ and $3800 < T_{\textrm{eff}} < 8500 ~\mathrm{K}$)\footnote{More information on the \citet{2023Andrae} calibration and a link to their {\tt Python} package is available online: \href{https://www.cosmos.esa.int/web/gaia/dr3-gspphot-metallicity-calibration}{https://www.cosmos.esa.int/web/gaia/dr3-gspphot-metallicity-calibration}}. 
Furthermore, for $\mathrm{[M/H]} < -1.5 ~\mathrm{dex}$, the metallicity sensitivity of the BP/RP spectra decreases drastically, leading to overestimates \citep{2023Fouesneau}.  
Thus, we deleted [M/H] for sources outside of the {\tt GSP-Phot} temperature range $3800 < T_{\textrm{eff}} < 8500 ~\mathrm{K}$ and whose calibrated values were outside of $-1.5 < {\rm [M/H]} < 1 ~{\rm dex}$.
%206 stars with calibrated values outside of this range. 
These filters left us with 3532 {\tt GSP-Phot} $T_{\textrm{eff}}$, 3534 $\log{g}$, and 3167 calibrated [M/H]. 

%%%%GSP-Spec filters
We filtered the {\tt GSP-Spec} APs based on flags provided in the \texttt{astrophysical\_parameters} column. 
{\tt GSP-Spec} APs are known to be unreliable for emission line stars and KM-type giants \citep{2023Recio-Blanco}, so we removed APs for stars flagged as such. 
%(chars 11 $>$ 0 and 13 $>$ 1, respectively). 
We also removed {\tt GSP-Spec} APs for hosts that suffered moderately from flux noise uncertainties, AP extrapolation beyond the {\tt GSP-Spec} library, negative or NaN flux pixels, or null flux uncertainties. 
%We also removed {\tt GSP-Spec} APs for hosts that suffered moderately from flux noise uncertainties (char 7 $>$ 1), AP extrapolation beyond the {\tt GSP-Spec} library (char 8 $>$ 1), negative or NaN flux pixels (chars 9 $>$ 1 and 10 $>$ 0), or null flux uncertainties (char 12 $>$ 0). 

{\tt GSP-Spec} APs (particularly $T_{\textrm{eff}}$ and [M/H]) are poorly characterised for stars strongly affected by stellar rotation, macro-turbulence, or departures from local thermodynamic and hydrostatic equilibrium \citep{2023Recio-Blanco}. 
Thus, we removed {\tt GSP-Spec} $T_{\textrm{eff}}$ and [M/H] for sources flagged as suffering from broadening or $v_r$ biases. 
{\tt GSP-Spec} $\log g$ measurements are reportedly more robust against broadening and $v_r$ biases, so we only removed $\log g$ for the most heavily affected stars. 

{\tt GSP-Spec} consistently underestimates $\log g$, particularly for giant stars, and [M/H] is underestimated for giants but overestimated for dwarfs.
To correct for these biases, we applied low-degree polynomial calibrations to {\tt GSP-Spec} $\log g$ and [M/H], devised by \citet{2023Recio-Blanco}. 
The filters and calibrations left us with 1311 {\tt GSP-Spec} $T_{\textrm{eff}}$, 1319 calibrated $\log g$, and 1179 calibrated [M/H]. In summary, we required \texttt{flags\_gspspec} chars $10, 11, 12 > 0$, and $7, 8, 9, 13 > 1$ for all {\tt GSP-Spec} APs. For $T_{\textrm{eff}}$ and [M/H], we additionally required chars $1,3,4,6 > 0$. For $\log g$ we required chars $2,5 > 1$.

%%%%{\tt FLAME} filters
We applied filters to {\tt FLAME} APs based on the \texttt{flags\_flame} column and stellar metallicities, following some of the recommendations by \citet{2023GaiaCollabCreevey} and \citet{2023Fouesneau}. 
We dropped {\tt FLAME} APs for stars that were both flagged as giant stars and had masses above 2~$\mathrm{M}_\odot$, as they lie outside of the {\tt FLAME} stellar model parameter space. 
%(59 stars)
We also removed {\tt FLAME} APs for sources whose parallaxes were used as a distance proxy in the {\tt FLAME} pipeline, if there were convergence issues between parallax and {\tt GSP-Phot} distance. 
%giant stars: digit 1 = 0; convergence issues: digit 2 = 2
Because {\tt FLAME} assumes solar metallicity, we deleted {\tt FLAME} APs for stars with [M/H] outside of the range -0.5--0.5~dex.
%Because {\tt FLAME} assumes solar metallicity, we deleted {\tt FLAME} APs for stars with metallicities outside of the range -0.5 $<$ [M/H] $<$ 0.5.
After filtering, {\tt FLAME} luminosities and masses remained for 2067 and 1609 host stars, respectively.

%--------------------------------------------------------------------
\subsection{APOGEE DR17}\label{section:apogee}

APOGEE DR17 \citep{2022Abdurrouf}, includes stellar coordinates and radial velocities, alongside well-constrained stellar parameters ($T_{\textrm{eff}}$, $\log{g}$, and [M/H]) modelled using the APOGEE Stellar Parameter and Chemical Abundance Pipeline \citep[ASPCAP;][]{2016Garcia-Perez}. 
To obtain DR17 astrometry, we used GDR3 source IDs to query the {\tt apogeeStar} table via SDSS (\texttt{astroquery.sdss}), retrieving APOGEE IDs, $\alpha$, $\delta$, $v_r$, and associated flags for 1579 matches. APOGEE APs are provided in the \texttt{ascapStar} table, which we joined on the \texttt{apogeeStar} table to retrieve $T_{\textrm{eff}}$, [M/H], $\log{g}$, and associated flags. 

To ensure the quality of the APOGEE data, we imposed selection criteria to suit our science case, adapted from \citet{2020Price-Whelan}. 
Namely, we excluded stars flagged for low S/N, very bright neighbours, spectra with many bad pixels, poor $v_r$ measurements, poor $v_r$ or AP solutions, APs close to the model grid edges, high microturbulence, rotational velocity, and/or line broadening\footnote{Details on APOGEE table flags (bitmasks) are available on the SDSS website: \url{https://www.sdss4.org/dr17/irspec/apogee-bitmasks\#AspcapBitMask}}. 
We also removed sources with APs outside of the ASPCAP model limits $-0.5 < \log g < 5.5$; $3\,500 < T_{\textrm{eff}} < 10\,000$~K; and $-2.5 < \textrm{[M/H]} < 0.5$~dex. %, as not all were flagged. 

After filtering the data, we identified duplicate sources (249 duplicates) and retained the entry corresponding to the lowest ASPCAP model fit $\chi^2$ value. 
These steps gave us 837 host stars with coordinates, radial velocities, and stellar APs from DR17.

%In summary, for APOGEE DR17, we required \texttt{apogeeStar} \texttt{rv\_flag} binary digits 8, 9, 11 $=$ 0; \texttt{apogeeStar} \texttt{starflag} digits 0, 3, 18, 19 $=$ 0; \texttt{aspcapStar} \texttt{aspcapflag} digits 18, 19, 23, 30, 40 $=$ 0; -0.5 $< \log g <$ 5.5; 3500 $< T_\mathrm{eff} <$ 10000 K; and -2.5 $<$ {[}M/H{]} $<$ 0.5 dex.

%--------------------------------------------------------------------
\subsection{NEA}
As the NEA is a composite catalogue, stellar astrometry is taken from a variety of sources. 
Of the $\sim$4100 stars with coordinates and proper motions available, over 99\,\% were from the Revised TESS Input Catalogue \citep[TIC; ][]{2019Stassun}, which, in turn, the majority of which were from GDR2 \citep{2018Brown} and the Two Micron All Sky Survey Point Source Catalog \citep[2MASS; ][]{2006Skrutskie}. 

NEA radial velocities come from a greater diversity of sources, as many exoplanet discovery papers publish precise stellar radial velocities. Of the 1655 host star radial velocities listed, $43\%$ were from GDR2, $5\%$ from the Geneva-Copenhagen survey \citep{2004Nordstrom}, $\sim \,2\%$ from the KIC, and even smaller fractions from many other sources. 
The NEA contained distance measurements for a total of 4094 host stars, $\sim$99\% of which were from the Revised TIC, who used distances derived by \citet{2018Bailer-Jones}.

%--------------------------------------------------------------------
\subsection{SIMBAD}

Using stellar host names, we TAP queried the SIMBAD {\tt basic} table for SIMBAD object identifiers (OIDs), proper motions, and radial velocities. 
We found SIMBAD proper motions for 3342 hosts and $v_r$ for 2665. 
The vast majority of the SIMBAD proper motions (98\,\%) originated from \textit{Gaia} Early Data Release 3 \citep[GeDR3;][]{2021Brown}, while radial velocities primarily came from GDR2 \citep[32\%;][]{2018Soubiran} and APOGEE DR16 \citep[26\%; ][]{2020Jonsson}. 

We also queried the SIMBAD \texttt{mesDist} table for host star distances. SIMBAD contained distances to 3229 host stars, $\sim$99\% of which were from GeDR3 (parallaxes). Where a host star had multiple SIMBAD distance measurements available, we chose the measurement with the lowest mean percentage error.

%--------------------------------------------------------------------
\subsection{\citet{2021Bailer-Jones}}\label{section:2021BJO}

\citet{2021Bailer-Jones} derived stellar distances from GeDR3 data via both geometric and photogeometric methods. 
They note that fainter stars tend to have poorer parallaxes, so their distance uncertainty is also larger. 
We utilised their photogeometric distances, available for 1726 of our host stars.

%--------------------------------------------------------------------
\subsection{Collating host star astrometry}\label{section:astrometry_prioritisation}

Unsurprisingly, host star $\alpha$, $\delta$, $\mu_\alpha$, and $\mu_\delta$ agreed extremely well between different catalogues. 
Thus, we selected these coordinates from a variety of literature to create the most complete list possible. 
In order of preference, $\alpha$ and $\delta$ were selected from GDR3 (4015 host stars), CKS DR1 (27), APOGEE DR17 (3), and the NEA (70). 
We selected proper motions from GDR3 (4012), the NEA (88), and SIMBAD (6). 

%We also found that $v_r$ agreed well among the catalogues, examples of which as shown in Fig.~\ref{fig:rv_ca_diffs}.
%Relative to other catalogues, GDR3 had the largest uncertainty in $v_r$, but the values agreed well. 
%For the sake of consistency with the GDR3 radial velocities of host star neighbours, we preferentially selected host star $v_r$ from GDR3 (3029). 
%After GDR3, we prioritised $v_r$ from CKS DR1 (173), APOGEE DR17 (177), the NEA (77), and finally, SIMBAD (137). 

To compare $v_r$ estimates, we calculated the differences between values reported by each of the catalogues we used, $\delta v_r$. We present examples in Fig.~\ref{fig:rv_ca_diffs} and a summary of $\delta v_r$ statistics in Table~\ref{table:cat_comparison_stats}. The means are denoted by $\mu$, and standard deviations by $\sigma$. 
The absolute mean differences, $|\mu_{\delta v_r}|$, were in the range 0.018--1.039~km\,s$^{-1}$, showing little systematic offset.
%The mean differences between $v_r$ estimates, $\mu_{\delta v_r}$, were in the range -1.039--1.035~km\,s$^{-1}$, showing little systematic offset. 
%The best $v_r$ agreement was between APOGEE and SIMBAD ($\sigma_{\delta v_r} = 0.428$~km\,s$^{-1}$), followed by the NEA and APOGEE ($\sigma_{\delta v_r} = 2.04$~km\,s$^{-1}$). 
%Of the homogeneous catalogues, CKS and APOGEE had the best agreement ($\sigma_{\delta v_r} = 2.096$~km\,s$^{-1}$), followed by APOGEE and GDR3 ($\sigma_{\delta v_r} = 3.371$~km\,s$^{-1}$).

We also calculated the difference between the values divided by the sum of their reported uncertainties in quadrature, to gain an insight into whether the inter-catalogue agreement was accounted for within error margins. We will call this value the ``offset-over-error", or $\delta v_r / \Delta v_r$. 
In general, the $|\mu_{\delta v_r / \Delta v_r}|$ were greater than or close to the $|\mu_{\delta v_r}|$, showing that $v_r$ estimates tended to agree within their quoted uncertainties (Table~\ref{table:cat_comparison_stats}).

Where an uncertainty was missing in one catalogue, we used the uncertainty in the comparison catalogue as an approximation. 
No uncertainty was listed in CKS DR1 for $v_r$, and very few were listed in the NEA. Thus, we are missing $\mu_{\delta v_r / \Delta v_r}$ for the NEA--CKS comparison.

Relative to other catalogues, GDR3 had the largest uncertainty in $v_r$ ($\mu_{\Delta v_r} = 1.9$~km\,s$^{-1}$), but the values agreed well. 
For the sake of consistency with the GDR3 radial velocities of host star neighbours, we preferentially selected host star $v_r$ from GDR3 (3029). 
After GDR3, we prioritised $v_r$ from CKS (173), APOGEE (177), the NEA (77), and finally, SIMBAD (137).

We compared distance estimates from GDR3, \citet{2021Bailer-Jones}, the NEA, and SIMBAD, where they were available in multiple catalogues, examples of which are available in Fig.\ref{fig:distance_diffs}.
We found poor agreement between SIMBAD distance estimates with large uncertainties and distances reported by the other catalogues, so we removed SIMBAD distances with errors above $40~\mathrm{pc}$ or mean percentage errors above $10\%$, which improved agreement. 
There was good agreement between \citet{2021Bailer-Jones} and the other catalogues, with some expected deviation. 
For example, there were a few outlier NEA distances, where the \citet{2021Bailer-Jones} values had large uncertainties (Fig.~\ref{fig:distance_diffs}, right panel) and the NEA values had no or unfeasibly small uncertainties. 

Although GDR3 distances deviated from other literature from 800~pc, with heightened scatter beyond 1000~pc, GDR3 offered the largest homogeneous set of distance estimates for our sample of exoplanet host stars and their neighbours, necessary to calculate and classify stellar phase-space density. 
In order of preference, we took 3051 host star distances from GDR3, 160 from \citet{2021Bailer-Jones}, 296 from the NEA, and 4 from SIMBAD, constituting a total of 3511 system distances. 

%Before filtering distance. 
%When including all distance estimates (up to 2000~pc), agreeement between the catalogues was in the range 26--160~pc. 
%The poorest agreement was between Simbad and GDR3 ($\sigma_{\Delta d} = 157.6$~pc), followed by \citet{2021Bailer-Jones} and GDR3 ($\sigma_{\Delta d} = 138.3$~pc), and then by the NEA and GDR3 ($\sigma_{\Delta d} = 123.2$~pc). 
%The best agreement was between \citet{2021Bailer-Jones} and Simbad ($\sigma_{\Delta d} = 26.2$~pc), however, this is likely because many Simbad distance estimates are from \citet{2018Bailer-Jones}, which used similar methods. 
%The next best agreement was between The NEA and \citet{2021Bailer-Jones}, again because many NEA distance estimates are from \citet{2018Bailer-Jones}. 
%GDR3 and \citet{2021Bailer-Jones} were the only homogeneous catalogues used. 

%After filtering for \citet{2021Bailer-Jones} and SIMBAD distances with large uncertainties, and limiting GDR3 distances to those within 1000~pc, the inter-catalogue agreement improved to 25.7--71.6~pc

\subsection{Collating host star APs}\label{section:ap_prioritisation}

%%%%Introduction
Before combining the catalogues, we evaluated their quality and consistency to ensure that we selected reliable estimates. 
Our prioritisation criteria were: (1) consistency between catalogues; (2) in the absence of inter-catalogue consistency, homogeneity of a single, large catalogue; and (3) precision, where available. 

\begin{figure}
    \centering
    \includegraphics[width=\linewidth]{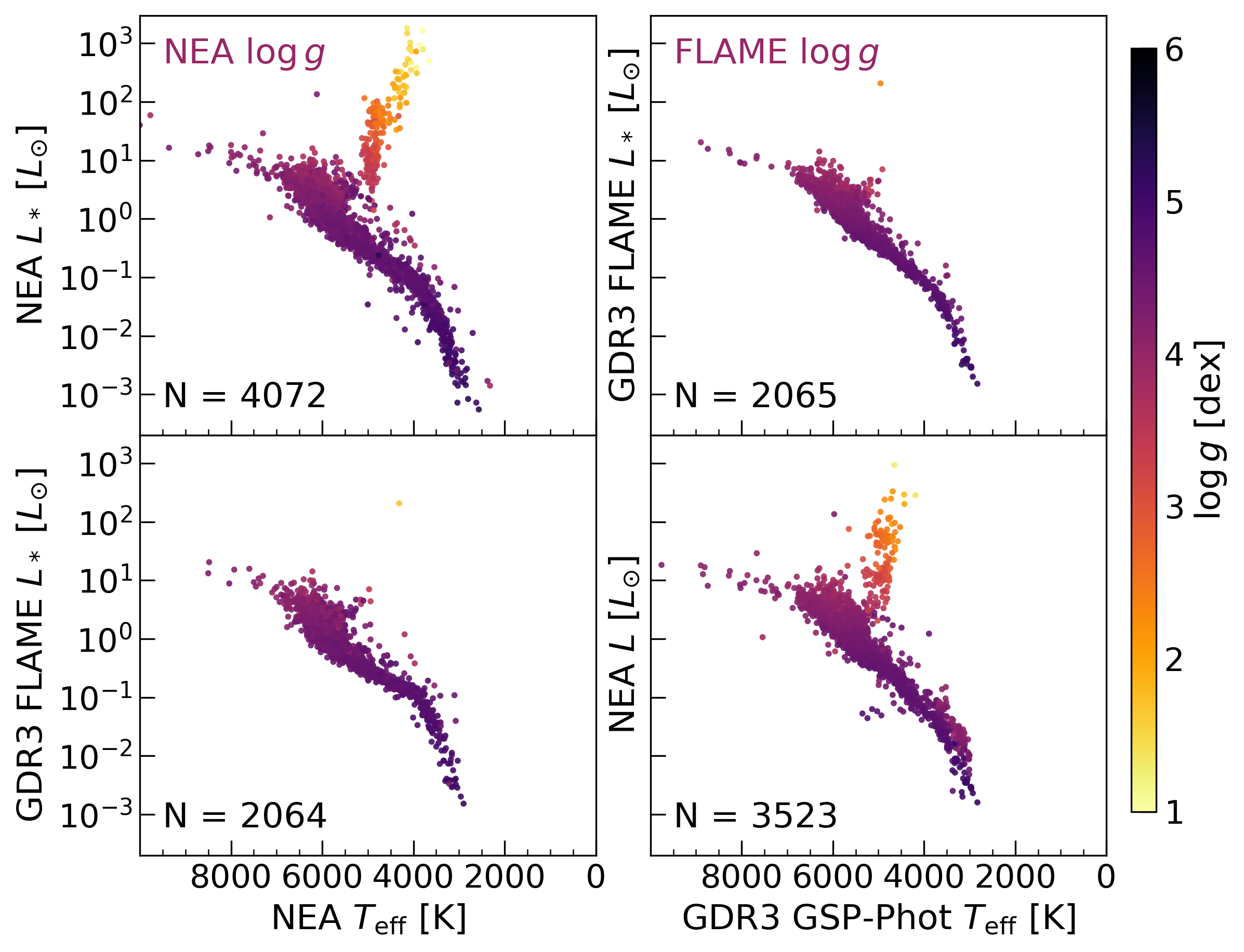}
    \caption{Hertzsprung-Russell diagrams combining luminosity and effective temperature estimates from the NEA and the GDR3 {\tt GSP-Phot} pipeline, colour coded by $\log{g}$ from the NEA (left-hand column) and GDR3 {\tt GSP-Phot} (right-hand column).}
    \label{fig:hr_nea_gdr3_logg}
\end{figure}

%%%%HR diagrams - logg
HR diagrams provide a multi-dimensional check on the agreement between effective temperature, luminosity, and $\log{g}$ across catalogues. 
In Fig.~\ref{fig:hr_nea_gdr3_logg}, we constructed HR diagrams using different combinations of $T_{\mathrm{eff}}$ and luminosity from the NEA, and the GDR3 {\tt FLAME} and {\tt GSP-Phot} pipelines, 
colour-coded by $\log{g}$ from both the NEA (left-hand column) and GDR3 {\tt GSP-Phot} (right-hand column). 
The overall morphology of the HR diagrams is preserved, with most stars lying on the MS. 
For MS stars, $\log g$ is typically $\sim\,$4--5~dex, decreasing with increasing $T_{\mathrm{eff}}$ and luminosity. 
Post-MS stars have $\log{g} \sim$\,2--3.5~dex, with lower $\log{g}$ at higher luminosities, consistent with the expected expansion of stellar radii during evolution. 
When plotting NEA $L_\star$ vs. {\tt GSP-Phot} $T_{\mathrm{eff}}$ (bottom-right), two slightly offset lower MS loci are apparent: one with marginally higher $T_{\mathrm{eff}}$ and lower $\log g$ ($\sim$\,4.0--4.2), and another with slightly lower $T_{\mathrm{eff}}$ and higher $\log g$ ($\sim$\,4.5). 
These may reflect subtle systematic differences between catalogues or intrinsic stellar population effects. 

\begin{figure}
    \centering
    \includegraphics[width=0.7\linewidth]{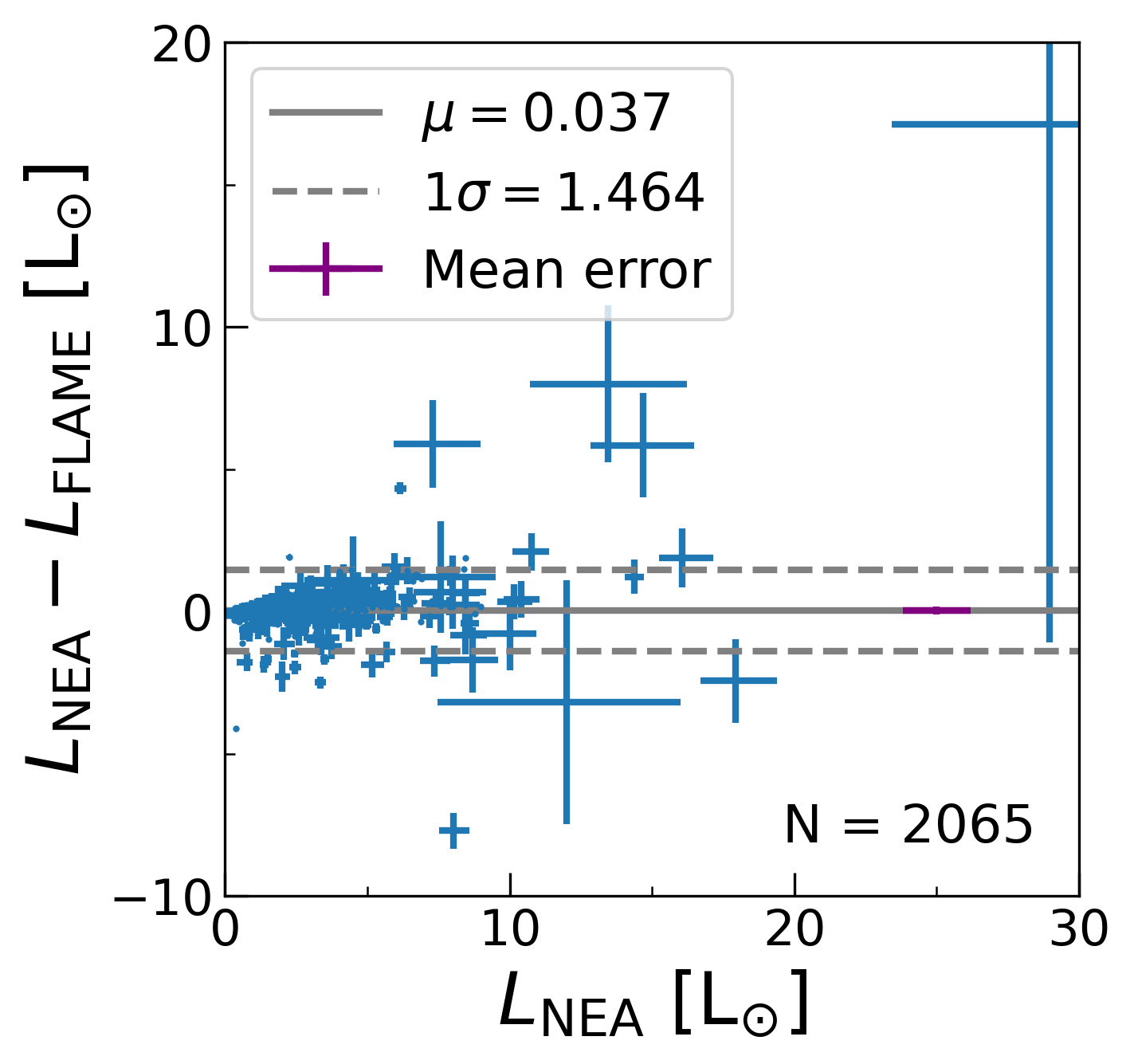}
    \caption{Comparison between host star luminosities as estimated by the GDR3 {\tt FLAME} pipeline and the NEA. The y-axis gives the difference between the luminosity estimates.}
    \label{fig:lum_diffs}
\end{figure}

%%%%Luminosity
To compare $L_\star$ estimates from the NEA and GDR3 {\tt FLAME}, we calculated the differences between them for stars which had $L_\star$ available in both catalogues (Fig.~\ref{fig:lum_diffs}). 
%We compared luminosity estimates from the NEA and GDR3 {\tt FLAME} (Fig.~\ref{fig:lum_diffs}). 
Overall, the sources showed good agreement; the mean offset between $L_\star$ estimates was 0.037~$\mathrm{L}_\odot$, and the standard deviation was 1.464~$\mathrm{L}_\odot$. 
%We calculated the difference between the values, divided by the sum of their reported uncertainties in quadrature, to gain an insight into whether the inter-catalogue agreement was accounted for within error margins. We will call this value the "offset-over-error", or $\delta L_\star / \Delta L_\star$. 
For $L_\star$, the mean offset-over-error ($\mu_{\delta L_\star / \Delta L_\star}$) was -0.168, with standard deviation 3.510. 
As the absolute mean offset-over-error was larger than the mean offset, in general, the NEA and GDR3 $L_\star$ agreed within their reported uncertainties. 

%As the relative uncertainties on and thus the residuals between $L_\star$ (or any AP) estimates tend to grow with $L_\star$, we wished to characterise the typical relative difference between the NEA and {\tt FLAME} $L_\star$ estimates. 
%To this end, we divided the offsets by the mean of the $L_\star$ estimates (i.e. $2 \times (L_\mathrm{NEA} - L_\mathrm{GDR3}) / (L_\mathrm{NEA} + L_\mathrm{GDR3})$). We will call this parameter the "relative offset". 
%The mean relative offset in $L_\star$ was 0.012, and the standard deviation 0.175. 
% Not treated as logarithmic
% Not neccessary?

We noted some extreme outliers, which were later removed by restricting our sample to host stars with $T_\mathrm{eff} < 10000 ~\mathrm{K}$. 
%The NEA providing a larger number of luminosities spanning a wider range. 
Given its coverage and consistency with other NEA stellar and exoplanet parameters, we selected 3711 luminosities from the NEA and one additional value from {\tt FLAME}. 

%%%%Effective temperature
Comparisons of $T_{\mathrm{eff}}$ from the NEA, {\tt GSP-Spec}, {\tt GSP-Phot}, CKS, and APOGEE (e.g. Fig.~\ref{fig:teff_diffs}) revealed typical agreements within 200~K, with mean absolute offsets ranging from 10 to 110~K, and their standard deviations in the range 95--216~K. 
There were a few outliers who had $T_{\mathrm{eff}}$ estimates above $10000 ~\mathrm{K}$, which we excluded by limiting our sample to hosts with $T_{\mathrm{eff}} < 10000 ~\mathrm{K}$.
We observed the best agreement between APOGEE and CKS ($\sigma_{\delta T_\mathrm{eff}} = 95$~K), followed by CKS and {\tt GSP-Phot} ($\sigma_{\delta T_\mathrm{eff}} = 116$~K). 
The poorest agreement was between the NEA and {\tt GSP-Phot} ($\sigma_{\delta T_\mathrm{eff}} = 216$~K). 
While the NEA agreed well with CKS ($\sigma_{\delta T_\mathrm{eff}} = 136$~K), {\tt GSP-Spec} ($\sigma_{\delta T_\mathrm{eff} / \Delta T_\mathrm{eff}} = 152$~K), and APOGEE ($\sigma_{\delta T_\mathrm{eff}} = 156$~K), this was because NEA estimates were taken directly from those catalogues or their predecessors which used similar techniques. 
%(the most popular $T_\mathrm{eff}$ sources being the \textit{Kepler} papers 2016Morton, 2014Rowe, and the \textit{Gaia} paper 2017Stassun).}
% Morton 2016: FALSE POSITIVE PROBABILITIES FOR ALL KEPLER OBJECTS OF INTEREST: 1284 NEWLY VALIDATED PLANETS AND 428 LIKELY FALSE POSITIVES
% Rowe 2014: Validation of Kepler's Multiple Planet Candidates. III: Light Curve Analysis & Announcement of Hundreds of New Multi-planet Systems,  http://ui.adsabs.harvard.edu/abs/2014ApJ...784...45R/abstract
% Stassun: Accurate Empirical Radii and Masses of Planets and Their Host Stars with Gaia Parallaxes, http://ui.adsabs.harvard.edu/abs/2017AJ....153..136S/abstract, 

%When we compared the NEA with the catalogues from which many NEA $T_\mathrm{eff}$ had been drawn, $\mu_{\delta x / \Delta x}$ was below 1, showing that the values agreed well within their reported uncertainties. Again, this reflects that fact that many values overlapped. 
The largest absolute $\mu_{\delta T_\mathrm{eff} / \Delta T_\mathrm{eff}}$ (-2.751) was between {\tt GSP-Phot} and {\tt GSP-Spec}, as {\tt GSP-Spec} tended to underestimate $T_\mathrm{eff}$ with respect to {\tt GSP-Phot}. The same applied when we compared {\tt GSP-Spec} and APOGEE $T_\mathrm{eff}$, which had the second largest (absolute) $\mu_{\delta T_\mathrm{eff} / \Delta T_\mathrm{eff}}$ of -1.464. 
These values indicate an offset between {\tt GSP-Spec} and the other catalogues, which led us to de-prioritise {\tt GSP-Spec} $T_\mathrm{eff}$. 
Comparing APOGEE, CKS, and {\tt GSP-Phot} produced $|\mu_{\delta T_\mathrm{eff} / \Delta T_\mathrm{eff}}| \sim 1$, demonstrating that the inter-catalogue agreement was what can be expected given the reported measurement uncertainties. 
% I.e. the mean offset-over error values were within +/- 1.3

In line with our preference for inter-catalogue agreement and homogeneity, we prioritised $T_{\mathrm{eff}}$ from APOGEE (676 hosts), CKS DR2 (610), {\tt GSP-Phot} (2056), and the NEA (372). {\tt GSP-Spec} offered no additional values. 

%Comparisons of $T_{\mathrm{eff}}$ from the NEA, {\tt GSP-Spec}, {\tt GSP-Phot}, CKS, and APOGEE (e.g. Fig.~\ref{fig:teff_diffs}) revealed typical agreements within 500\,K. There were a few outliers who had $T_{\mathrm{eff}}$ estimates above $10000 ~\mathrm{K}$, which we excluded by limiting our sample to hosts with $T_{\mathrm{eff}} < 10000 ~\mathrm{K}$. 
%, such as KIC~10001893.
%The NEA exhibited the greatest scatter, with agreements often exceeding 500\,K, while {\tt GSP-Spec} tended to slightly overestimate $T_{\mathrm{eff}}$ relative to the other literature. 
%Among the catalogues used, APOGEE and CKS had the best agreement, followed by {\tt GSP-Phot} and CKS, and {\tt GSP-Phot} and APOGEE. 
%We therefore prioritised $T_{\mathrm{eff}}$ from APOGEE (676 hosts), CKS DR2 (610), {\tt GSP-Phot} (2056), and the NEA (372). {\tt GSP-Spec} offered no additional values. 

%%%%Mass
We compared $M_\star$ estimates by CKS, GDR3 {\tt FLAME}, and the NEA (Fig.~\ref{fig:mass_diffs}). 
Agreement was generally good, but dispersion increased with $M_\star$, reflecting the indirect nature of mass measurement via isochrone fitting and the mass–luminosity relation. 
Most $M_\star$ estimates agreed within 0.112~M$_\odot$, with $\sigma_{\delta M_\star}$ ranging from 0.080--0.112~M$_\odot$.
The main sources for NEA masses were \textit{Kepler}, \textit{Gaia}, KOI tables\footnote{\url{https://exoplanetarchive.ipac.caltech.edu/docs/Kepler_KOI_docs.html}}, and CKS DR1. 
%\textit{Kepler}  (1) 2016Morton (\textit{Kepler}), (2) 2017Stassun (\textit{Gaia}), (3) KOI tables\footnote{https://exoplanetarchive.ipac.caltech.edu/docs/Kepler_KOI_docs.html}, and (4) \citet[CKS;][]{2018Fulton}. 
Thus, the apparent agreement between the NEA and the other two catalogues may be overstated, due to shared estimates, or estimates derived from prior data releases where similar methods were applied. 
%Thus, NEA $M_\star$ estimates agreed well with those from both CKS and GDR3. 
% (5) 2022Feng: 3D Selection of 167 Substellar Companions to Nearby Stars,  https://ui.adsabs.harvard.edu/abs/2022ApJS..262...21F/abstract
Our comparison of the two distinct surveys, GDR3 and CKS, also revealed good agreement, with $\sigma_{\delta M_\star} = -0.024 ~\mathrm{M}_\odot$ (little systematic offset) and $\sigma_{\delta M_\star} = 0.086 ~\mathrm{M}_\odot$. 
The mean offset-over-error was 0.366, showing that CKS and GDR3 $M_\star$ tended to agree well within their reported uncertainties.
%Mean relative offset of -0.025 ({\tt FLAME}-CKS): CKS v slightly overestimates mass; and sdev 0.082992.
Preferring the homogeneous catalogues, we prioritised masses from CKS (849 hosts), then {\tt FLAME} (983), and finally the NEA (1886).

%Finally, we compared $M_\star$ estimates by CKS, {\tt FLAME}, and the NEA (Fig.~\ref{fig:mass_diffs}). 
%Agreement was generally good, but dispersion increased with $M_\star$, reflecting the indirect nature of mass measurement via isochrone fitting and the mass–luminosity relation. 
%The NEA–{\tt FLAME} comparison (left) spanned the widest range ($\sim$0.5--2\,$\mathrm{M}_\odot$) and exhibited the largest dispersion; NEA–CKS (centre) showed smaller dispersion but limited overlap. CKS-{\tt FLAME} (right) also had good agreement but further limited overlap. 
%We therefore prioritised masses from CKS (849 hosts), then {\tt FLAME} (983), and finally the NEA (1886). 

%%%%log g
We compared $\log{g}$ from APOGEE, {\tt GSP-Phot}, the NEA, and {\tt GSP-Spec} (calibrated).
Some examples are shown in Fig.~\ref{fig:logg_diffs}. 
We found poor agreement between {\tt GSP-Spec} and the three other catalogues, with $\sigma_{\delta \log{g}}$ in the range 0.259--0.242. 
As each star with $\log{g}$ available from {\tt GSP-Spec} also had $\log{g}$ available from {\tt GSP-Phot}, we decided to omit {\tt GSP-Spec} $\log{g}$ from our sample. 
Agreement between APOGEE, {\tt GSP-Phot}, and the NEA was generally good, with $\mu_{\delta \log{g}}$ in the range -0.009--0.044~dex and $\sigma_{\delta \log{g}}$ in the range 0.159--0.130~dex. 
The near-zero mean offsets demonstrate little systematic difference between the three catalogues' $\log{g}$ estimates.
Each catalogue exhibited increased scatter in the region $3.8 < \log{g} < 4.8 ~\mathrm{dex}$, likely due to challenges in modelling low-mass stars with dense line spectra. % (Fig.~\ref{fig:logg_diffs}). 
APOGEE and {\tt GSP-Phot} had the lowest scatter ($\sigma_{\delta \log{g}} = 0.130$), leading us to prefer their $\log{g}$ estimates. 
Thus, we preferentially selected $\log{g}$ from APOGEE (676 hosts), {\tt GSP-Phot} (2612), and then the NEA (421).

%We compared $\log{g}$ from APOGEE, {\tt GSP-Phot}, the NEA, and {\tt GSP-Spec} (e.g. Fig.~\ref{fig:logg_diffs}). 
%We found poor agreement between {\tt GSP-Spec} and the three other catalogues, and each star with $\log g$ available from {\tt GSP-Spec} also had $\log g$ available from {\tt GSP-Phot}, so we decided to omit {\tt GSP-Spec} $\log g$ from our sample. 
%Otherwise, agreement was generally good (within 1\,dex), though increased scatter appeared in $3.8 < \log g < 4.8 ~\mathrm{dex}$, likely due to challenges in modelling low-mass stars with dense line spectra. 
%The smallest scatter is found between {\tt GSP-Phot} and APOGEE. 
%We prioritised $\log g$ from APOGEE (676 hosts), {\tt GSP-Phot} (2612), and the NEA (421). 

%%%%[M/H]
Finally, we compared [M/H] estimates from {\tt GSP-Phot}, {\tt GSP-Spec} (both calibrated), the NEA, and APOGEE (e.g. Fig.~\ref{fig:mh_diffs}); $|\mu_{\delta \mathrm{[M/H]}}|$ varied between 0.010 and 0.045~dex, and $\sigma_{\delta \mathrm{[M/H]}}$ were in the range 0.082--0.241~dex. 
%In each case, the upper values correspond to a comparison with {\tt GSP-Spec}. 
%0.010: {\tt GSP-Phot} vs APOGEE; 0.045: NEA and {\tt GSP-Spec}
% 0.082: NEA vs APOGEE; 0.241: {\tt GSP-Phot} vs {\tt GSP-Spec}
While values tended to agree within $\pm 0.3$~dex, {\tt GSP-Phot} systematically overestimated metallicity relative to APOGEE, the NEA, and {\tt GSP-Spec}, to an extent that was not accounted for by reported uncertainties. 
For example, this can be observed in Fig.~\ref{fig:mh_diffs} (middle panel), as large scatter in the agreement between {\tt GSP-Phot} and APOGEE, while error bars are small. 
Indeed, the comparison between APOGEE and {\tt GSP-Phot} yielded the largest $|\mu_{\delta x / \Delta x}|$ of 3.750, far exceeding those between the other catalogues. 
%$|\mu_{\delta \mathrm{[M/H]} / \Delta \mathrm{[M/H]}}|$ of 3.750, far exceeding those between the other catalogues.
{\tt GSP-Spec} also slightly overestimated [M/H], but most uncertainties encompassed the equality ($y=0$) line, and its $|\mu_{\delta x / \Delta x}|$ were lower. 
Given the homogeneity and accuracy of APOGEE, and the fact that its [M/H] estimates agreed well with those from the larger catalogues, we prioritised metallicities from APOGEE (676 hosts), then the NEA (192), {\tt GSP-Spec} (777), and {\tt GSP-Phot} (1511). 
In summary, by comparing and combining stellar APs reported by the NEA, CKS, APOGEE, and GDR3 ({\tt GSP-Phot}, {\tt GSP-Spec}, and {\tt FLAME} pipelines), we obtained $T_\mathrm{eff}$ for 3342 hosts stars, [M/H] for 3156, $\log{g}$ for 3709, $L_\star$ for 3712, and $M_\star$ for 3718. 
In total, all six key APs ($T_\mathrm{eff}$, [M/H], $\log{g}$, $L_\star$, $M_\star$, and $d$) were available for 2737 host stars. % but this is from the values in my VS code notebook. 
All six APs and phase-space density classifications were available for 2668 hosts.

\begin{table*}
\caption{Statistical results of comparing AP estimates by different stellar catalogues.}
\centering
\begin{tabular}{lllcccccc}%cc
\hline
\hline
Param. & Cat. 1 & Cat. 2 & $\mu_{\delta x}$ & $\sigma_{\delta x}$ & $\mu_{\Delta x}$ & $\sigma_{\Delta x}$ & $\mu_{\delta x/ \Delta x}$ & $\mu_{\delta x} / \mu_{\Delta x}$ \\
\hline
$v_r$~[km\,s$^{-1}$] & NEA & CKSI & 1.035 & 9.978 & 0.800 & 1.848 & ... & 1.294 \\
$v_r$~[km\,s$^{-1}$] & NEA & APOGEE & -0.009 & 2.045 & 0.853 & 0.963 & -2.309 & -0.011 \\
$v_r$~[km\,s$^{-1}$] & NEA & GDR3 & 0.102 & 3.213 & 1.335 & 2.409 & 0.176 & 0.076 \\
$v_r$~[km\,s$^{-1}$] & NEA & SIMBAD & 0.049 & 2.736 & 0.886 & 1.215 & 247.587 & 0.056 \\
$v_r$~[km\,s$^{-1}$] & CKSI & APOGEE & -0.257 & 2.097 & 0.111 & 0.088 & -4.490 & -2.311 \\
$v_r$~[km\,s$^{-1}$] & CKSI & GDR3 & -0.449 & 10.558 & 2.172 & 2.510 & -0.156 & -0.207 \\
$v_r$~[km\,s$^{-1}$] & CKSI & SIMBAD & -1.040 & 11.008 & 0.142 & 0.342 & -4.911 & -7.303 \\
$v_r$~[km\,s$^{-1}$] & APOGEE & GDR3 & 0.260 & 3.371 & 2.172 & 2.510 & 0.489 & 0.120 \\
$v_r$~[km\,s$^{-1}$] & APOGEE & SIMBAD & -0.018 & 0.428 & 0.142 & 0.342 & -0.284 & -0.126 \\
$v_r$~[km\,s$^{-1}$] & GDR3 & SIMBAD & -0.054 & 2.412 & 1.712 & 2.176 & -0.146 & -0.031 \\
\hline
$d$~[pc] pre & NEA & B.Jones+21 & 7.429 & 71.570 & 20.796 & 52.643 & 0.522 & 0.357 \\
$d$~[pc] & NEA & {\tt GSP-Phot} & 24.792 & 123.164 & 21.989 & 40.299 & 0.969 & 1.127 \\
$d$~[pc] & NEA & SIMBAD & -9.536 & 110.215 & 20.634 & 36.405 & -0.607 & -0.462 \\
$d$~[pc] & B.Jones+21 & {\tt GSP-Phot} & 19.465 & 138.252 & 21.185 & 37.326 & 0.732 & 0.919 \\
$d$~[pc] & B.Jones+21 & SIMBAD & -16.818 & 26.249 & 18.616 & 31.057 & -1.121 & -0.903 \\
$d$~[pc] & {\tt GSP-Phot} & SIMBAD & -39.724 & 157.577 & 22.460 & 38.489 & -1.923 & -1.769 \\
\hline
$d$~[pc] post & {\tt GSP-Phot} & NEA & -7.179 & 24.614 & -0.842 & 10.960 & 17.370 & -0.655 \\
$d$~[pc] & {\tt GSP-Phot} & B.Jones+21 & -5.558 & 25.788 & -0.565 & 10.883 & 18.693 & -0.511 \\
$d$~[pc] & {\tt GSP-Phot} & SIMBAD & -11.687 & 25.802 & -1.436 & 11.236 & 17.318 & -1.040 \\
$d$~[pc] & NEA & B.Jones+21 & 1.830 & 24.200 & 0.533 & 20.796 & 52.643 & 0.088 \\
$d$~[pc] & NEA & SIMBAD & -3.156 & 17.570 & -0.280 & 20.639 & 36.410 & -0.153 \\
$d$~[pc] & B.Jones+21 & SIMBAD & -7.087 & 7.787 & -1.164 & 18.616 & 31.057 & -0.381 \\
\hline
$\log{g}$~[dex] & NEA & APOGEE & 0.051 & 0.150 & 0.096 & 0.071 & 0.746 & 0.536 \\
$\log{g}$~[dex] & NEA & {\tt GSP-Phot} & 0.067 & 0.159 & 0.089 & 0.082 & 1.582 & 0.746 \\
$\log{g}$~[dex] & NEA & {\tt GSP-Spec} & 0.141 & 0.259 & 0.101 & 0.072 & 2.527 & 1.402 \\
$\log{g}$~[dex] & APOGEE & {\tt GSP-Phot} & 0.007 & 0.130 & 0.033 & 0.029 & 0.460 & 0.225 \\
$\log{g}$~[dex] & APOGEE & {\tt GSP-Spec} & 0.103 & 0.243 & 0.099 & 0.071 & 1.643 & 1.040 \\
$\log{g}$~[dex] & {\tt GSP-Phot} & {\tt GSP-Spec} & 0.066 & 0.254 & 0.062 & 0.063 & 1.272 & 1.070 \\
\hline
$T_\mathrm{eff}$~[K] & NEA & CKSII & 55.524 & 136.165 & 127.798 & 57.794 & 0.341 & 0.434 \\
$T_\mathrm{eff}$~[K] & NEA & {\tt GSP-Phot} & 110.169 & 216.155 & 101.414 & 64.325 & 1.242 & 1.086 \\
$T_\mathrm{eff}$~[K] & NEA & {\tt GSP-Spec} & 7.986 & 151.863 & 87.237 & 55.695 & 0.501 & 0.092 \\
$T_\mathrm{eff}$~[K] & NEA & APOGEE & 88.827 & 155.976 & 100.171 & 48.470 & 0.863 & 0.887 \\
$T_\mathrm{eff}$~[K] & CKSII & {\tt GSP-Phot} & 88.012 & 115.882 & 69.450 & 10.714 & 1.294 & 1.267 \\
$T_\mathrm{eff}$~[K] & CKSII & {\tt GSP-Spec} & -87.667 & 177.863 & 113.088 & 35.370 & -0.671 & -0.775 \\
$T_\mathrm{eff}$~[K] & CKSII & APOGEE & 74.182 & 95.366 & 71.013 & 4.434 & 1.060 & 1.045 \\
$T_\mathrm{eff}$~[K] & {\tt GSP-Phot} & {\tt GSP-Spec} & -69.305 & 186.380 & 42.831 & 43.008 & -2.751 & -1.618 \\
$T_\mathrm{eff}$~[K] & {\tt GSP-Phot} & APOGEE & -13.631 & 180.462 & 35.705 & 22.955 & -0.299 & -0.382 \\
$T_\mathrm{eff}$~[K] & {\tt GSP-Spec} & APOGEE & 39.672 & 212.900 & 67.284 & 48.860 & -1.464 & 0.590 \\
\hline
$L_\star$~[L$_\odot$] & NEA & {\tt FLAME} & 0.037 & 1.427 & 0.147 & 0.677 & -0.168 & 0.250 \\
\hline
$M_\star ~[\mathrm{M}_{\odot}]$ & NEA & {\tt FLAME} & 0.037 & 0.112 & 0.087 & 0.080 & 0.395 & 0.432 \\
$M_\star ~[\mathrm{M}_{\odot}]$ & NEA & CKSII & 0.011 & 0.080 & 0.076 & 0.050 & 0.107 & 0.146 \\
$M_\star ~[\mathrm{M}_{\odot}]$ & {\tt FLAME} & CKSII & -0.024 & 0.086 & 0.064 & 0.017 & -0.366 & -0.384 \\
\hline
$\mathrm{[M/H]}$ & NEA & {\tt GSP-Phot} & -0.027 & 0.213 & 0.053 & 0.042 & -0.426 & -0.504 \\
$\mathrm{[M/H]}$ & NEA & {\tt GSP-Spec} & 0.045 & 0.136 & 0.060 & 0.039 & 2.600 & 0.751 \\
$\mathrm{[M/H]}$ & NEA & APOGEE & 0.035 & 0.082 & 0.027 & 0.026 & 2.326 & 1.282 \\
$\mathrm{[M/H]}$ & {\tt GSP-Phot} & {\tt GSP-Spec} & 0.012 & 0.241 & 0.039 & 0.039 & -1.164 & 0.323 \\
$\mathrm{[M/H]}$ & {\tt GSP-Phot} & APOGEE & 0.085 & 0.202 & 0.027 & 0.024 & 3.750 & 3.133 \\
$\mathrm{[M/H]}$ & {\tt GSP-Spec} & APOGEE & 0.010 & 0.156 & 0.050 & 0.042 & -1.632 & 0.197 \\
\hline
\end{tabular}
\label{table:cat_comparison_stats}
\tablefoot{The differences, $\delta x$, were calculated as Cat.1$-$Cat.2, $\Delta x$ represents the errors on the values from Cat. 1 and Cat. 2, added in quadrature, and 
$\delta x / \Delta x$ is the difference between the measurements, divided by their errors added in quadrature. Means are represented by $\mu$ and standard deviations by $\sigma$. The results for the distance comparisons are provided both before (pre) and after (post) we applied filters (i.e. removing estimates above $1000 ~\mathrm{pc}$ or with too great errors).}
\end{table*}
% TODO: I don't really want to include the mean(offset)/mean(error) to be honest (the last column)... [01/09/2026]

%-----------------------------------------------------------------
%-----------------------------------------------------------------
\section{Testing multi-variate bin matching}\label{section:matching_testing}

To demonstrate the relative importance of the different parameters we selected for multi-variate bin matching, we performed various tests where we attempted to match all but one of the six stellar AP distributions. In each test, we calculated the relative proportions of HJs in the resulting low and high phase-space density subsamples, to quantify the effect that the difference in the unmatched AP had on the results. The results are summarised in Table~\ref{tab:matching_testing}, and described in more detail below. 

% Match on Teff, try to impose pks ad on logg, teff, mass, lum, and distance
% check_params = ["st_logg", "log_st_teff", "log_st_mass", "log_st_lum", "log_distance"]
Firstly, we applied bin matching to $\log{T_\mathrm{eff}}$ alone, over 1000 iterations, and we retained those which yielded subsamples where all stellar APs but [M/H] were statistically indistinguishable (i.e. where $p_\mathrm{KS \, AD} > 0.05$). 
As controlling for one parameter can partly control for another, we deliberately selected iterations that yielded differing [M/H] distributions to maximise the effect of  [M/H] differences on the resulting HJ occurrence rates of low and high phase-space density planets. % Edited [31/08/2026]
%GDM: You also maybe want to explain why you are deliberately selecting samples that are not matching. Maybe explain that because controlling one parameter can partly control for another, this makes evaluating the effect on the outcome more difficult. So you select the instances where the resulting distributions are different to maximize the possible effect on the outcomes.
%Thus, we could isolate the effect of [M/H] on differences in the HJ occurrence rates of low and high phase-space density planets. 
Of these ``successful" subsamples, we selected that with the greatest sample size (total 716 hosts). 
%(358 hosts in low and high phase-space density).  
For the sample selected, [M/H] tended to be greater for high phase-space density host stars, around whom we observed a greater proportion of HJs ($14.5 \pm  1.9$~\%), than in low phase-space density ($7.38 \pm 1.3$~\%). 
%The difference between the low and high phase-space density [M/H] medians was 0.13~dex. 
%For the sample selected, [M/H] tended to be greater for high phase-space density host stars, and their planets tended to have shorter orbits and be larger than the planets in metal-poorer low phase-space density systems. 
%Furthermore, a greater proportion of planets in high phase-space density systems were HJs ($14.5 \pm  1.9$~\%), than in low ($7.38 \pm 1.3$~\%). 
Thus, the heightened [M/H] in high phase-space density (which we also observed in our original sample), appears to elevate HJ occurrence. 

%The resulting planet populations had differing $\log{P}$ distributions according to both the KS- and AD tests, and differing $\log{r_p}$, $\log{m_p}$, and $\log{a_p}$ distributions according to their AD-tests. 
%The high phase-space density planets tended to be bigger and  have shorter orbits than the low phase-space density planets. 

%\textcolor{violet}{
%We note that when we further limited this sample to planets with mass measurements and their hosts, as well as [M/H], the stellar $\log{M_\star}$ and $\log{d}$ distributions also differed, with greater masses and lower distances in high phase-space density. }
%The former could also lead to an observed excess of HJs in the high phase-space density subsample, but we would expect the latter to lead to a greater proportion of small rocky planets, which we did not observe. 

%control_params = ["st_mh"]
%check_params = ['st_logg', 'st_mh', 'log_st_mass', 'log_st_lum', 'log_distance']
%force_distinct = ["log_st_teff"]
Next, we attempted to control for all APs but $\log{T_\mathrm{eff}}$. 
%Due to their interconnected nature, it was difficult to build subsamples that were statistically distinct in $\log{T_\mathrm{eff}}$, but statistically similar in $\log{M_\star}$ and $\log{L_\star}$. 
We applied multi-variate bin matching to [M/H] over 1000 iterations, and attempted to select a resulting subsample where all stellar APs but $\log{T_\mathrm{eff}}$ were were statistically indistinguishable. 
However, in all resulting samples where $\log{T_\mathrm{eff}}$ was distinct, so was $\log{M_\star}$, $\log{L_\star}$, or both, due to their interconnected nature. 
%This was not the case for any of the 1000 iterations, as where $\log{T_\mathrm{eff}}$ was distinct, so was $\log{M_\star}$, $\log{L_\star}$, or both, due to their interconnected nature. 
Similarly, no iteration yielded subsamples with all APs matched but $\log{M_\star}$; where $\log{M_\star}$ was distinct, so was $\log{T_\mathrm{eff}}$. 
%We then searched for iterations where $\log{M_\star}$ was the only distinct AP, but, again, there were none. Where $\log{M_\star}$ was distinct, so was $\log{T_\mathrm{eff}}$. 
Thus, here we present results for a set of low and high phase-space density subsamples where both $\log{T_\mathrm{eff}}$ and $\log{M_\star}$ were statistically distinct, but all other APs were similar (total 564 hosts). 
%The selected sample contained 282 hosts in both low and high phase-space density. 
Both $\log{M_\star}$ and $\log{T_\mathrm{eff}}$ tended to be greater in the high phase-space density systems. 
The differences between the median $M_\star$ and $T_\mathrm{eff}$ were $0.065 ~M_\odot$ and $150~K$, respectively. % Added [05/11/2026]
% log Teff was actually more common at the extremes in high PSD, but focused more towards high Teff. 
In this case, we again observed an excess of HJs in high phase-space density systems, with a 26.6~\% difference in the proportions of planets that were HJs in the low and high phase-space density systems. 
%We also identified an overall excess of gas giants in high phase-space density systems ($22.6 \pm 2.7$~\% of planets), compared with low ($33.9 \pm 3.5$~\%). 
While we were unable to isolate stellar effective temperature from stellar mass, this test demonstrates that controlling for stellar luminosity alone may be an insufficient means of controlling for correlations between stellar mass (or effective temperature) and gas giant planet occurrence. Thus, we recommend that authors pay close attention to differences in host star effective temperatures and masses when comparing planetary populations.

%\textcolor{violet}{We note that, when we restricted the sample to planets with radii and their hosts, the AD-tests indicated that their $\log{L_\star}$ distributions were also distinct. When we limited the sample to planets with $e$ measurements available, their $\log{M_\star}$ distributions were distinct according to the KS-test, but indistinguishable according to the AD-test.}

%Matching in $\log{T_\mathrm{eff}}$ and then [M/H], and only allowing $\log{d}$ to differ:
To explore the effect of differences in the distance distributions of low and high phase-space density systems, we repeated the process by applying bin matching to $\log{T_\mathrm{eff}}$ and [M/H], retained the iterations where all stellar APs but $\log{d}$ were statistically indistinguishable, and selected that with the largest sample size (total 470 hosts).
Similarly to our pre-control parent sample, the systems in the resulting high phase-space density subsample tended to be closer (lower $\log{d}$) than those in the low phase-space density subsample. 
The difference between median low and high phase-space density $d$ was 130~pc. 
%The resulting low and high phase-space density planet populations had differing $\log{r_p}$ distributions according to both the KS and AD tests, and differing $e$ distributions according to the AD test. 
%However, as uncertainties in $e$ are large, the difference in $e$ is no longer observed when accounting for measurement uncertainty. 
Again, HJs were more common in high phase-space density, where they comprised $14.6 \pm 2.4$~\% of planets, compared to $8.8 \pm 1.8$~\% in low (i.e. a $25.0$~\% excess in high).

The enhanced HJ rates in the closer high phase-space density systems is likely due to survey detection biases and the fact that phase-space density is spatially dependent. 
Before applying multi-variate bin matching, and across all planet types, the the leading exoplanet detection facilities were \textit{Kepler} (54.1\%), K2 (15.8\%), and TESS (15.1\%). %, SuperWASP \citep[4.0\%,][]{2006Pollacco}, and HATNet \citep[2.3\%,][]{2002Bakos, 2004Bakos}. 
Yet, the leading HJ detection facilities were SuperWASP \citep[22.3\%,][]{2006Pollacco}, TESS (19.1\%), and HATNet \citep[10.6\%,][]{2002Bakos, 2004Bakos}. 
%Thus, HJs may be overrepresented by SuperWASP, TESS, and HATNet. 
Using ground-based transit photometry, SuperWASP and HATNet are only able to detect HJs and short orbit BDs \citep[aside from one HATNet planet with $P = 446.27$~days and $m_p = 14.27 ~\mathrm{R_J}$,][]{2009Bakos}, while TESS is most sensitive to short orbit planets due to its short cadence \citep{2014Ricker, 2018Stassun}. 
% https://www.superwasp.org/exoplanets/
%https://wasp-planets.net/wasp-planets/
\textit{Kepler} detections spanned the widest range of system distances, up to our cut-off of 1000~pc, with median distance 600~pc. % K2 (243~pc),
Detections by the leading HJ facilities, SuperWASP (263~pc), TESS (136~pc), and HATNet (309~pc), all had lower median system distances. % K2 (243~pc),
In addition, systems detected by these three surveys tended to have greater median relative phase-space densities (0.052, 0.177, 0.089, respectively, in log space) than \textit{Kepler} systems (median $\log{\widetilde{\rho}} = 0.018$). 
Thus, the excess of HJs in closer high phase-space density systems could be due to the combination of HJ-focussed surveys prioritising close systems that also happen to be in high phase-space density regions. 
When matching on system distance, we reduce the impact of this combination of biases. 

% TODO: Note down the proportions of TESS, SuperWASP, and HATNet detections in your main low and high PSD subsamples. 

We also found that W20's HJ sample was dominated by SuperWASP (28.1\% of their HJs) and HATNet (17.3\%), whose detections were overrepresented in their high phase-space density sample (9.3\% SuperWASP and 4.8\% HATNet) relative to their low phase-space density sample (both 3.3\%). 
However, overall, their low phase-space density systems tended to be further away than their high phase-space density systems, likely driven by the fact that HIRES at the W. M. Keck Observatory \citep[][]{1993Vogt} dominated their low phase-space density exoplanet detections (26.7\%), with median distance 104~pc, while \textit{Kepler} dominated their high phase-space density exoplanet detections (34.8\%), with a greater median distance of 347~pc. 
% Keck median log PSD: 0.064. Kepler median log PSD: 0.14. 
% TODO: Check what is used at Keck to discover planets, and citations for it
By not ensuring that their subsample distance distributions had similar shapes, survey biases may have affected W20's results. 
Finally, to test the importance of matching for $\log{g}$, we applied multi-variate bin matching to $\log{T_\mathrm{eff}}$, [M/H], and then $\log{d}$ over 1000 iterations, and retained those where we successfully controlled for all APs but $\log{g}$. 
We found that very few (44) iterations satisfied these requirements, as our original parent sample had statistically indistinguishable $\log{g}$ distributions, and matching on $\log{T_\mathrm{eff}}$ and [M/H] generally also controlled for differences in $\log{g}$. 
%In this case, we had to explicitly select those where $\log{g}$ $p_\mathrm{KS \, AD} < 0.05$, as matching on $\log{T_\mathrm{eff}}$ and [M/H] generally also controlled for differences in $\log{g}$. 
%Of the 44 "successful" iterations, 
We selected that with the largest sample size (total 256 hosts), in which $\log{g}$ tended to be slightly greater in the high phase-space density (mean 4.36~dex) than low (mean 4.33~dex). 
%The resulting distributions in $\log{m_p}$ were statistically distinct (Fig.~\ref{fig:match_all_but_logg}), with high phase-space density planets tending to be more massive, although we note that very few planets had masses available (61 low and 50 high phase-space density). 
In this case, we did not detect an excess of HJs in either population. 

While we were able to force a statistically significant difference in the $\log{g}$ distributions, their overall relative differences were only 0.03~dex, reflecting the fact that our original low and high phase-space density samples had indistinguishable $\log{g}$ distributions. 
Furthermore, when further restricting the sample to planets with $m_p$ available and their hosts, the $\log{g}$ distributions became statistically indistinguishable. The same applied when limiting to planets with $P$ and $a_p$, both of which are used to classify HJs. 
%In each case, all other APs were also statistically indistinguishable
Thus, using our sample, it is difficult to assess the impact of $\log{g}$ on HJ occurrence rates, but we can conclude that stellar $\log{g}$ had little impact on our study. 
We recommend that others wishing to control for differences in exoplanet host star subsamples when performing comparative analyses do check their hosts $\log{g}$ distributions, and assess whether differences could affect their particular study. 

%Mean logg in low PSD subsample: 4.333
%Mean logg in high PSD subsample: 4.364
%Difference in mean logg: -0.031

%We note that, when restricting the sample to planets with $m_p$ available and their hosts, the $\log{g}$ distributions were statistically indistinguishable. 
%The same applied when limiting to planets with $P$ and $a_p$. In each case, all other APs were also statistically indistinguishable. 
%Thus, we expect that the difference in the $\log{m_p}$ distributions arose due to the small sample sizes, rather than differences in their host star $\log{g}$ distributions, and we are unable to make any judgement on the effect of $\log{g}$ on our sample's planetary $P$ and $a_p$ distributions.
%Controlling for the other stellar APs typically also controlled for $\log{g}$, such that differences in $\log{g}$ did not appear to affect the occurrence rates of HJs (or other types of planets). 
%Furthermore, the difficulty in forcing a difference in our low and high phase-space density subsamples $\log{g}$ may be due to the fact that the $\log{g}$ distributions of our parent sample were not statistically distinct (Fig.~\ref{fig:ap_cdfs}, top-right). It appears that, while these two stellar populations occupy different regions of mass, metallicity, and distance space, they have similar $\log{g}$. 
%We recommend that others wishing to control for differences in exoplanet host star subsamples when performing comparative analyses do check their hosts $\log{g}$ distributions, and assess whether differences could affect their particular study.} 

In summary, when we allowed the low and high phase-space density [M/H] distributions to differ, we observed the greatest fractional difference ($32.7 \pm 9.8 \%$) between the proportions of HJs in the low and high phase-space density subsamples. 
The difference in HJ proportions reflects the known positive correlation between gas giant occurrence and stellar metallicity and the tendency for high phase-space density stars to be more metal-rich, in agreement with simulations by \citet{2025Rampalli}.  
%Alongside their peculiar velocities, the enhanced metallicity of this position-velocity clustered population likely reflects their membership of the Galactic thin disk, in contrast to the metal-poorer low phase-space density (field) stars, who are more likely to be members of the thick disk \citep{2003Bensby, 2005Bensby, 2006Reddy, 2008Fuhrmann, 2008Haywood}. 
Allowing $\log{M_\star}$ and $\log{T_\mathrm{eff}}$ to differ, and separately allowing $\log{d}$ to differ also produced significant differences ($> 20\%$) in the observed HJ proportions, while forcing $\log{g}$ to differ (by only $\sim$0.02~dex) did not lead to a HJ excess in either population. 
%This indicates that, for our sample, 
Thus, the [M/H] difference between low and high phase-space density had the greatest contribution to the the HJ excess we observed in our original high phase-space density parent sample, followed by $\log{M_\star}$ and/or $\log{T_\mathrm{eff}}$), and $\log{d}$. 
We encourage others to follow similar steps to control for the effect of stellar APs on exoplanet populations when performing comparative analyses, and caution that applying lower and upper thresholds on AP ranges alone (as was done in W20) may not be sufficient.

\begin{table*}[]
    \centering
    \caption{The low and high phase-space density (PSD) HJ fractions when intentionally controlling for differences between some, but not all, stellar APs.}
    \begin{tabular}{llccc}
    \hline
    \hline
        Bin-matched APs                                                  & Distinct APs                                      & Low PSD HJ fraction & High PSD HJ fraction & Fractional difference [\%] \\ %& Parent diff (\%) \\%& Main diff (\%)\\
        \hline
        None (from W20) & ... & $0.131 \pm 0.049$ & $0.304 \pm 0.035$ & $39.8 \pm 16.5$\\
        None (parent sample)                                                            & $\log{M_\star}$, $\log{T_\mathrm{eff}}$, $\log{L_\star}$, [M/H]  & $0.083 \pm 0.013$ & $0.173 \pm 0.010$ & $35.2 \pm 7.3$ \\%& - \\
        %$\log{T_\mathrm{eff}}$, [M/H], $\log{d}$                        & None (main sample) & $0.087 \pm 0.018$ & $0.139 \pm 0.023$                                                     & $23.0 \pm 12.5$ \\% & - \\
        $\log{T_\mathrm{eff}}$                                          & [M/H]                                             & 0.074 $\pm$ 0.013 & $0.145 \pm 0.019$ & $32.7 \pm 9.8$ \\%& - \\ 
        $\rm{[M/H]}$                                                    & $\log{M_\star}$, $\log{T_\mathrm{eff}}$               & $0.081 \pm 0.016$ & $0.139 \pm 0.021$ & $26.6 \pm 11.6$ \\%& -\\ 
        $\log{T_\mathrm{eff}}$, [M/H]                                   & $\log{d}$                                         & $0.088 \pm 0.018$ & $0.146 \pm 0.024$ & $25.0 \pm 12.3$ \\%& -\\ 
        $\log{T_\mathrm{eff}}$, [M/H], $\log{d}$                        & $\log{g}$                                         & $0.121 \pm 0.029$ & $0.130 \pm 0.031$ & $3.5 \pm 16.9$ \\%& - \\ 
    \hline
    \end{tabular}
    \tablefoot{The HJ fractions are there number of HJs in the given subsample over the total number of planets in that subsample. The fractional difference is the difference between the low and high phase-space density HJ fractions ($(x-y)/(x+y)$).}
    \label{tab:matching_testing}
\end{table*}

%The parent diff is the lowest when comparing the HJ fractions in the non-$\log{d}$-controlled high phase-space density sample, with that of the parent (uncontrolled) high phase-space density sample. Thus, the difference in HJ occurence in the parent sample may mostly be attributed to the difference in the low and high phase-space density distance distributions. 
%Allowing the [M/H] distributions to vary also lead to a high phase-space density HJ proportion similar to the parent sample's. Mass and effective temperature appeared to be the third most important control. 
% BUT, I think I would prefer to just report the low and high PSD HJ fractional difference, and comment on that. It is more intuative and easier to explain [13/08/2026]

%-----------------------------------------------------------------
\section{Energy distance}\label{section:energy_distance_extra}

The full definition of the energy distance between two arrays, $X = \{x_1,...,x_{n_1}\}$ and $Y = \{x_1,...,x_{n_2}\}$, with true cumulative distribution functions (CDFs) $F$ and $G$, respectively, is
\begin{equation}
    \begin{split}
    \varepsilon(X, Y) & = 2 \int_{-\infty}^{\infty} (F(x) - G(x))^2 \,dx \\
    & = \frac{2}{n_1 n_2} \sum_{i=1}^{n_1} \sum_{m=1}^{n_2} |X_i - Y_m| - \frac{1}{n_1^2} \sum_{i,j=1}^{n_1} |X_i - X_j| \\
    & - \frac{1}{n_2^2} \sum_{l,m=1}^{n_2} |Y_l - Y_m|
    \end{split}
    \label{eqn:ed_full}
\end{equation}
which is zero if and only if they follow the same distribution. 

%Thus, the null hypothesis is that the arrays $X$ and $Y$ are described by the same distribution ($F(x) = G(x)$) if $\varepsilon(X, Y) = 0$. 
% Removed [04/09/2026]

The standardised energy distance is given by 
\begin{equation}
    \varepsilon_\mathrm{sdev} = \varepsilon(X_\mathrm{obs}, \, Y_\mathrm{obs}) / s_p
\end{equation}
where $s_p$ is the standard deviation of the combined (pooled) observed datasets, 
\begin{equation}
    s_p = \sqrt{ \frac{(n_1-1) s^2_X + (n_2-1) s^2_Y}{n_1+n_2-2} }
    \label{equation:s_p}
\end{equation}

%-----------------------------------------------------------------
\section{Supplementary figures}

% TODO: why is the mean error of the difference none (or smaller than), when the mean NEA error is not?? [04/09/2026]

\begin{figure}
    \centering
    \includegraphics[width=0.9\linewidth]{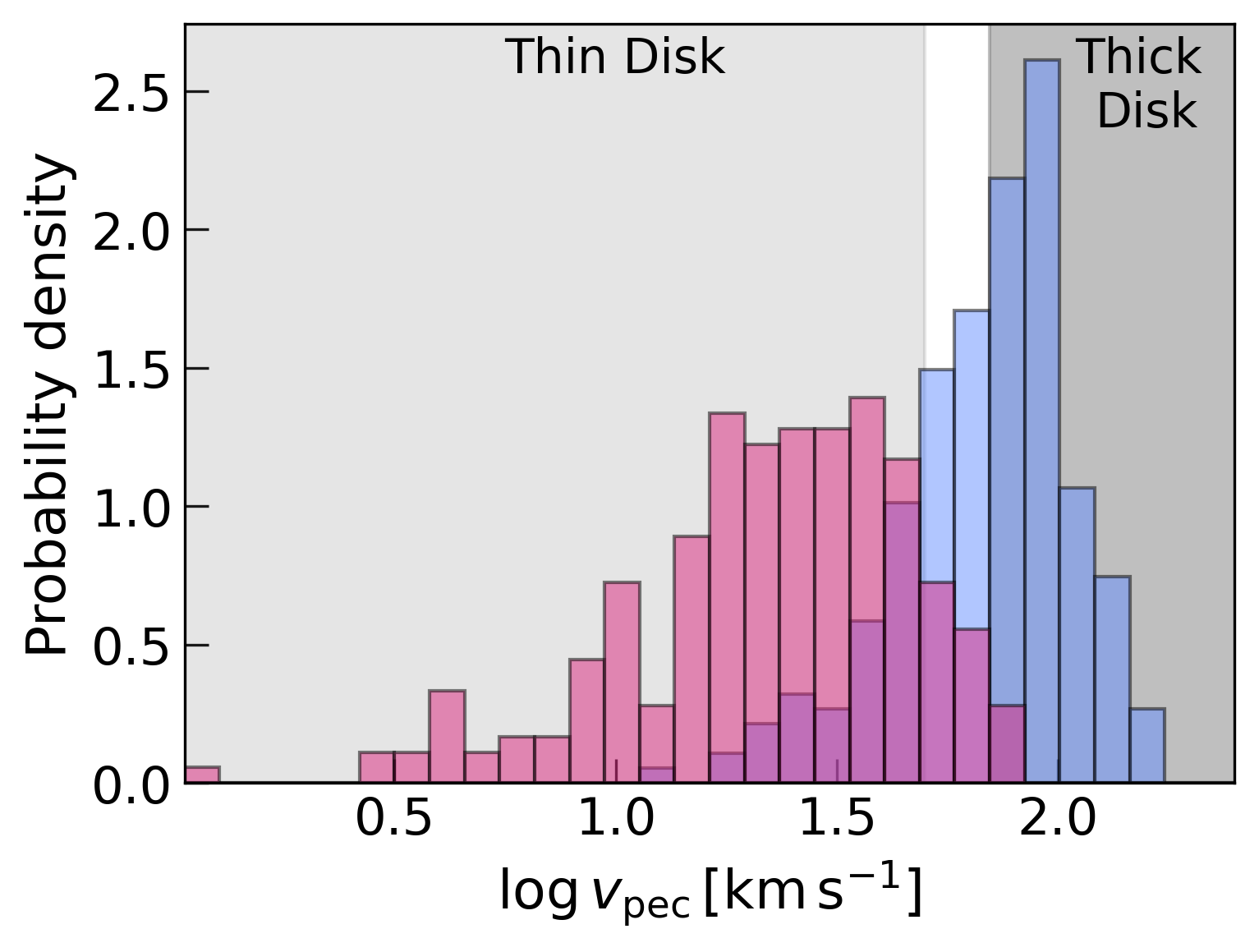}
    \caption{The peculiar velocity distributions of the low (blue) and high (pink) phase-space density exoplanet host stars in our main subsamples, each containing 237 stars.
    Typical peculiar velocity ranges for thin and thick Galactic disk stars \citep{2014Bensby} are highlighted in light and dark grey, respectively.}
    \label{fig:v_pec_hist_post_control}
\end{figure}

\begin{figure}
    \centering
    \includegraphics[width=\linewidth]{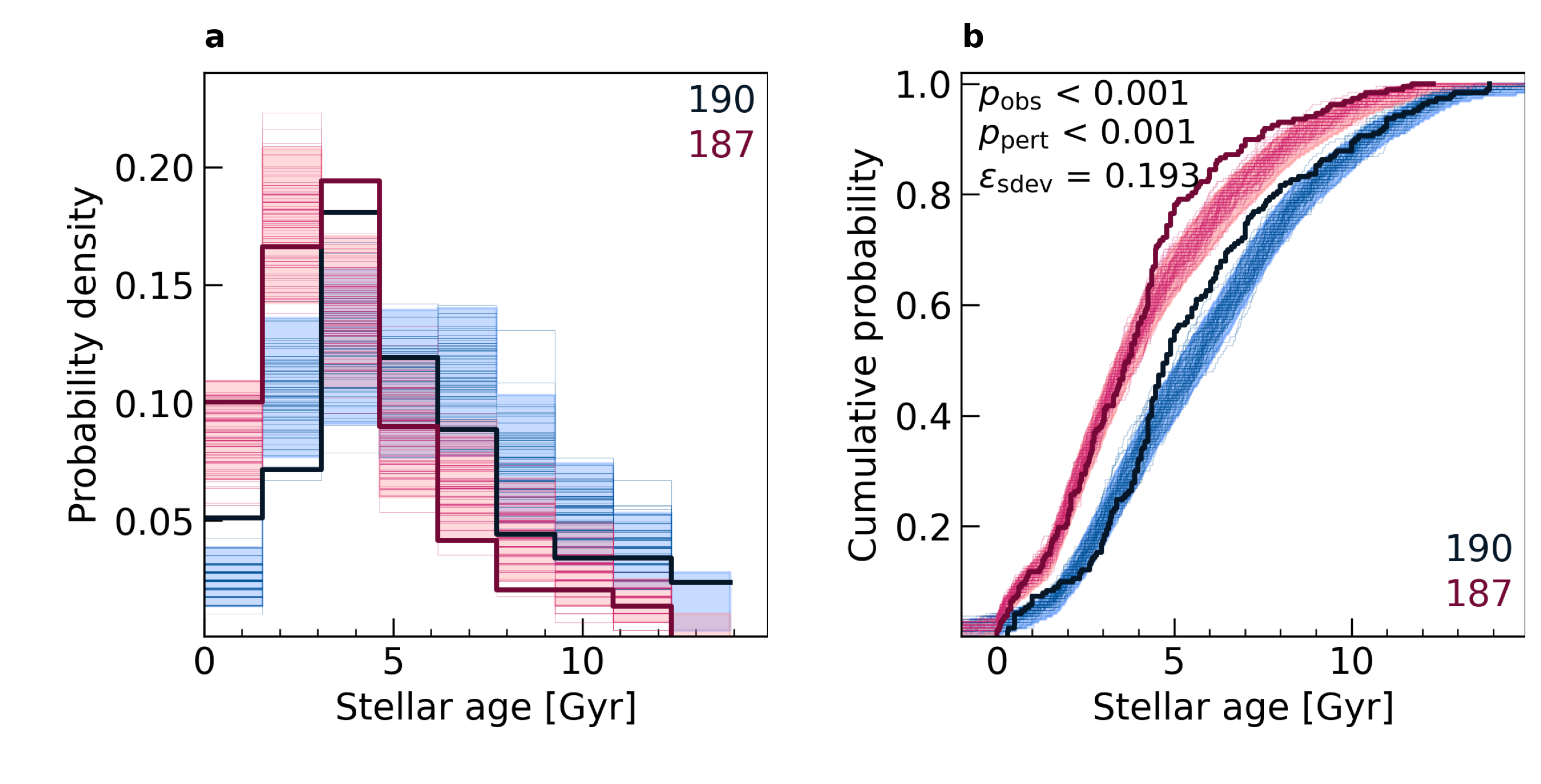}
    \caption{Age distributions of host stars in the main low (blue) and high (magenta) phase-space density subsamples. Ages are taken from the NEA. 
    Left panel: host star age histograms with the number of stars with NEA ages available in each subsample indicated in the top right-hand corner.
    Right panel: age cumulative distributions, with the results of the energy distance tests in the top left-hand corner.}
    \label{fig:st_age_hists}
\end{figure}

\begin{figure*}
    \centering
    \includegraphics[width=\linewidth]{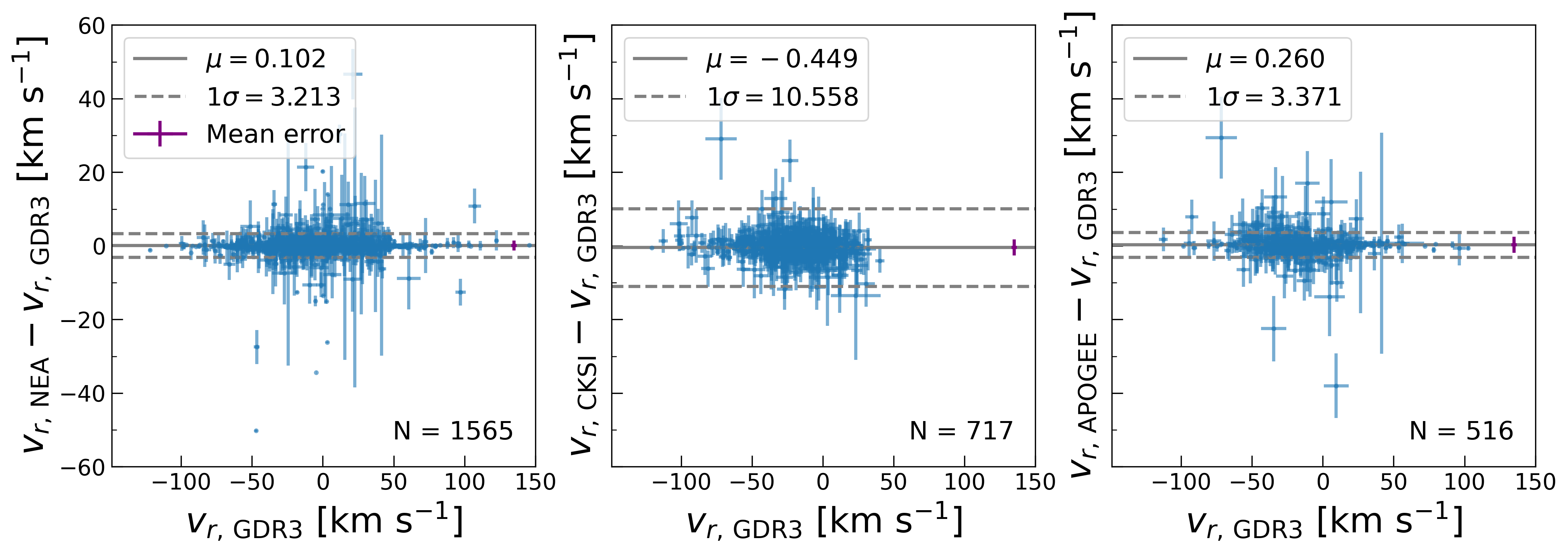}
    \caption{Comparison of exoplanet host star radial velocity estimates from different sources of literature. The y-axis represents the offset in $v_r$ between two catalogues. The mean offsets ($\mu$), and $\mu \pm1\sigma$ are denoted by solid and dashed grey lines, respectively. The purple data point with error bars represents the mean uncertainty (centre-right).}
    \label{fig:rv_ca_diffs}
\end{figure*}

\begin{figure*}
    \centering
    \includegraphics[width=\linewidth]{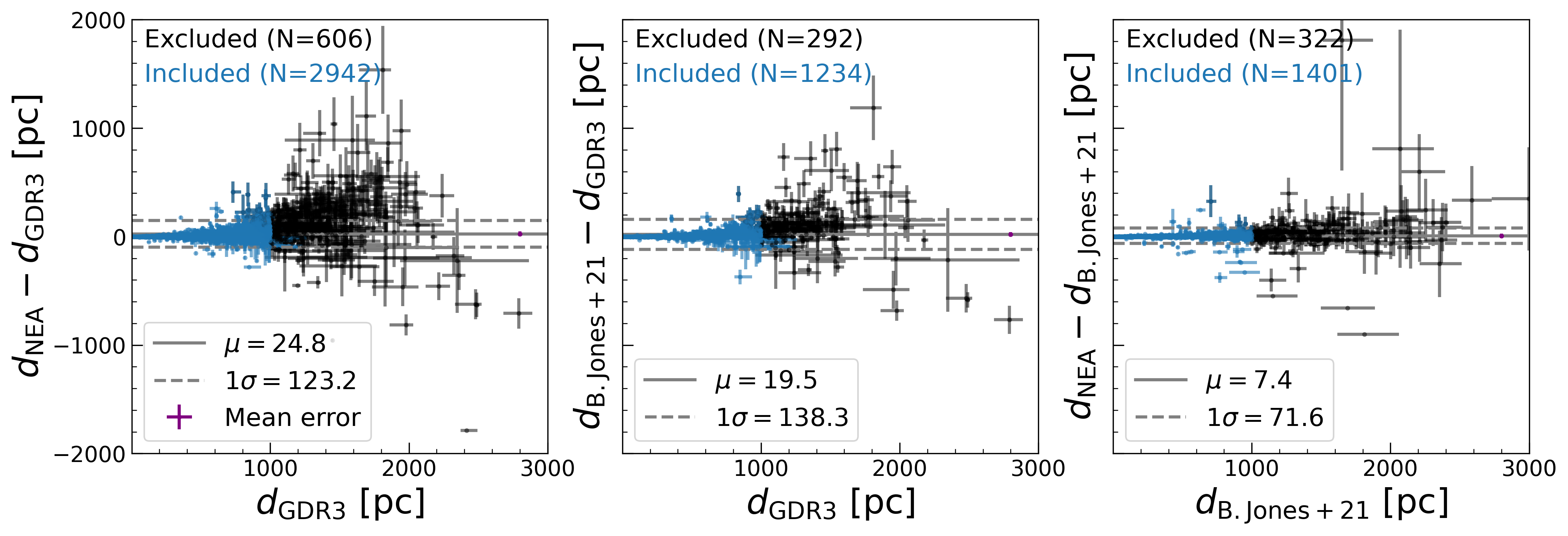}
    \caption{Comparison of host star distance estimates from the NEA, GDR3, and \citet[][B.Jones+2021]{2021Bailer-Jones}. The y-axis represents the difference in distance between two catalogues. Distances included during our selection procedure are indicated in blue, while distances that were not included (i.e. estimates above $1000 ~\mathrm{pc}$ or with too great errors) are in black. The mean offsets ($\mu$), $\mu \pm 1\sigma$, and mean errors pertain to the full, unfiltered dataset.}
    \label{fig:distance_diffs}
\end{figure*}
% TODO: are these the correct mu and sigma? Are they before or after filters? I think they include all catalogues other than GDR3 beyond 1000~pc. You should probaby replace the values and the values in the table. [24/08/2026]

%-----------------------------------------------------------------
%%%% Host star APs catalogue comparisons

\begin{figure*}
    \centering
    \includegraphics[width=\linewidth]{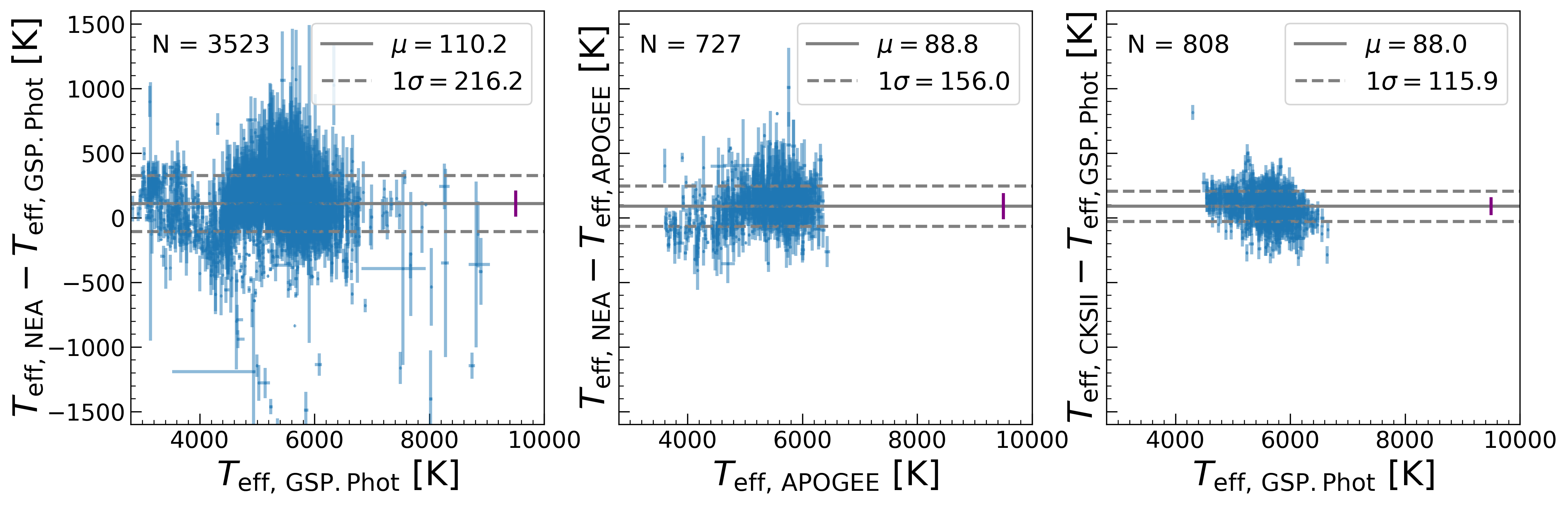}
    \caption{Comparisons between exoplanet host star effective temperatures reported by the NEA, GDR3 {\tt GSP-Phot}, CKS DR2 (CKSII), and APOGEE. The y-axes represent the differences between $T_\mathrm{eff}$ estimates by different catalogues. We imposed a $T_{\rm eff}$ cut-off of $10000 ~\mathrm{K}$.}
    \label{fig:teff_diffs}
\end{figure*}

\begin{figure*}
    \centering
    \includegraphics[width=\linewidth]{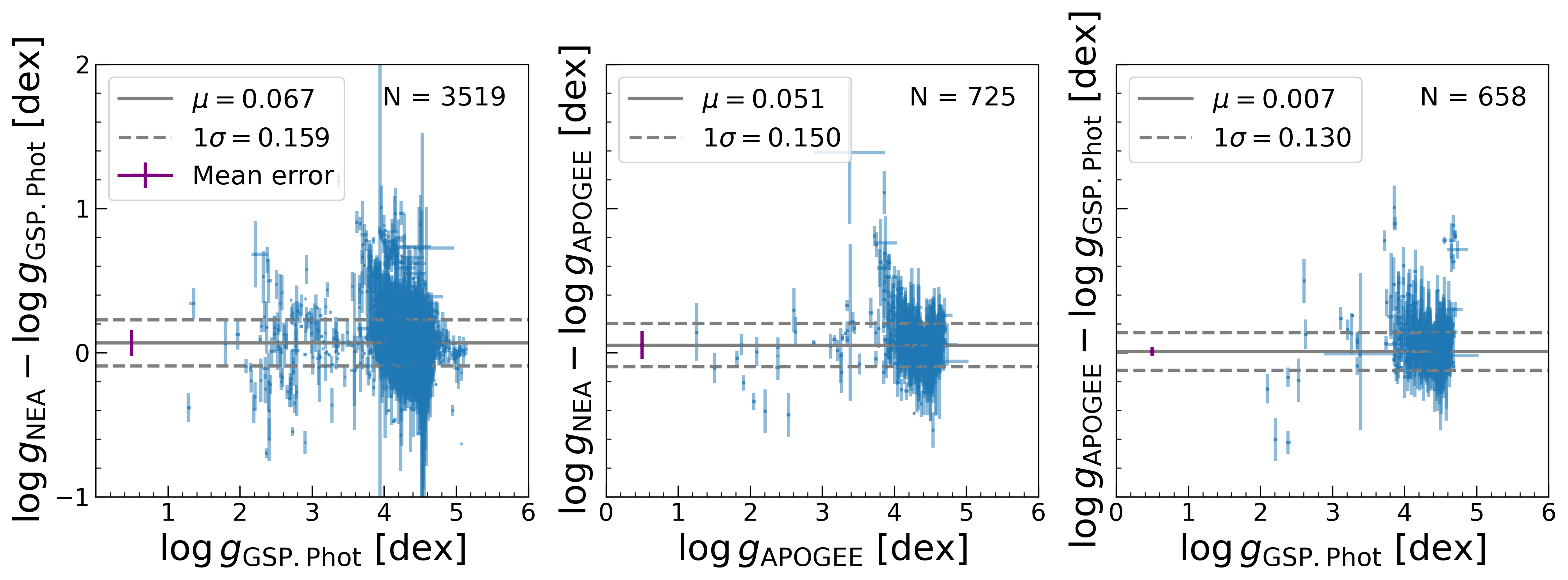}
    \caption{Comparisons between exoplanet host star $\log{g}$ estimates from APOGEE, the GDR3 {\tt GSP-Phot} pipeline, and the NEA. The y-axis represents the difference between estimates by two catalogues.}
    \label{fig:logg_diffs}
\end{figure*}

\begin{figure*}
    \centering
    \includegraphics[width=\linewidth]{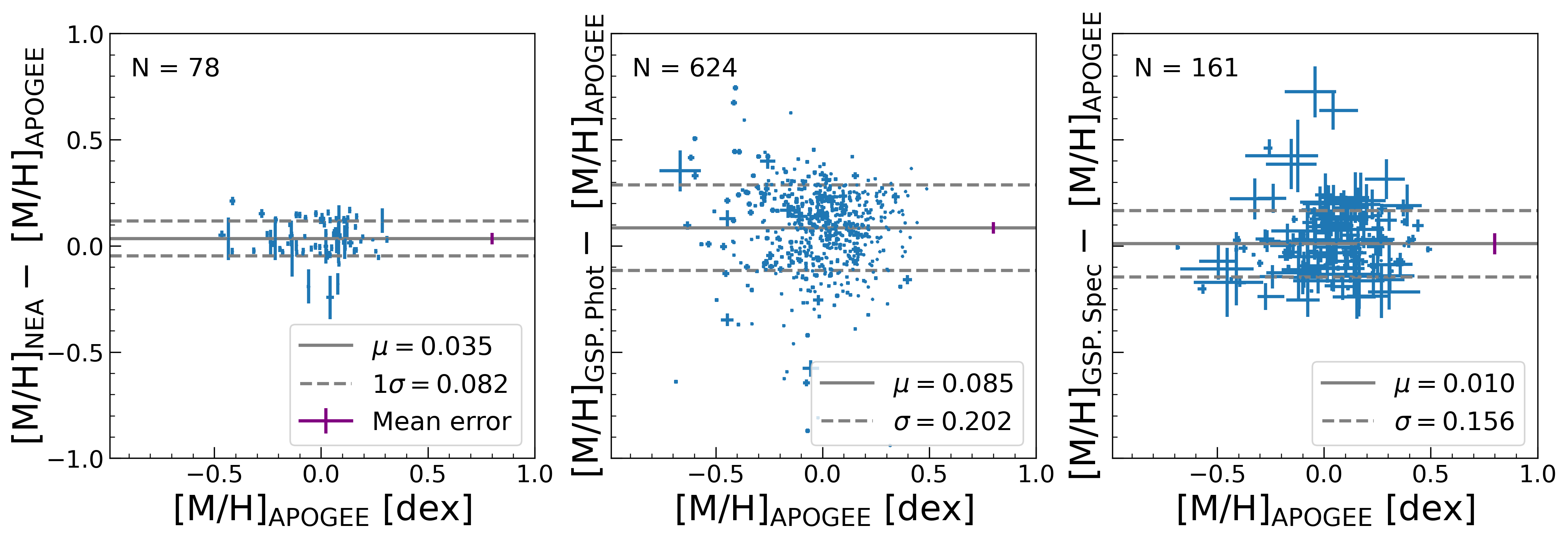}
    \caption{Comparisons between host star bulk metallicities [M/H] estimated by the GDR3 {\tt GSP-Phot} and {\tt GSP-Spec} pipelines (each calibrated as recommended by \citet{2023Andrae} and \citet{2023Recio-Blanco}, respectively), the NEA, and APOGEE. The y-axis represents the difference between [M/H] estimates from two catalogues.}
    \label{fig:mh_diffs}
\end{figure*}

\begin{figure*}
    \centering
    \includegraphics[width=\linewidth]{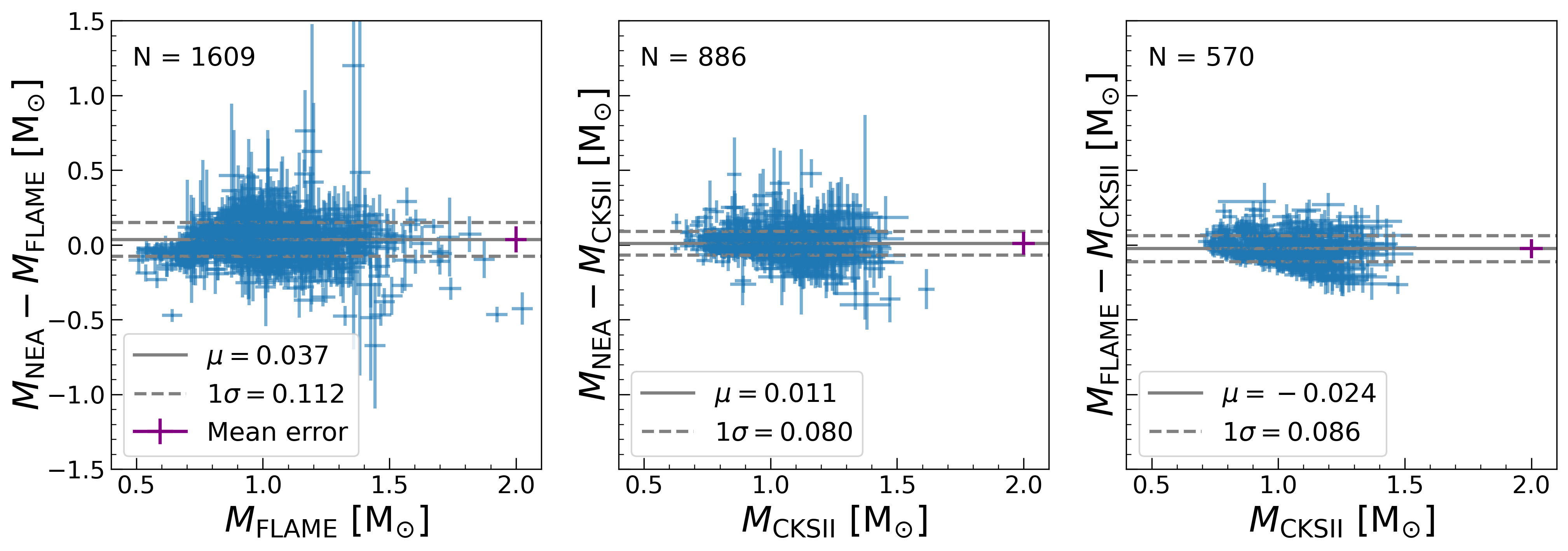}
    \caption{Comparisons between host star mass estimates provided by CKS DR2 (CKSII), GDR3's {\tt FLAME} pipeline, and the NEA. The y-axis represents the difference between mass estimates from two stellar catalogues.}
    \label{fig:mass_diffs}
\end{figure*}

\begin{figure*}
    \centering
    \includegraphics[width=\linewidth]{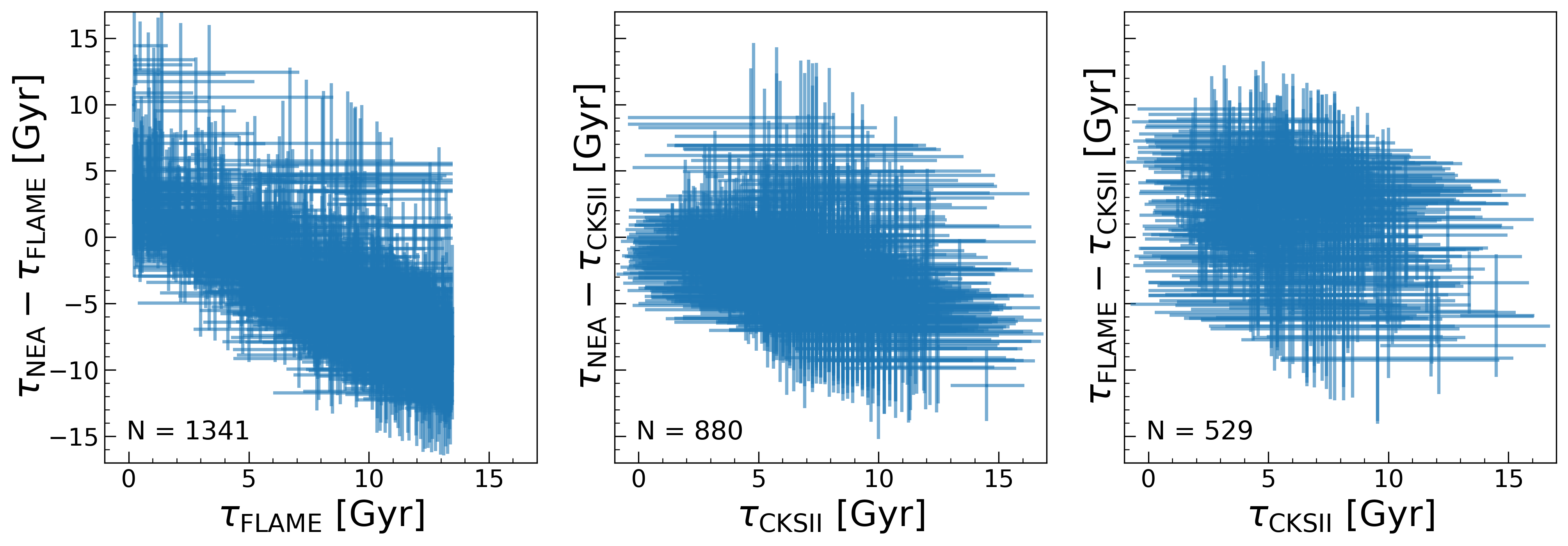}
    \caption{Comparison between exoplanet host star age, $\tau$, estimates from the NEA, the GDR3 {\tt FLAME} pipeline, and CKS DR2 (CKSII). The y-axis represents the difference between age estimates from two catalogues.}
    \label{fig:age_diffs}
\end{figure*}

%-----------------------------------------------------------------
%%%% Exoplanet properties

\begin{figure*}
    \centering
    \includegraphics[width=\linewidth]{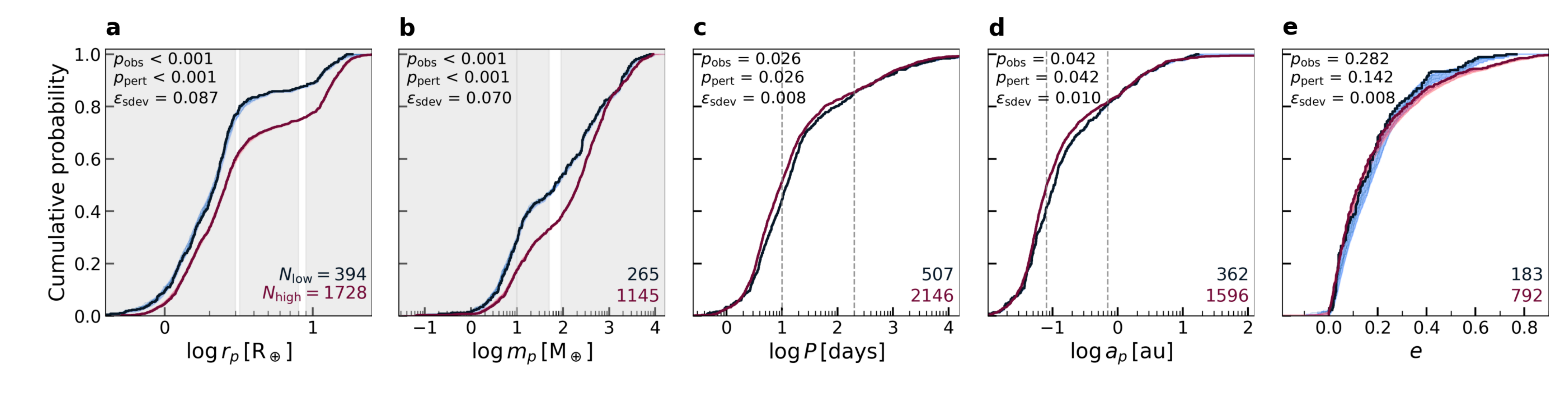}
    \caption{Same as Fig.~\ref{fig:pl_mc_cfds}~b-f, but before we controlled for differences in the APs of host stars in low and high phase-space density.}
    \label{fig:pl_cdfs_pre_control}
\end{figure*}
% TODO: sort out the highlights/dashed lines in this figure AND in the main one (Fig.4 main samp pl CDFs). 

% {figures/planets/pl_cdfs_pre_control_mc_inc_amb_False_2025_01_23_v2_gmm.png}

\begin{figure*}
    \centering
    \includegraphics[width=\linewidth]{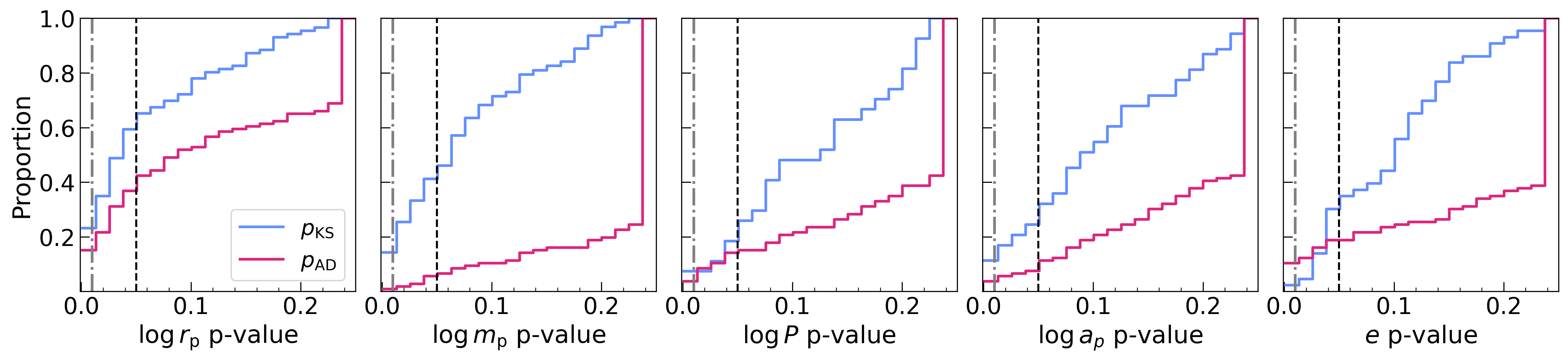}
    \caption{Results of KS (blue) and AD (magenta) tests for similarity between low and high phase-space density planet properties for all 98 iterations of multi-variate bin matching that yielded subsamples with statistically indistinguishable stellar APs. Uncertainties in planet parameter measurement are not accounted for in our KS and AD tests.}
    \label{fig:pl_p_value_cdfs}
\end{figure*}

{\renewcommand{\arraystretch}{1.5}
\begin{table*}
\centering
\caption{Extended planet-population fractions in the main low and high phase-space density subsamples.}
\label{table:pl_pops_extended}
\begin{tabular}{l c c c c c}
\hline \hline
PSD & Hot Neptune & Warm Neptune & Warm Jupiter & Cold Jupiter & Warm Giant \\ \hline
Low  & $0.036^{+0.026}_{-0.013}$ & $0.104^{+0.059}_{-0.033}$ & $0.042^{+0.012}_{-0.012}$ & $0.139^{+0.023}_{-0.023}$ & $0.162^{+0.058}_{-0.025}$ \\ 
High & $0.074^{+0.029}_{-0.017}$ & $0.110^{+0.043}_{-0.043}$ & $0.032^{+0.016}_{-0.010}$ & $0.146^{+0.023}_{-0.023}$ & $0.155^{+0.046}_{-0.033}$ \\
\hline
\end{tabular}
\tablefoot{Fractions are relative to the number of planets in each subsample. Planet definitions are as follows. Neptune: $3.2 < r_p < 8 ~\mathrm{R_\oplus}$ or $10 < m_p < 50 ~\mathrm{M}_\oplus$. Jupiter (gas giant): $r_p > 9. ~\mathrm{R_\oplus}$ or $m_p > 90 ~\mathrm{M}_\oplus$. Giant (Neptune- or Jupiter-like): $r_p > 3.2 ~\mathrm{R_\oplus}$ or $m_p > 10 ~\mathrm{M}_\oplus$. 
Hot: $P < 10 ~\mathrm{days}$ or $a_p < 0.08 ~\mathrm{au}$. Warm: $10 < P < 200 ~\mathrm{days}$ or $0.08 < a_p < 0.7 ~\mathrm{au}$. Cold: $P > 200 ~\mathrm{days}$ or $a_p > 0.7 ~\mathrm{au}$.}
\end{table*}
}

\begin{figure*}[ht]
\centering
\includegraphics[width=0.9\linewidth]{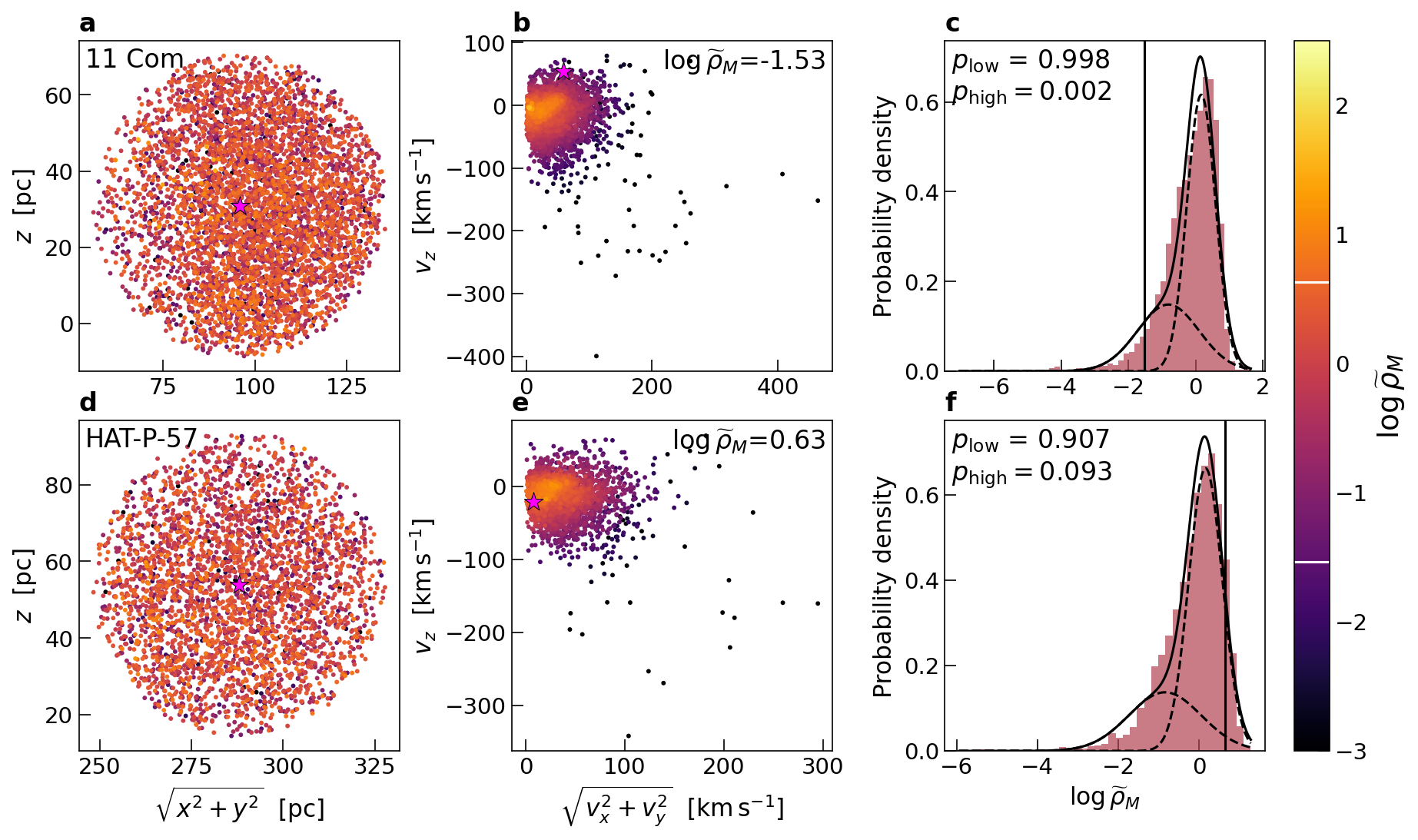}
    \caption{Spatial (\textbf{a,\,d}), kinematic (\textbf{b,\,e}), and relative phase-space density (\textbf{c,\,f}) distributions of stars within 40~pc of two exoplanet host stars. Spatial and velocity coordinates are relative to the Sun. Each star in the spatial and kinematic plots (\textbf{a-d}) is colour-coded by the logarithm of relative stellar phase-space density, with yellow being high and dark purple being low relative phase-space density. The top row shows the example for host star 11~Com (low phase-space density), and the bottom row for HAT-P-57 (high phase-space density). In histograms \textbf{c} and \textbf{f}, shaded bars represent the relative phase-space densities of stars within 40~pc of the host star with 6D GDR3 astrometry available. The dashed curves represent the components of the two-component Gaussian fit, while the solid curve is the total fit. Solid black vertical lines denote host star phase-space density, also marked across the colour bar as white lines. The probabilities that the host stars lie in the low and high phase-space density groups, $p_{\rm low}$ and $p_{\rm high}$, are provided in the top left corners.} 
    \label{fig:spatial_v_psd_eg}
\end{figure*}

%-----------------------------------------------------------------
%-----------------------------------------------------------------

\end{appendix}

\end{document}